\PassOptionsToPackage{svgnames,table}{xcolor}
\documentclass[11pt]{article}
\pdfoutput=1
\usepackage[utf8]{inputenc}
\usepackage{multirow}
\usepackage{amsmath, amsfonts, amssymb}
\usepackage{array}
    \newcolumntype{C}[1]{>{\centering\arraybackslash}m{#1}}
\usepackage{comment}
\usepackage{graphicx}
\usepackage{pdflscape}
\usepackage{psfrag}
\usepackage{amsthm}
\usepackage{enumerate}
\usepackage{pifont}
\usepackage{ulem}
    
\usepackage{soul}
\usepackage{slashed}
\usepackage{subcaption}
\usepackage{mathrsfs}
\usepackage{ytableau}
\usepackage{rotating}
 \usepackage{a4wide}
  \usepackage{tikz-cd}
  \usepackage{tikz}
\usetikzlibrary{positioning,arrows.meta}
  \usetikzlibrary{shapes.geometric}
  \usepackage{tcolorbox}
  \usepackage[table]{xcolor}
  \usepackage{colortbl}
  \definecolor{dark-gray}{gray}{0.20}
  \definecolor{gray}{gray}{0.30}
  \definecolor{light-gray}{gray}{0.80}
  \definecolor{dark-red}{rgb}{0.7,0,0}
  \definecolor{dark-green}{rgb}{0.1,0.4,0}
  \definecolor{dark-blue}{rgb}{0.3,0.3,0.7}
  \definecolor{light-blue}{rgb}{0.8,0.8,1}
      \definecolor{swamp}{RGB}{240, 199, 197}

\usepackage{float}
\usepackage{longtable}
\usepackage{multirow}
\usepackage[table]{xcolor}
\usepackage{booktabs}
\usepackage{caption}
\usepackage{cellspace}
  \usepackage{pifont}

\usepackage{newunicodechar} 
\usepackage{setspace}

\usepackage{ifthen}
\renewcommand*{\arraystretch}{0.9}
\usepackage{longtable}

\newcommand{\be}{\begin{equation}}
\newcommand{\ee}{\end{equation}}
\newcommand{\bea}{\begin{eqnarray}}
\newcommand{\eea}{\end{eqnarray}}
\newcommand{\beqa}{\begin{eqnarray}}
\newcommand{\eeqa}{\end{eqnarray}}

\newenvironment{eqaed}
    {\begin{equation}
    \begin{aligned}
    }
    { 
    \end{aligned}
    \end{equation}
    \ignorespacesafterend
    }

\AtBeginDocument{

}

\numberwithin{equation}{section}

\usepackage{jheppub}

\usepackage{cleveref}

\hypersetup{
	colorlinks=true,
	linkcolor=dark-blue,
	citecolor=dark-red,
	urlcolor=dark-green,
	linktoc=page
}

\theoremstyle{definition}

\theoremstyle{remark}

\crefname{appendix}{Appendix}{Appendices}

\title{\centering The Art of Lifting \\ $\mathbb{Z}_2$ Bosonic symmetries into Fermionic CFTs}
\author{Chiara Altavista$^1$,}
\author{Edoardo Anastasi$^1$,}
\author{Roberta Angius$^2$,}
\affiliation{$^1$ Instituto de F\'{i}sica Te\'{o}rica IFT-UAM/CSIC,
C/ Nicol\'{a}s Cabrera 13-15, 28049 Madrid, Spain}
\affiliation{$^2$II. Institut f\"ur Theoretische Physik, Univ. Hamburg,  Notkestrasse 9, 22607 Hamburg, Germany}

\emailAdd{chiara.altavista@estudiante.uam.es, edoardo.anastasi@ift.csic.es, roberta.angius@uni-hamburg.de}
\abstract{The modern fermionization procedure provides a proof of the completeness of the classification of ten-dimensional non-supersymmetric heterotic string theories, starting from the two supersymmetric ones and making use only of their internal worldsheet CFTs. Moreover, it provides a unified picture of how these theories are related through fermionization and orbifold constructions. In this work, we extend this web of connections by classifying all the inequivalent lifts of non-anomalous bosonic $\mathbb{Z}_2$ symmetries to the fermionic theories obtained by fermionization of the internal sectors of the two supersymmetric heterotic strings. The lifted symmetries can be of order two or four, depending on the anomaly structure of the parent bosonic theory. For each lift, we explicitly construct the corresponding orbifold model and identify the resulting theory, revealing new connections among the internal worldsheet CFTs of the heterotic string landscape. Finally, we discuss applications of our results to the systematic construction of gauging interfaces, junctions of ten-dimensional heterotic theories, new heterotic branes, and compactifications with discrete $\mathbb{Z}_2$ Wilson lines.}

\begin{document}
\emergencystretch 3em
\hypersetup{pageanchor=false}
\makeatletter
\let\old@fpheader\@fpheader
\preprint{ ZMP-HH/26-47, IFT-26-201}

\makeatother

\maketitle

\hypersetup{
    pdftitle={},
    pdfauthor={},
    pdfsubject={}
}

\newcommand{\remove}[1]{\textcolor{red}{\sout{#1}}}

\newcommand{\red}[1][\text{(check)}]{\textcolor{red}{#1}}

\newcommand{\D}[1][\gamma]{\mathbf{D}_{\bf #1}}
\newcommand{\bvec}[1][\gamma]{\vec{b}_{\bf #1}}
\newcommand{\RFM}[2][T]{%
  \ifthenelse{\equal{#1}{T}}%
    {\frac{T^{#2}}{\Gamma}}%
    {\frac{\mathbb{R}^{#2}}{\mathcal{B}}}
}
\newcommand{\Tr}[2]{{\rm Tr_{\bf #1}}(#2)}
\newcommand{\TrB}[1]{\Tr{B}{#1}}
\newcommand{\TrF}[1]{\Tr{F}{#1}}
\newcommand{\Vcas}{V_{\text{Cas}}}

\newpage
\section{Introduction}
Exploring the connections between different string theory configurations has been one of the main goals of String Theory since the discovery of the web of dualities during the second superstring revolution. These discoveries led to the understanding that apparently distinct theories can arise as different limits of a common underlying theory. 
More recently, within the Swampland program \cite{Vafa:2005ui}, the proposal of the Cobordism Conjecture \cite{McNamara:2019rup} has provided a framework in which to address the question of connection among different quantum gravity configurations from a broader perspective. Rather than establishing equivalences between different descriptions of the same physics, the conjecture predicts the existence of dynamical configurations interpolating between, in principle, physically inequivalent theories of quantum gravity. This reformulation has opened up several directions for exploring such connections, ranging from the study of their topological properties and consistency conditions \cite{McNamara:2019rup, Dierigl:2022reg, Debray:2023yrs, Dierigl:2023jdp} to the explicit construction of their dynamical realizations within the framework of low-energy effective theories \cite{Buratti:2021yia, Buratti:2021fiv, Angius:2022aeq, Blumenhagen:2022mqw, Angius:2023xtu, Blumenhagen:2023abk, Huertas:2023syg, Angius:2022mgh, Angius:2023uqk, Angius:2024zjv, Angius:2024pqk}.

A more recent approach to exploring the realization of cobordisms between different string theory configurations, as well as possible obstructions to their construction, is based on their perturbative worldsheet description \cite{Kaidi:2023tqo, Heckman:2025wqd, Anastasi:2026cus}. The idea is that the existence of a spacetime domain wall interpolating between two different string theories can leave a trace in their corresponding worldsheet theories. In particular, the two worldsheet CFTs can be realized as the IR endpoints of two different RG flows that start from different points in the parameter space of a common UV theory \cite{Gaiotto:2019asa}. The interpolation between the two CFTs can then be understood as moving up the RG flow from one of the two theories, moving in the parameter space of the UV theory, and flowing down to the other CFT. From the spacetime perspective, the additional degrees of freedom introduced in this process can be interpreted in terms of extra dimensions of a supercritical string theory, which are subsequently removed through closed string tachyon condensation. One of the main outcomes of this approach has been the proposal of new configurations, referred to as cobordism junctions \cite{Altavista:2026edv, Altavista:2026muc}, whose existence is expected from the Cobordism Conjecture. These configurations describe the interpolation between three or more ten-dimensional string theories meeting at a common nine-dimensional interface.  A particularly interesting aspect of these constructions arises when the theories supported on the different branches are chiral. In this case, the consistency of the configuration requires an appropriate flow of the chiral degrees of freedom among the different branches, and imposes non-trivial constraints on the possible junctions. Furthermore, the existence of such a chiral flow can provide a topological obstruction to the splitting of the junction into disconnected configurations. \\
Interestingly, in several of these constructions, the worldsheet theories supported on the different branches are related by orbifold procedures. A particularly remarkable example is the trivalent junction connecting the three ten-dimensional non-tachyonic heterotic string theories, proposed in \cite{Altavista:2026edv} and explicitly constructed in \cite{Tachikawa:2026top}. The construction exploits the relation between the internal worldsheet CFTs of the two supersymmetric heterotic theories and that of the non-supersymmetric $SO(16)\times SO(16)$ heterotic theory.  Starting from the internal CFT $\mathcal{T}$ of one of the two supersymmetric theories, the theories supported on the other two branches can be obtained through the operations
\begin{equation}
    \mathcal{T} \,  \qquad - \quad
    \frac{\mathcal{T}}{\mathbb{Z}_2} \,  \qquad - \quad
    \frac{\mathcal{T}\times q}{\mathbb{Z}^{diag}_2} \, ,
    \label{e:trivalent_junction_intro}
\end{equation}
where $q$ is a suitable $\mathbb{Z}_2$-symmetric invertible spin theory. In particular, the second theory is obtained by gauging a non-anomalous $\mathbb{Z}_2$ symmetry of $\mathcal{T}$ and the result reproduces the internal CFT of the other supersymmetric heterotic theory. While the third theory is obtained by fermionizing $\mathcal{T}$ with respect to the same symmetry: the result reproduces the internal CFT of the $SO(16)\times SO(16)$ heterotic theory. 
As pointed out in \cite{Tachikawa:2026top}, this construction is not restricted to the particular choice of $\mathcal{T}$ to be one of the two supersymmetric heterotic theories and $\mathbb{Z}_2$ the symmetry connecting them via an orbifold procedure. Indeed, the construction applies more generally to two-dimensional bosonic and fermionic theories equipped with a non-anomalous $\mathbb{Z}_2$ symmetry. In the context of heterotic string theory, this generalization opens up the possibility of constructing a much larger class of trivalent junctions involving both supersymmetric and non-supersymmetric heterotic theories \cite{Altavista:2026sub}.  Moreover, as explored in \cite{Altavista:2026muc}, trivalent junctions can be used as building blocks for more general networks of ten-dimensional heterotic string theories, providing, among other things, new possibilities for string theory compactifications. A systematic construction of such configurations therefore requires an understanding of the possible $\mathbb{Z}_2$ symmetries of the different heterotic theories and of the theories obtained by gauging them.\\
Notice that the $\mathbb{Z}_2$ symmetries relevant for these constructions act on the internal sector of the heterotic worldsheet theory, while leaving unchanged the degrees of freedom describing the common ten-dimensional non-compact spacetime. We can therefore restrict our attention to the internal worldsheet CFTs. In the case of the two supersymmetric heterotic theories, these are the two holomorphic bosonic CFTs at central charge $c=16$ associated with the even unimodular lattices $D_{16}^{+}$ and $E_8\oplus E_8$, which we denote by $V^{D_{16}^{+}}$ and $V^{E_8\oplus E_8}$, respectively. For the non-supersymmetric heterotic theories,  the internal sectors are described by chiral fermionic CFTs at the same central charge. The classification of these fermionic CFTs was recently completed in \cite{BoyleSmith:2023xkd}, providing a proof of the completeness of the classification of ten-dimensional non-supersymmetric heterotic string theories originally constructed in \cite{Alvarez-Gaume:1986ghj, Dixon:1986iz, Kawai:1986vd, Seiberg:1986by}.The strategy used in \cite{BoyleSmith:2023xkd} relies on the modern fermionization procedure, which allows one to construct fermionic theories starting from bosonic ones equipped with a non-anomalous $\mathbb{Z}_2$ symmetry.  Since the classification of holomorphic bosonic CFTs at central charge $c=16$ is known \cite{Dong:2002mas}, the classification of their fermionic counterparts reduces to that of the non-anomalous $\mathbb{Z}_2$ symmetries of $V^{D_{16}^{+}}$ and $V^{E_8\oplus E_8}$. In particular, for each of the two bosonic theories,  there are four conjugacy classes of such symmetries \cite{BoyleSmith:2023xkd}.  Fermionization with respect to these symmetries reproduces the full set of chiral fermionic CFTs relevant for ten-dimensional heterotic string theory, providing a beautiful unified picture of the relations connecting them.

\begin{figure}[h!]
    \centering
    \includegraphics[width=0.9\linewidth]{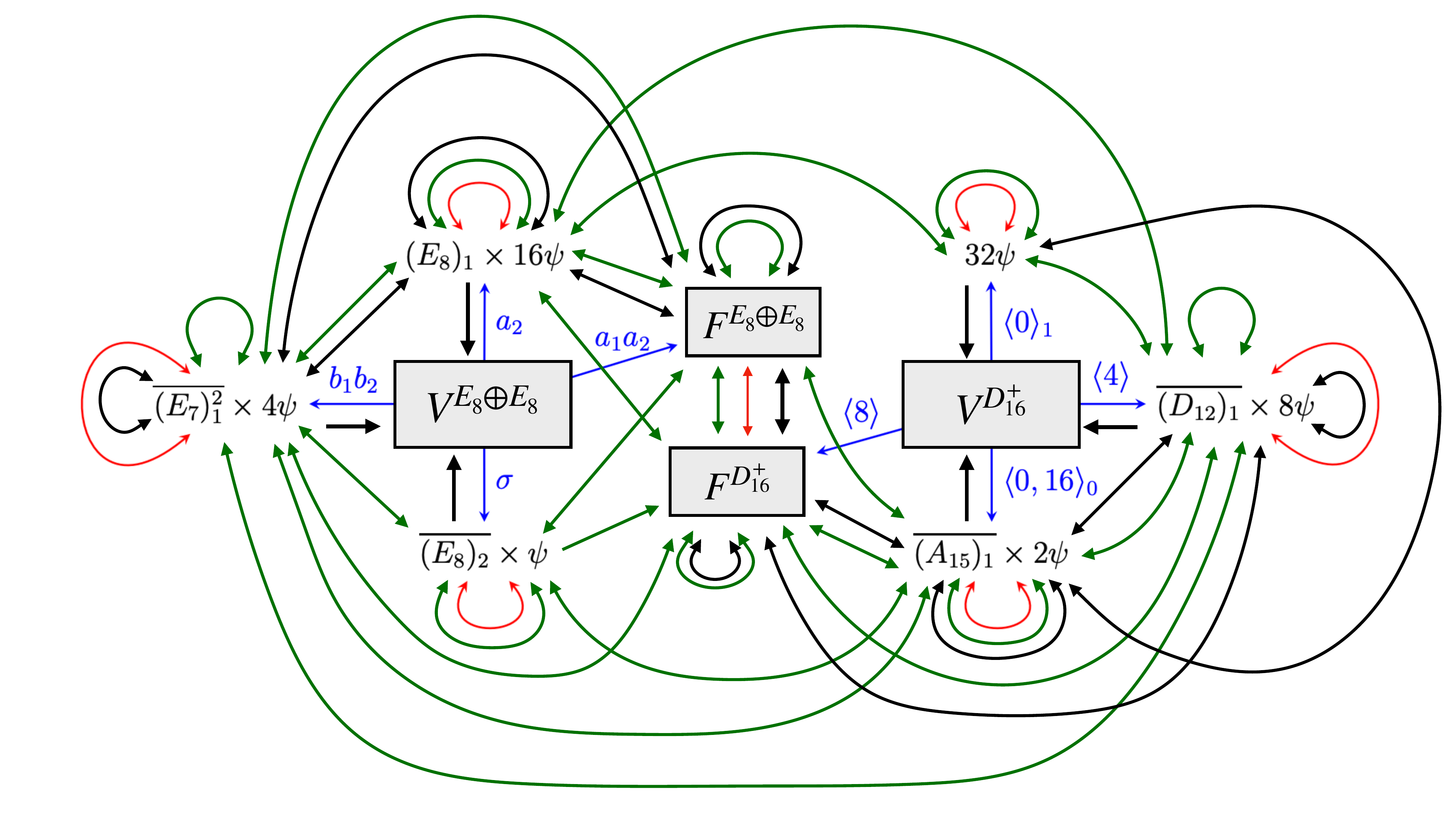}
    \caption{Summary of the results: red lines denote stacking with the Arf theory, blue lines denote fermionization, green lines denote $\mathbb{Z}_2$ gaugings and black lines $\mathbb{Z}_4$ gaugings. This figure extends the orbifold web presented by Boyle Smith,
Lin, Tachikawa and Zheng \cite{BoyleSmith:2023xkd}, incorporating the additional
$\mathbb{Z}_2$ and $\mathbb{Z}_4$ orbifold relations obtained here.}
    \label{fig:extended_diagram}
\end{figure}

In the present work, we take a further step in this classification by exploring the fate of the $\mathbb{Z}_2$ discrete symmetries of the two bosonic CFTs under fermionization.  More precisely, we classify the inequivalent lifts of non-anomalous bosonic $\mathbb{Z}_2$ symmetries to the fermionic theories obtained by fermionizing $V^{D_{16}^{+}}$ and $V^{E_8\oplus E_8}$. Depending on the anomaly structure of the parent bosonic theory, the lifted symmetries can be of order two or four. For each lift, we determine the preserved chiral subalgebra, construct the corresponding orbifold and identify the resulting CFT. In this way, we extend the known web of connections among the internal worldsheet CFTs of heterotic theories, providing the basic ingredients for the construction of a broader class of cobordisms \cite{Altavista:2026het} and cobordism junctions \cite{Altavista:2026sub} on the heterotic string landscape. Figure \ref{fig:extended_diagram} provides a pictorial summary of the resulting network of connections.

A further motivation for this work comes from the study of the fermionization procedure itself. While the fate of symmetries under orbifold constructions has been extensively studied in the literature \cite{Bhardwaj:2017xup,Tachikawa:2017gyf}, the explicit construction of symmetry lifts through fermionization has received comparatively less attention. Although the general tools to study how (generalized) symmetries of bosonic theories lift to their fermionic counterparts are already available in the literature \cite{Inamura_2023,Bhardwaj_2025}, their explicit implementation at the level of the CFT spectrum has mainly been explored only in specific examples, e.g. \cite{Gaiotto:2020iye}. To the best of our knowledge, a systematic classification of the possible lifts of bosonic symmetries through the fermionization procedure, together with the construction of the corresponding orbifolds, has not yet been carried out for a whole family of fermionic CFTs such as the one considered in this work.\\
We describe the general aspects of this procedure and its explicit implementation in a language accessible to physicists. In particular, we discuss how the anomaly structure of the parent bosonic theory determines the nature of the lifted symmetries and how their action can be computed on the untwisted and twisted sectors of the fermionic theory. Although in this work we focus on the chiral CFTs describing the internal sectors of heterotic string theories, the methods presented here are more general and can be applied to other examples.

In Section \ref{s:section2}, we review some general aspects of the two 
holomorphic bosonic CFTs describing the internal sectors of 
the two supersymmetric heterotic theories and their 
$\mathbb{Z}_2$ symmetries. We also provide a detailed description 
of the fermionization procedure leading to the internal CFTs 
of all the ten-dimensional non-supersymmetric heterotic theories. Section \ref{s:section3} constitutes the core of this work. We start by 
describing the general procedure for lifting bosonic 
$\mathbb{Z}_2$ symmetries to the fermionic theory obtained 
by fermionization. We then classify the bosonic $\mathbb{Z}_2$ 
symmetries that, despite belonging to the same conjugacy class 
of the automorphism group of the parent bosonic theory, can 
give rise to inequivalent symmetries in the fermionic theory. 
For a representative of each of the resulting classes, we 
explicitly compute the possible lifts, construct the 
corresponding orbifolds and identify the resulting models 
within the web of heterotic string theories. The results are summarized in Tables \ref{t:MAIN_TABLE_1} and \ref{t:MAIN_TABLE_2}. Finally, in Section \ref{s:section4} we discuss applications of the results to the construction of gauging interfaces, junctions of ten-dimensional heterotic theories, new heterotic branes, and compactifications with discrete $\mathbb{Z}_2$ Wilson lines.

\section{The web of heterotic theories}
\label{s:section2}
After the construction of the supersymmetric heterotic string  theories \cite{Gross:1985ghj, GROSS:1985253, Gross:1985rr} and their generalization to non-supersymmetric models  \cite{Alvarez-Gaume:1986ghj, Dixon:1986iz, Kawai:1986vd, Seiberg:1986by}, the question of whether the resulting classification was exhaustive remained open until the recent work of Boyle Smith, Lin, Tachikawa and Zheng \cite{BoyleSmith:2023xkd}. Earlier classifications of heterotic string theories relied, in particular, on the free-fermionic construction of the internal sector and on the enumeration of consistent GSO projections. However, these constructions did not exclude the existence of more exotic models beyond the free-fermionic and lattice formulations.\\
The key observation underlying the classification of \cite{BoyleSmith:2023xkd} is that additional GSO projections, that do not affect the spin structure associated with the right-moving sector, can be incorporated directly into the definition of the internal CFT. More precisely, the matter sector of a ten-dimensional heterotic string theory can be formulated as the product
\begin{equation}
    \mathcal{T}_{het}\, = \, \mathcal{T}_{10d} \otimes \mathcal{T}_{\mathrm{int}} \, ,
\end{equation}
where $\mathcal{T}_{10d}$ is the $\mathcal{N}=(0,1)$ supersymmetric sigma model describing the ten-dimensional non-compact spacetime, with central charges $(c_L,c_R)=(10,15)$, while $\mathcal{T}_{\mathrm{int}}$ is a purely chiral CFT with central charges $(c_L,c_R)=(16,0)$. The  GSO projection is implemented by summing over the common spin structure of the internal and ten-dimensional sectors\\
The classification of ten-dimensional heterotic string theories  can therefore be reformulated as the classification of unitary chiral CFTs at central charge $c_L=16$ that can be used to construct the internal sector. To establish the completeness of this classification, the authors exploit the invertibility of the modern bosonization/fermionization procedure, which relates bosonic CFTs to fermionic ones using non-anomalous $\mathbb{Z}_2$ global symmetries.
The starting point in the classification is the existence of only two unitary, holomorphic bosonic CFTs at central charge $c_L=16$: the lattice CFTs associated with the even self-dual lattices $E_8 \oplus E_8$ and $D_{16}^{+}$. By classifying their non-anomalous $\mathbb{Z}_2$ symmetries and performing fermionization with respect to each of them, one obtains all genuinely fermionic internal CFTs at $c_L=16$. Together with their bosonic counterparts, these exhaust the possible internal CFTs underlying ten-dimensional heterotic string theories.\\
In this section, we provide a detailed review of the classification of the non-anomalous $\mathbb{Z}_2$ symmetries of the two chiral bosonic CFTs and of the corresponding fermionization procedures to recover the complete classification.

\subsection{The bosonic CFTs at $c_L=16$}
The classification of holomorphic bosonic CFTs with central charge $c=16$, \cite{Dong:2002mas, BoyleSmith:2023xkd}, identifies precisely two theories, described by the lattice Vertex Operator Algebras (VOAs) $V^{E_8\oplus E_8}$ and $V^{D_{16}^+}$. In this section, we briefly review their construction and summarize their non-anomalous conjugacy classes of $\mathbb{Z}_2$ symmetries.\\
A common description of the two theories is provided in terms of $16$ holomorphic free bosons $\phi^I(z)$, $I=1,\ldots,16$, giving rise to $16$ holomorphic $u(1)$ currents of conformal weight $1$, with the standard OPE
    \begin{equation}
        \partial \phi^I (z) \partial \phi^I(w) = - \frac{\delta^{IJ}}{(z-w)^2}\, ,
    \end{equation}
together with the entire set of vertex operators
    \begin{equation}
        \mathcal{V}_k (z) = c_k : e^{i k \cdot \phi(z)}
    \end{equation}
having conformal weight $\frac{k^2}{2}$, and momentum $k$ taking value in one of the two even unimodular lattices $D_{16}^+$ and $E_8 \oplus E_8$, respectively. \\
The lattice $D_{16}^+$ consists of the root lattice of $so(32)_1$ and one of its spinor weight cosets:
\begin{equation}
    D_{16}^+ = D_{16} \cup (D_{16}+s),
\end{equation}
where 
\begin{equation}
D_{16}= \left\lbrace (x_1,...,x_{16}) \in \mathbb{Z}^{16} \vert \sum_i x_i \in 2 \mathbb{Z} \right\rbrace \, , 
\end{equation}
and
\begin{equation}
    s= \left( \frac{1}{2},..., \frac{1}{2}\right) \in \mathbb{R}^{16}\, .
\end{equation}
The lattice $E_8$ can be constructed using the root lattice of $so(16)_1$ and one of its spinorial modules. In particular, we have:
\begin{equation}
    E_8 = D_8 \cup (D_8 +s)
\end{equation}
where 
\begin{equation}
D_{8}= \left\lbrace (x_1,...,x_{8}) \in \mathbb{Z}^8 \vert \sum_i x_i \in 2 \mathbb{Z} \right\rbrace
\end{equation}
and
\begin{equation}
    s= \left( \frac{1}{2},..., \frac{1}{2}\right) \in \mathbb{R}^{8}.
\end{equation}
It follows that the lattice $E_8 \oplus E_8$ can be written in the form
\begin{equation}
    E_8 \oplus E_8 = \left[ D_8 \cup (D_8 +s)\right] \oplus \left[ D_8 \cup (D_8 +s)\right].
\end{equation}
An alternative description of the two theories can be obtained starting from the theory $F(32)$ of $32$ free chiral Majorana fermions $\psi^i$, $i=1,...,32$, of conformal weight $\frac{1}{2}$, and by gauging either the symmetry $\mathbb{Z}_2= \langle (-1)^F \rangle$, where $(-1)^F$ acts with a minus sign on all $32$ chiral fermions, to obtain $V^{D_{16}^+}$, or the symmetry $\mathbb{Z}_2 \times \mathbb{Z}_2= \langle (-1)^{F_1} \, , \, (-1)^{F_2}  \rangle$, where $(-1)^{F_1}$ and $(-1)^{F_2}$ act with a sign minus on the first and second sets of $16$ fermions, respectively, to obtain $V^{E_8\oplus E_8}$. \\
In Appendices \ref{a:D16_appendix} and \ref{a:E8E8_appendix} we provide details of the two relevant lattices used in the computations throughout this paper. \\
In \cite{BoyleSmith:2023xkd}, the authors use the Kac's theorem \cite{Kac1994} to classify the inequivalent order-two inner automorphisms of the simple Lie algebras $so(32)$ and $e_8$. The classification of the corresponding $\mathbb{Z}_2$ symmetries of the full CFTs requires, however, a further analysis of the possible lifts of these automorphisms to the entire spectrum of the theories. In particular, while for $V^{E_8 \oplus E_8}$ such lifts are uniquely determined by their action on the affine currents, for $V^{D_{16}^+}$ additional obstructions and ambiguities may arise due to the presence of the spinorial module. Moreover, in the case of $V^{E_8 \oplus E_8}$, one must also take into account the order-two outer automorphism $\sigma$ exchanging the two identical 
$E_8$ factors, namely
\begin{equation}
    \sigma \, : \quad 
    \mathcal{V}_{(k_1,k_2)}
    \, \longmapsto \,
    \mathcal{V}_{(k_2,k_1)} \, ,
\end{equation}
where $k_1,k_2 \in E_8$. This symmetry preserves the diagonal affine subalgebra $(e_8)_2$. By combining these considerations with the analysis of the corresponding anomalies, the authors obtain a complete classification of non-anomalous $\mathbb{Z}_2$ symmetries of the two bosonic theories, up to conjugation in their respective automorphism groups. The result are four conjugacy classes for each bosonic theory, with representatives:
\begin{equation}
   \langle 0 \rangle_1 \, \, \, , \, \, \, \langle 4 \rangle \, \, \, , \, \, \, \langle 8 \rangle \, \, \, , \, \, \, \langle 0,16 \rangle_0 
\end{equation}
in the case of $V^{D^+_{16}}$, and 
\begin{equation}
    a_1 \, \, \, , \, \, \, a_1a_2 \, \, \, , \, \, \, b_1b_2 \, \, \, , \, \,\, \sigma
\end{equation}
in the case of $V^{E_8 \oplus E_8}$.\\
With the exception of the exchange symmetry $\sigma$, a representative of each of these conjugacy classes admits a description in terms of a lattice shift. More precisely, to each such representative one can associate a shift vector $x \in \mathbb{R}^{16}$, which completely determines its action on the spectrum of the theory. In particular, the corresponding symmetry acts trivially on the Cartan currents and by multiplication by a $U(1)$ phase on the vertex operators $\mathcal{V}_k$ with lattice momenta $k$:
\begin{equation}
    \mathbb{Z}_2 \, \, \, \, : \quad 
    \mathcal{V}_k \, \, \, \longmapsto \, \, \, 
    e^{2 \pi i x \cdot k} \mathcal{V}_k \, .
\end{equation}
Denoting by $\Lambda$ the momentum lattice of the theory, the requirement that the symmetry is of order two implies
\begin{equation}
    2x \in \Lambda^* \, , \qquad x \notin \Lambda^* \, .
\end{equation}
Since the two lattices under consideration are self-dual, these conditions can equivalently be expressed in terms of $\Lambda$ itself. Furthermore, the absence of a $\mathbb{Z}_2$ anomaly requires
\begin{equation}
    x^2 \in \mathbb{Z} \, .
\end{equation}
The invariant Lie subalgebra can be directly determined from the shift vector: in addition to the Cartan generators, it contains precisely those root generators associated with roots $\alpha$ satisfying
\begin{equation}
    x \cdot \alpha \in \mathbb{Z} \, .
\end{equation}
In Table \ref{tab:Z2_symmetries_bosonic}, we summarize the four inequivalent non-anomalous $\mathbb{Z}_2$ symmetries of each bosonic theory, specifying their preserved affine subalgebras and, whenever applicable, the lattice shift vector associated with a representative of each conjugacy class. These symmetries constitute the starting point for the construction of chiral fermionic CFTs with central charge $c=16$ via fermionization.

\begin{table}[h!]
    \centering
    \resizebox{\textwidth}{!}{%
    \begin{tabular}{|c|c|c|c|}
    \hline
    \textbf{Theory} & \textbf{generator} & $x \in \mathbb{R}^{16}$ & \textbf{Preserved subalgebra} \\
        \hline
    $V^{D_{16}^+}$ & $\langle 0 \rangle_1 $ & $(1,0,0,0,0,0,0,0, 0,0,0,0,0,0,0,0)$ & $so(32)_1$ \\
    \hline
     $V^{D_{16}^+}$ & $\langle 4 \rangle $ & $ \frac{1}{2}(1,1,1,1,0,0,0,0, 0,0,0,0,0,0,0,0)$ & $so(8)_1 \oplus so(24)_1$ \\
    \hline
     $V^{D_{16}^+}$ & $\langle 8 \rangle $ & $\frac{1}{2}(1,1,1,1,1,1,1,1, 0,0,0,0,0,0,0,0)$ & $so(16)_1 \oplus so(16)'_1$ \\
    \hline
     $V^{D_{16}^+}$ & $\langle 0,16 \rangle_0 $ & $\frac{1}{4}(1,1,1,1,1,1,1,1, 1,1,1,1,1,1,1,1)$ & $u(1) \oplus su(16)$ \\
    \hline
    $V^{E_8 \oplus E_8}$ & $\langle a_1 \rangle$ & $\frac{1}{4}(-1,-1,-1,-1,-1,-1,-1,3; 0,0,0,0,0,0,0,0)$ & $so(16)_1 \oplus e'_8$ \\
    \hline
    $V^{E_8 \oplus E_8}$ & $\langle a_1 a_2 \rangle$ & $\frac{1}{4}(-1,-1,-1,-1,-1,-1,-1,3, -1,-1,-1,-1,-1,-1,-1,3)$ & $so(16)_1 \oplus so(16)'_1$ \\
    \hline
    $V^{E_8 \oplus E_8}$ & $\langle b_1 b_2 \rangle$ & $ \frac{1}{4}(1,-1,-1,-1,-1,-1,-1,1; 1,-1,-1,-1,-1,-1,-1,1)$ & $su(2)_1 \oplus e_7 \oplus su(2)'_1 \oplus e_7'$ \\
    \hline
    $V^{E_8 \oplus E_8}$ & $\langle \sigma \rangle$ & $e_8 \, \, \leftrightarrow \, \, e_8'$ & $e_{8,2}$ \\
    \hline
    \end{tabular}%
    }
    \caption{Summary of the conjugacy classes of $\mathbb{Z}_2$ symmetries 
of the two bosonic theories $V^{E_8 \oplus E_8}$ and 
$V^{D_{16}^+}$. In the second column, we report a representative 
generator of each conjugacy class and, in the third column, 
the corresponding shift vector, whenever applicable. 
For $V^{D_{16}^+}$, the subscripts $0$ and $1$ attached to 
some $\mathbb{Z}_2$ generators distinguish the two possible 
lifts of the corresponding algebra automorphism, differing 
by an overall minus sign in their action on the spinorial 
module. In the last column, we report the affine subalgebra 
preserved by each symmetry.}
    \label{tab:Z2_symmetries_bosonic}
\end{table}

\subsection{Fermionization}
\label{s:fermionization}
In this subsection, we review the main aspects of the 
fermionization procedure, which allows us to construct a 
fermionic theory defined on a spin manifold starting from 
a bosonic one, and fix the conventions used throughout 
the manuscript. We then review the application of this 
procedure to the internal CFTs of the two supersymmetric 
heterotic string theories, $Spin(32)/\mathbb{Z}_2$ and 
$E_8 \times E_8$, showing how all the non-supersymmetric 
ten-dimensional heterotic string theories can be obtained 
in this way. \\
Let us start by considering a two-dimensional bosonic CFT $A$ with a non-anomalous $\mathbb{Z}_2=\langle g\rangle$ symmetry. The Hilbert space of the theory and its $g$-twisted sector can be decomposed according to the eigenvalues of $g$ as follows:
\begin{equation}
    \mathcal{H}^A \, = \, S \, \oplus \, T \, , 
\end{equation}
\begin{equation}
    \mathcal{H}^A_{g} \, = \, U \, \oplus \, V \, . 
\end{equation}
Here, $S$ and $T$ denote the subspaces of the untwisted Hilbert space $\mathcal{H}^A$ consisting of states that are even and odd under the action of $g$, respectively. Similarly, the $g$-twisted Hilbert space $\mathcal{H}^A_g$ admits an analogous decomposition, where $U$ and $V$ consist of $g$-twisted states that are even and odd under the action of $g$, respectively.\\
Since the $\mathbb{Z}_2$ symmetry is non-anomalous, it can be gauged to construct the orbifold theory
\begin{equation}
D \, = \, A \, / \, \mathbb{Z}_2 \, .
\end{equation}
The orbifold procedure gives rise to a new theory $D$ equipped with a non-anomalous quantum symmetry given by the Pontryagin dual $\hat{\mathbb{Z}}_2 \equiv \operatorname{Hom}(\mathbb{Z}_2,U(1))$, which in this case is again isomorphic to $\mathbb{Z}_2$, i.e. $\hat{\mathbb{Z}}_2 \cong \mathbb{Z}_2$, and whose generator we denote by $\hat{g}$. The spectrum of the orbifold theory is obtained by reorganizing the states of the untwisted and $g$-twisted sectors of the parent theory into the untwisted and $\hat{g}$-twisted sectors of $D$ as follows:
\begin{equation}
\begin{split}
& \mathcal{H}^D \, = \, S \, \oplus \, U \, , \\
& \mathcal{H}^D_{\hat{g}} \, = \, T \, \oplus \, V \, .\\
\end{split}
\label{e:D_Hilbert_spaces}
\end{equation}
The quantum symmetry acts with eigenvalue $+1$ on states originating from the untwisted sector of $A$, namely those in $S$ and $T$, and with eigenvalue $-1$ on states originating from the $g$-twisted sector, namely those in $U$ and $V$. Gauging the quantum symmetry $\hat{\mathbb{Z}}_2$ of $D$ therefore reverses the original orbifold procedure, recovering the parent theory $A = D / \hat{\mathbb{Z}}_2$.

We now turn to the fermionization procedure, which can be applied to the theory $A$ using its non-anomalous $\mathbb{Z}_2$ symmetry and to the theory $D$ using its corresponding quantum symmetry $\hat{\mathbb{Z}}_2$. Let us describe the details of the construction for the theory $A$. \\
The first step consists in placing the bosonic theory $A$ on a spin manifold $(\Sigma,\rho)$ and stacking it with the invertible topological Arf theory $\mathcal{T}_{Arf}$ \cite{Karch:2019lnn}. The latter, as explained in more detail below, is equipped with a $\mathbb{Z}_2$ symmetry generated by its fermion parity $(-1)^{F_{Arf}}$. The next step in the fermionization procedure consists in gauging the diagonal $\mathbb{Z}_2$ symmetry generated by $g(-1)^{F_{Arf}}$, where $g$ denotes the generator of the original $\mathbb{Z}_2$ symmetry of $A$. The resulting fermionic theory is therefore given by\footnote{Notice that the convention adopted here for the fermionization procedure differs slightly from the one used in \cite{BoyleSmith:2023xkd}. In particular, the fermionic theories obtained using the two conventions differ by stacking with the Arf theory, namely $F^A= F'^A \times Arf$, where $F'^A$ denotes the fermionic theory obtained using 
the convention of \cite{BoyleSmith:2023xkd}.}
\begin{equation}
    F^A \, = \, \left( A \times \mathcal{T}_{Arf}\right)\, / \, \mathbb{Z}^{diag}_2.
\end{equation}
The resulting fermionic theory admits a $\mathbb{Z}_2^F$ 
symmetry associated with the fermion parity operator $(-1)^F$. 
Depending on the choice of spin structure along the spatial 
circle $S^1$, the states of the theory belong to either the 
Neveu-Schwarz (NS) sector or the Ramond (R) sector, 
corresponding, respectively, to antiperiodic and periodic 
boundary conditions for the fermions. Within each sector, 
the action of $(-1)^F$ induces a further decomposition 
into states of even and odd fermion parity. The corresponding 
organization of the spectrum is reported in Table 
\ref{t:Hilbert_spaces}.

\begin{table}[h!]
\centering
\begin{tikzpicture}[
    every node/.style={inner sep=0pt},
    arrow/.style={<->, >=Stealth, thick,
                  shorten >=3pt, shorten <=3pt}
]

\node (A) {
\begin{tabular}{|c|c|c|}
\hline
\multicolumn{3}{|c|}{\textbf{Theory $A$}}\\
\hline
$g$ & Untwisted & $g$-twisted \\ \hline
+1 & {\color{green}{S}} & {\color{red}{U}} \\ \hline
-1 & {\color{blue}{T}} & V \\ \hline
\end{tabular}
};

\node[right=2.8cm of A] (D) {
\begin{tabular}{|c|c|c|}
\hline
\multicolumn{3}{|c|}{\textbf{Theory $D$}}\\
\hline
$\hat{g}$ & Untwisted & $\hat{g}$-twisted \\ \hline
+1 & {\color{green}{S}} & {\color{blue}{T}} \\ \hline
-1 & {\color{red}{U}} & V \\ \hline
\end{tabular}
};

\node[below=1.8cm of A] (FA) {
\begin{tabular}{|c|c|c|}
\hline
\multicolumn{3}{|c|}{\textbf{Theory $F^A$}} \\
\hline
$(-1)^F$ & NS & R \\ \hline
+1 & {\color{green}{S}} & {\color{red}{U}} \\ \hline
-1 & V & {\color{blue}{T}} \\ \hline
\end{tabular}
};

\node[below=1.8cm of D] (FD) {
\begin{tabular}{|c|c|c|}
\hline
\multicolumn{3}{|c|}{\textbf{Theory $F^D$}}\\
\hline
$(-1)^F$ & NS & R \\ \hline
+1 & {\color{green}{S}} & {\color{blue}{T}} \\ \hline
-1 & V & {\color{red}{U}} \\ \hline
\end{tabular}
};

\draw[arrow] (A.east) -- (D.west)
node[midway, above=4pt, font=\small]
{$\mathbb{Z}_2$ orbifold};

\draw[arrow] (A.south) -- (FA.north)
node[midway, right=5pt, align=center, font=\small]
{Fermionization/\\Bosonization};

\draw[arrow] (D.south) -- (FD.north)
node[midway, left=5pt, align=center, font=\small]
{Fermionization/\\Bosonization};

\draw[arrow] (FA.east) -- (FD.west)
node[midway, above=4pt, font=\small]
{$\times Arf$};

\end{tikzpicture}

\caption{Organization of the Hilbert space sectors of the 
bosonic theory $A$, its $\mathbb{Z}_2$ orbifold $D$, and 
the corresponding fermionized theories $F^A$ and $F^D$. 
The arrows indicate the relations between the four theories 
through orbifolding, fermionization/bosonization, and 
stacking with the Arf theory.}
\label{t:Hilbert_spaces}
\end{table}

Applying the same fermionization procedure to the theory $D$ with respect to its quantum symmetry $\hat{\mathbb{Z}}_2$, we obtain a second fermionic theory $F^D$, whose spectrum is also reported in Table \ref{t:Hilbert_spaces}. As can be seen from the table, the two fermionic theories $F^A$ and $F^D$ have identical NS sectors, while the fermion parity assignments in their Ramond sectors are reversed. The two theories are therefore related to each other by stacking with the Arf theory.

In the following, we describe how the partition functions of the fermionic theories can be constructed from those of their parent bosonic theories, reproducing the organization of the spectrum discussed above.

Let us begin by introducing the topological Arf theory $\mathcal{T}_{Arf}$, whose name reflects the fact that its partition function on a closed two-dimensional surface $\Sigma$ equipped with a spin structure $\rho$ is determined by the corresponding Arf invariant:
\begin{equation}
    Z_{Arf} \left[ \Sigma , \rho \right] \, = \, e^{i \pi Arf \left[ \rho \right]}.
\end{equation}
In order to define the quantity $Arf \left[ \rho \right]$, let us consider the quadratic refinement associated with the spin structure $\rho$,
\begin{equation}
    \tilde{q} \, \,: \, \, H^1(\Sigma,\mathbb{Z}_2) 
    \longmapsto \mathbb{Z}_2 \, ,
\end{equation}
defined by
\begin{equation}
    \tilde{q} \, (a) \, = \, \, \begin{cases} &
        0 \quad \text{if the spin structure around A is anti-periodic (NS)} \\ &
        1 \quad \text{if the spin structure around A is periodic (R)} \\
    \end{cases} \, \,  ,
\end{equation}
where $A \in H_1 \left( \Sigma, \mathbb{Z} \right)$  is the homology class Poincaré dual to $a \in H^1 \left( \Sigma, \mathbb{Z}_2 \right)$. The function $\tilde{q}$ defines a quadratic refinement of the mod-$2$ intersection pairing, namely it satisfies
\begin{equation}
    \tilde{q}(a+b) - \tilde{q}(a)-\tilde{q}(b) = \int_{\Sigma} a \cup b \quad \quad \quad \text{mod} \,  2 \, .
\end{equation}
In terms of the function $\tilde{q}$, the Arf invariant is defined through the normalized sum
\begin{equation}
    (-1)^{Arf (\Sigma, \rho)} = \frac{1}{\sqrt{\vert H^1 (\Sigma, \mathbb{Z}_2) \vert}} \, \sum_{a \in H^1 (\Sigma, \mathbb{Z}_2)} (-1)^{\tilde{q}(a)}.
    \label{e:Arf_invariant_cohomology}
\end{equation}

\begin{figure}[h!]
    \centering
    \includegraphics[width=0.4\linewidth]{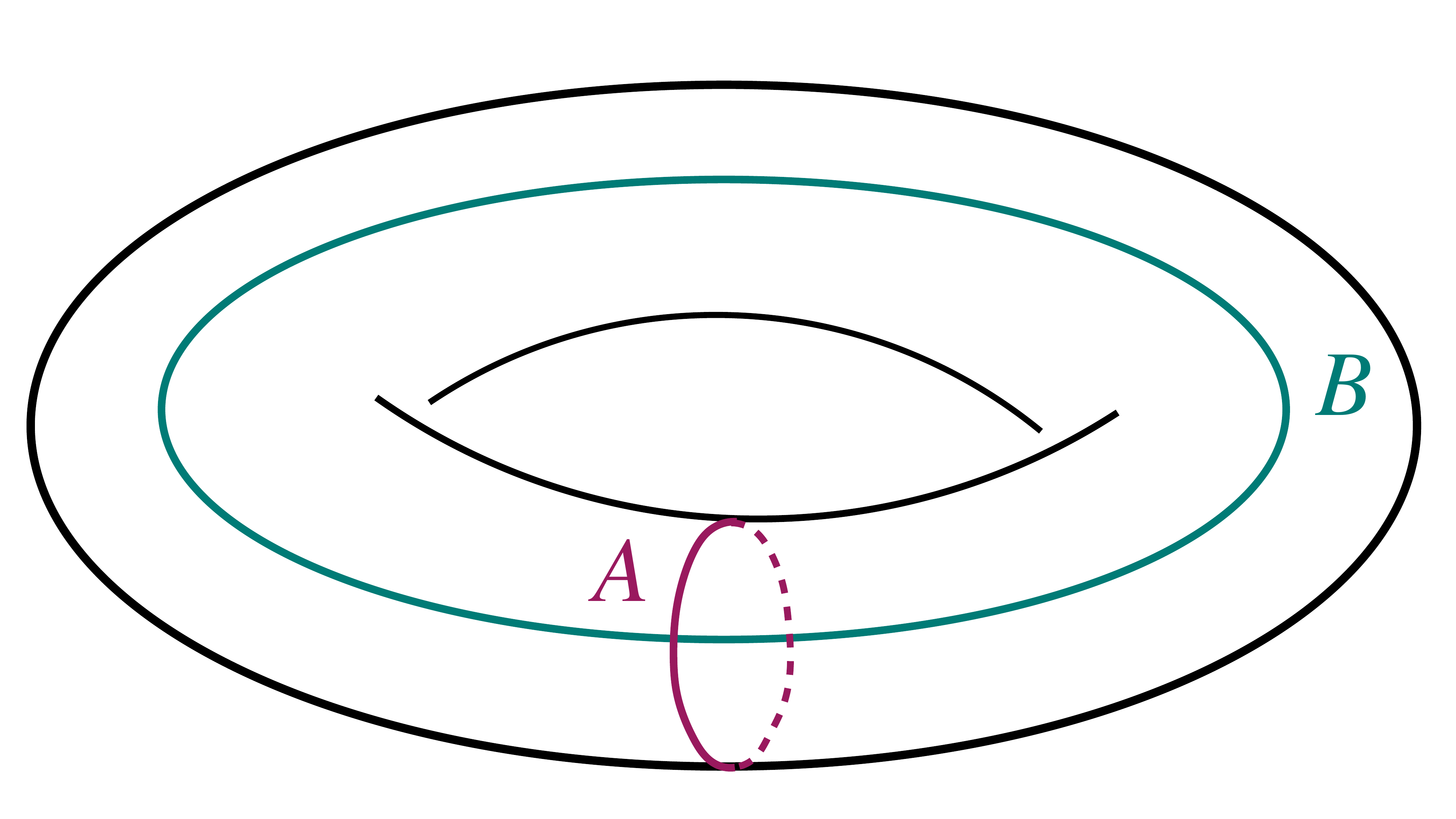}
    \caption{Basis cycles of $H_1 (T^2, \mathbb{Z}_2)$ \, ,}
    \label{f:torus}
\end{figure}

\begin{figure}[h!]
    \centering
    \includegraphics[width=0.8\linewidth]{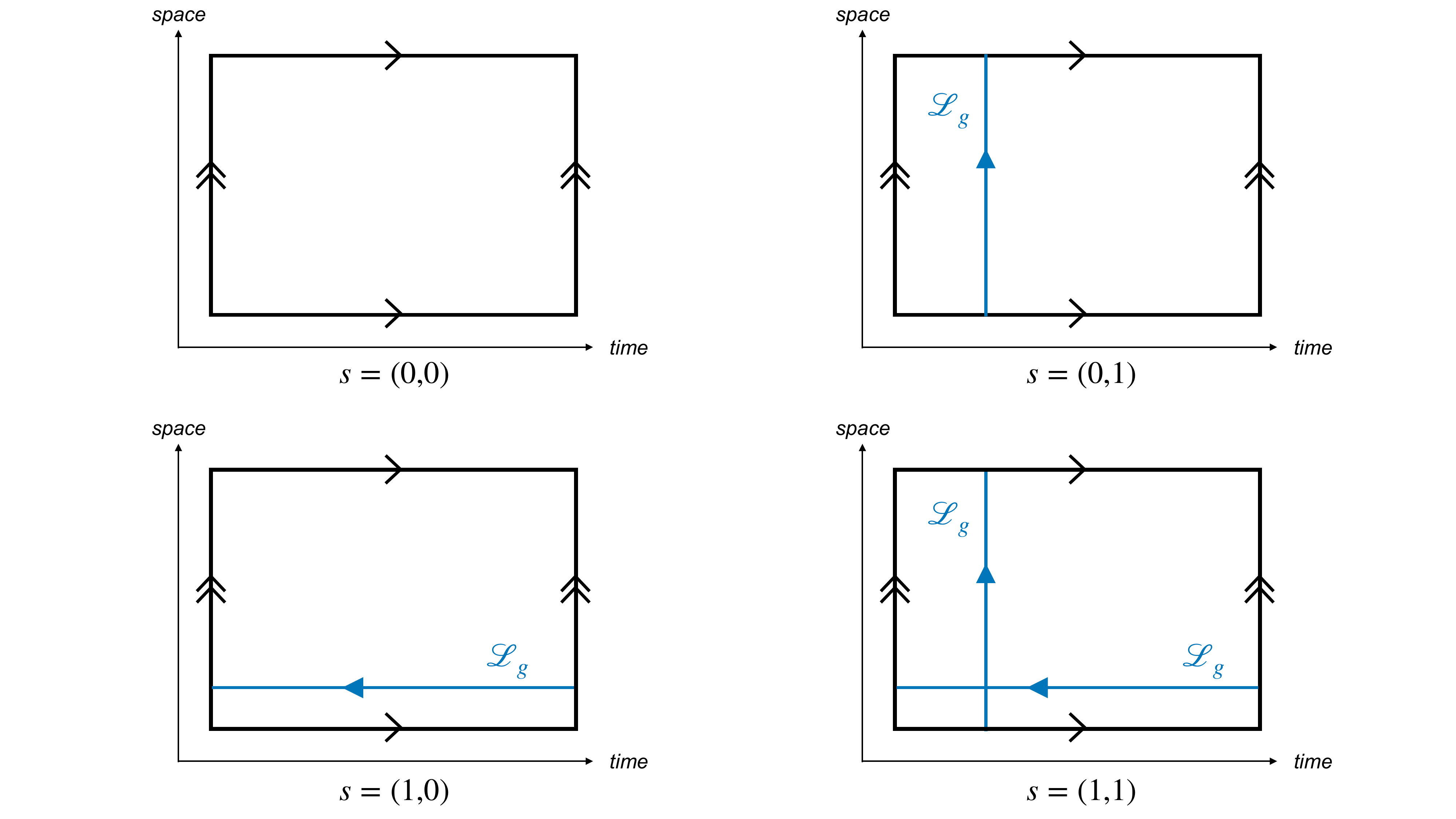}
    \caption{Background vectors $s$ associated with the four possible 
configurations of the topological defect line $\mathcal{L}_g$ 
on the torus.}
    \label{f:twist_twin}
\end{figure}

Let us apply this definition to the case of the torus $\Sigma=T^2$, whose first cohomology group is defined by the elements $H^1 \left( T^2, \mathbb{Z}_2 \right)= \left\lbrace 0, a, b, a+b \right\rbrace$, where $a$ and $b$ denote the cohomology classes Poincaré dual to the two fundamental $1$-cycles $A$ and $B$ shown in Figure \ref{f:torus}. Along each of these cycles, fermions can satisfy either periodic (R) or antiperiodic (NS) boundary conditions, giving rise to four distinct spin structures on $T^2$:
\begin{equation}
    \begin{split}
        \rho \, \, \, = \, \, \, NS-NS \, , \quad NS-R \, , \quad R-NS \, , \quad R-R \, .
    \end{split}
\end{equation}
with associated $Arf$ invariants computed using the formula \eqref{e:Arf_invariant_cohomology}
\begin{equation}
    \begin{split}
        & (-1)^{Arf(T^2, NS-NS)} = \frac{1}{2} \left( 1+1+1-1\right) =+1 \\
        & (-1)^{Arf(T^2, NS-R)} = \frac{1}{2} \left( 1+1-1+1\right) =+1 \\
        & (-1)^{Arf(T^2, R-NS)} = \frac{1}{2} \left( 1-1+1+1\right) =+1 \\
        & (-1)^{Arf(T^2, R-R)} = \frac{1}{2} \left( 1-1-1-1\right) =-1 \, . \\
    \end{split}
\end{equation}
As discussed above, the Arf theory $\mathcal{T}_{Arf}$ is equipped with a $\mathbb{Z}_2$ symmetry generated by the fermion parity operator $(-1)^{F_{Arf}}$. In the language of topological defect lines (TDLs), this symmetry is implemented by a topological line $\mathcal{L}_{(-1)^{F_{Arf}}}$, whose insertion corresponds to a fermion parity twist. Once we fix a reference spin structure, let us take $\rho_0=NS-NS$, the remaining spin structures can be obtained by coupling the theory to different background $\mathbb{Z}_2$ gauge fields. In the language of TDLs, this corresponds to inserting the fermion parity line $\mathcal{L}_{(-1)^F}$ along the non-trivial cycles of $T^2$. In particular, the reference spin structure $\rho_0$ corresponds to the trivial background, represented by the absence of topological line insertions along either of the two non-trivial cycles of the torus. We denote this choice through the vector $\rho = \rho_0=(\tilde{q}(a), \tilde{q}(b))=(0,0)$, where the first entry indicates the periodicity around the space-like $S^1$ and the second entry around the time-like $S^1$. 
The R–R spin structure can be represented by inserting two TDLs $\hat{\mathcal{L}}_{(-1)^{F_{Arf}}}$ along the two independent $S^1$ cycles of the torus. The corresponding vector is $\rho=(1,1)$. 
Finally, the R-NS and NS-R sectors are obtained by inserting a single non-trivial line $\mathcal{L}_{(-1)^{F_{Arf}}}$ along the space-like (A cycle) and the time-like $S^1$ (B cycle) of the torus, respectively. The corresponding vectors are $\rho=(1,0)$ and $\rho=(0,1)$. 
Let us discuss now how to compute the partition functions of the fermionic theory following the fermionization construction. The first step of the procedure consists in coupling the bosonic theory $A$ to the $Arf$ theory $\mathcal{T}_{Arf}$ on the torus for each possible choice of the spin structure:
\begin{equation}
    Z^A \left[ T^2 \right] \, \times \, Z_{Arf} \left[ T^2 , \rho \right].
    \label{e:coupling_A_Arf}
\end{equation}
The second step of the fermionization procedure consists of gauging the diagonal $\mathbb{Z}_2$ symmetry of the theory $A \times \mathcal{T}_{Arf}$, generated by $g(-1)^{F_{Arf}}$. To implement this gauging, we first need to specify how the coupling in \eqref{e:coupling_A_Arf} is modified in the presence of a non-trivial background for the $\mathbb{Z}_2=\langle g\rangle$ symmetry of $A$. On the torus $T^2$, a flat $\mathbb{Z}_2$ background gauge field is characterized by an element $s\in H^1(T^2,\mathbb{Z}_2)$, which can be represented by a pair $s=(s_1,s_2)$, with $s_i\in{0,1}$. The two components specify the $\mathbb{Z}_2$ holonomies along the spatial and temporal $S^1$ cycles of the torus, respectively. In the language of topological defect lines, a non-trivial holonomy corresponds to the insertion of the symmetry defect $\mathcal{L}_g$ along the Poincaré-dual cycle. The four possible configurations are illustrated in Figure \ref{f:twist_twin}.
In the presence of a background $s$, the partition function of the Arf theory is evaluated on the shifted spin structure $\rho+s$, namely
\begin{equation}
    Z_{Arf} \left[ T^2, \rho ; s \right] = e^{i \pi Arf[T^2, \rho+s]} \, .
\end{equation}

Having specified this coupling, the diagonal $\mathbb{Z}_2$ gauging is implemented by summing over all possible background configurations $s\in H^1(T^2,\mathbb{Z}_2)$. The partition function of the resulting fermionic theory $F^A$, for a given spin structure $\rho$, is therefore
\begin{equation}
    Z^{F^A} \left[ T^2, \rho \right] = \frac{1}{2} \sum_{s_i=0,1} Z^A \left[ T^2 \right]^{s_2}_{s_1} \, \, Z_{Arf} \left[ T^2, \rho ; s \right] \, .
\end{equation}
The function $Z^A \left[ T^2 \right]_{s_1}^{s_2}$ is the $g^{s_1}$-twisted $g^{s_2}$-twining partition function of the theory A
\begin{equation}
    Z^A \left[ T^2 \right]_{s_1}^{s_2} = Tr_{\mathcal{H}^A_{g^{s_1}}} \left[ q^{L_0-c/24} g^{s_2} \right].
\end{equation}
For all the possible choices of the spin structure the resulting partition functions are
\begin{equation}
    \begin{split}
        & Z^{F^A} \left[ T^2, AA \right] = \frac{1}{2} \left[ Z^A \left[ T^2 \right] +Z^A \left[ T^2 \right]^1_0+Z^A \left[ T^2 \right]^0_1-Z^A \left[ T^2 \right]^1_1 \right] = Z_S + Z_V \\
        & Z^{F^A} \left[ T^2, AP \right] = \frac{1}{2} \left[ Z^A \left[ T^2 \right] +Z^A \left[ T^2 \right]^1_0-Z^A \left[ T^2 \right]^0_1+Z^A \left[ T^2 \right]^1_1 \right] = Z_S - Z_V \\
        & Z^{F^A} \left[ T^2, PA \right] = \frac{1}{2} \left[ Z^A \left[ T^2 \right] -Z^A \left[ T^2 \right]^1_0+Z^A \left[ T^2 \right]^0_1+Z^A \left[ T^2 \right]^1_1 \right] = Z_T + Z_U \\
        & Z^{F^A} \left[ T^2, PP \right] = \frac{1}{2} \left[- Z^A \left[ T^2 \right] +Z^A \left[ T^2 \right]^1_0+Z^A \left[ T^2 \right]^0_1+Z^A \left[ T^2 \right]^1_1 \right] = -Z_T + Z_U \\
    \end{split}
    \label{e:Z_FA}
\end{equation}
where in the last equations we used the expressions
\begin{equation}
    \begin{split}
        & Z^A \left[ T^2 \right] = Tr_{\mathcal{H}^A} \left[ q^{L_0-c/24}\right] = Tr_{\mathcal{H}_S } \left[ q^{L_0-c/24}\right] +Tr_{\mathcal{H}_T} \left[ q^{L_0-c/24}\right] = Z_S+Z_T \\
        & Z^A \left[ T^2 \right]_0^1 = Tr_{\mathcal{H}^A} \left[ q^{L_0-c/24} g \right] = Tr_{\mathcal{H}_S } \left[ q^{L_0-c/24}\right] -Tr_{\mathcal{H}_T} \left[ q^{L_0-c/24}\right] = Z_S-Z_T \\
        & Z^A \left[ T^2 \right]^0_1 = Tr_{\mathcal{H}^A_{g-twist}} \left[ q^{L_0-c/24}\right] = Tr_{\mathcal{H}_U } \left[ q^{L_0-c/24}\right] +Tr_{\mathcal{H}_V} \left[ q^{L_0-c/24}\right] = Z_U+Z_V \\
        & Z^A \left[ T^2 \right]^1_1 = Tr_{\mathcal{H}^A_{g-twist}} \left[ q^{L_0-c/24} g \right] = Tr_{\mathcal{H}_U } \left[ q^{L_0-c/24}\right] -Tr_{\mathcal{H}_V} \left[ q^{L_0-c/24}\right] = Z_U-Z_V .\\
    \end{split}
\end{equation}
Notice that these partition functions exactly reproduce the organization of the spectrum between the NS and R sectors, as well as between states with positive (bosons) and negative (fermions) fermion number, as summarized in Table \ref{t:Hilbert_spaces}. \\ An analogous construction allows us to obtain the partition functions of the fermionic theory $F^D$ from the bosonic data of the theory $D$.\\
\begin{figure}[h!]
    \centering
    \includegraphics[width=1\linewidth]{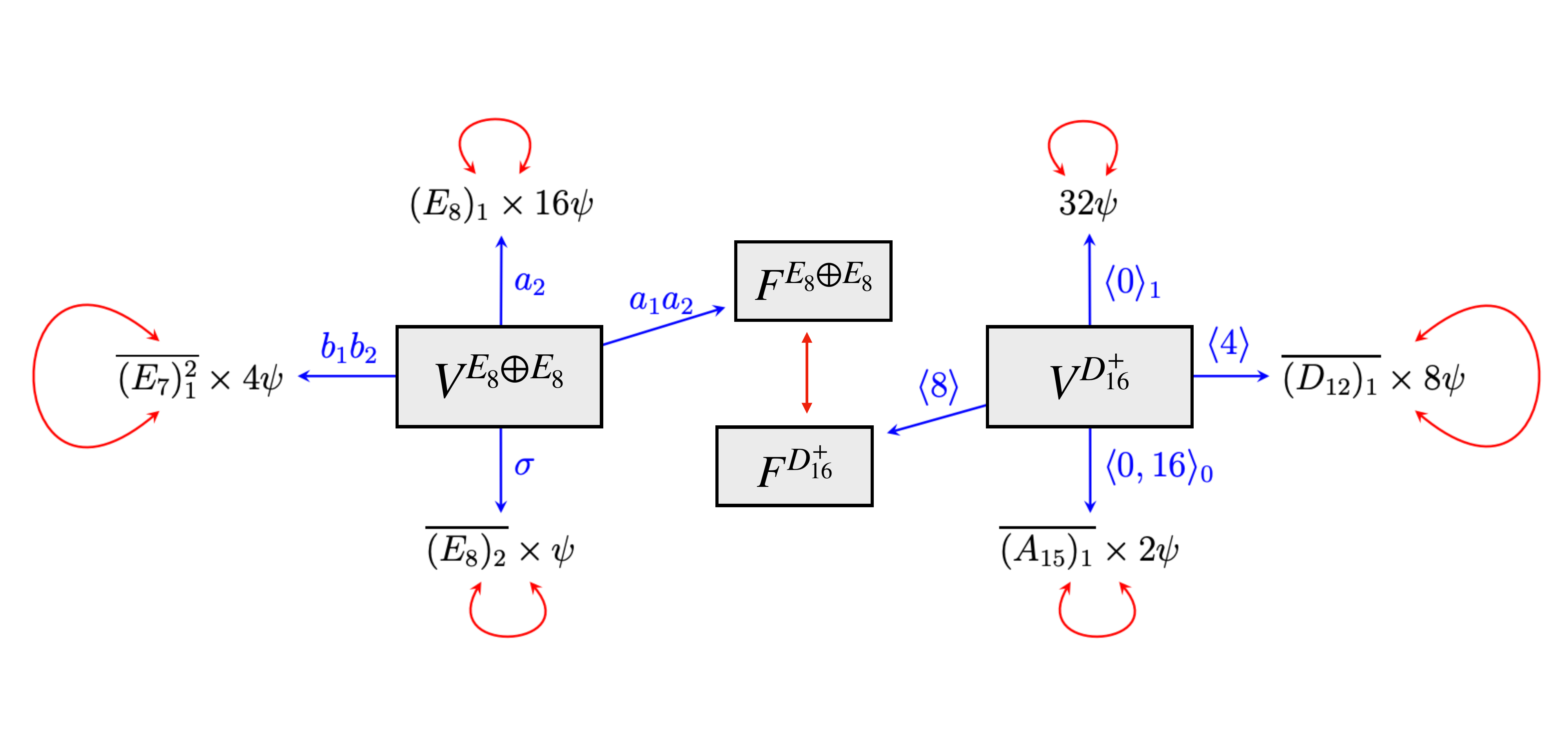}
    \caption{Analogue of Figure 3 in \cite{BoyleSmith:2023xkd}. The two large grey boxes contain the bosonic theories $V^{E_8 \oplus E_8}$ and $V^{D_{16}^+}$. Blue lines represent fermionization with respect to the inequivalent non-anomalous $\mathbb{Z}_2$ symmetries of the two theories, while red lines represent stacking with the Arf theory. All the resulting fermionic theories are invariant, up to isomorphism, under Arf stacking, except for $F^{E_8 \oplus E_8}$ and $F^{D_{16}^+}$, which are exchanged by this operation.}
    \label{fig:Tachikawa_web}
\end{figure}

Let us now apply the fermionization procedure described above to the two bosonic theories $A=V^{D_{16}^+}$ and $D=V^{E_8 \oplus E_8}$, using all the inequivalent non-anomalous $\mathbb{Z}_2$ symmetries summarized in Table \ref{tab:Z2_symmetries_bosonic}. In this way, one obtains the entire web of internal chiral CFTs describing the non-supersymmetric ten-dimensional heterotic string theories, as derived in \cite{BoyleSmith:2023xkd} and summarized in Figure \ref{fig:Tachikawa_web}. \\
Notice that the $\mathbb{Z}_2^g$ symmetry relating the theory $V^{D_{16}^+}$ to the theory $V^{E_8 \oplus E_8}$ through the orbifold procedure is generated by the element $g=\langle 8 \rangle$, in the notation of Table \ref{tab:Z2_symmetries_bosonic}. The corresponding quantum symmetry $\hat{\mathbb{Z}}_2^{\hat{g}}$, implementing the inverse orbifold procedure, is generated by the element $\hat{g}=a_1a_2$. As discussed above, the two fermionic theories obtained by fermionizing the corresponding bosonic theories with respect to these two dual symmetries are related by stacking with the Arf theory. We denote these two fermionic theories by $F^{D_{16}^+}$ and $F^{E_8 \oplus E_8}$, respectively, in order to emphasize their bosonic origin. For the remaining fermionizations, we adopt a notation reflecting their affine Lie algebras. Except for $F^{D_{16}^+}$ and $F^{E_8 \oplus E_8}$, all the fermionic theories obtained in this way are invariant, up to isomorphism, under stacking with the Arf theory. \\
In order to avoid possible confusion arising from the different conventions for fermionization, we explicitly compute the spectra of the fermionic theories $F^{D_{16}^+}$ and $F^{E_8 \oplus E_8}$, obtained by fermionization of the two bosonic theories $V^{D_{16}^+}$ and $V^{E_8 \oplus E_8}$ with respect to the symmetries $\mathbb{Z}_2^{\langle 8 \rangle}$ and $\mathbb{Z}_2^{a_1a_2}$, respectively,  using the formulas \eqref{e:Z_FA} and the analogue for the the theory $D$. We report the results in Table \ref{t:spectra_D16_E8E8}. All the spectra in these tables are decomposed into representations of the corresponding $\langle 8 \rangle$ and $a_1a_2$-preserved affine subalgebras, which in both cases are isomorphic to $so(16)_1 \oplus so(16)'_1$.
\begin{equation}
        \begin{split}
        & Z^{F^{D_{16}^+}} \left[ T^2, AA \right] = Tr_{\mathcal{H}_{NS}} \left[ q^{L_0-c/24} \right]  = \chi_0^{so(16)} \chi_0^{so(16)}  + \chi_s^{so(16)} \chi_s^{so(16)}  + 2 \chi^{so(16)}_v  \chi^{so(16)}_c  \, ,\\
        & Z^{F^{D_{16}^+}} \left[ T^2, AP \right] =  Tr_{\mathcal{H}_{NS}} \left[ q^{L_0-c/24} (-1)^F \right]=  \chi_0^{so(16)} \chi_0^{so(16)}  + \chi_s^{so(16)} \chi_s^{so(16)}  - 2 \chi^{so(16)}_v  \chi^{so(16)}_c  \, ,\\
        & Z^{F^{D_{16}^+}} \left[ T^2, PA \right] =  Tr_{\mathcal{H}_{R}} \left[ q^{L_0-c/24} \right]  = 2 \chi^{so(16)}_0 \chi^{so(16)}_s +\chi^{so(16)}_v \chi^{so(16)}_v +\chi^{so(16)}_c \chi^{so(16)}_c \, , \\
        & Z^{F^{D_{16}^+}} \left[ T^2, PP \right] =  Tr_{\mathcal{H}_{R}} \left[ q^{L_0-c/24} (-1)^F \right]  = 2 \chi^{so(16)}_0 \chi^{so(16)}_s -\chi^{so(16)}_v \chi^{so(16)}_v -\chi^{so(16)}_c \chi^{so(16)}_c\\
    \end{split}
    \label{e:Z_D16+}
\end{equation}
\begin{equation}
        \begin{split}
        & Z^{F^{E_8 \oplus E_8}} \left[ T^2, AA \right] = Tr_{\mathcal{H}_{NS}} \left[ q^{L_0-c/24} \right]  = \chi_0^{so(16)} \chi_0^{so(16)}  + \chi_s^{so(16)} \chi_s^{so(16)}  + 2 \chi^{so(16)}_v  \chi^{so(16)}_c  \, ,\\
        & Z^{F^{E_8 \oplus E_8}} \left[ T^2, AP \right] = Tr_{\mathcal{H}_{NS}} \left[ q^{L_0-c/24} (-1)^F \right]=  \chi_0^{so(16)} \chi_0^{so(16)}  + \chi_s^{so(16)} \chi_s^{so(16)}  - 2 \chi^{so(16)}_v  \chi^{so(16)}_c  \, ,\\
        & Z^{F^{E_8 \oplus E_8}} \left[ T^2, PA \right] =  Tr_{\mathcal{H}_{R}} \left[ q^{L_0-c/24} \right]  = 2 \chi^{so(16)}_0 \chi^{so(16)}_s +\chi^{so(16)}_v \chi^{so(16)}_v +\chi^{so(16)}_c \chi^{so(16)}_c \, , \\
        & Z^{F^{E_8 \oplus E_8}} \left[ T^2, PP \right] = Tr_{\mathcal{H}_{R}} \left[ q^{L_0-c/24} (-1)^F \right]  = -2 \chi^{so(16)}_0 \chi^{so(16)}_s +\chi^{so(16)}_v \chi^{so(16)}_v +\chi^{so(16)}_c \chi^{so(16)}_c \, .\\
    \end{split}
    \label{e:Z_E8+E8}
\end{equation}
The explicit expressions for the characters are provided in Appendices \ref{a:D16_appendix} and \ref{a:E8E8_appendix}. 
\begin{table}[h!]
\centering

\begin{minipage}{0.45\textwidth}
\centering
\begin{tabular}{|c|c|c|}
\hline
\multicolumn{3}{|c|}{\textbf{Theory $V^{D^+_{16}}$} }\\
\hline
$\langle 8 \rangle$ & Untwisted & $\langle 8 \rangle$-twisted \\ \hline
+1 & $(0,0) \oplus (s,s)$ & $(s,0) \oplus (0,s)$ \\ \hline
-1 & $(v,v) \oplus (c,c)$ & $(c,v) \oplus (v,c)$ \\ \hline
\end{tabular}
\end{minipage}
\hfill
\begin{minipage}{0.45\textwidth}
\centering
\begin{tabular}{|c|c|c|}
\hline
\multicolumn{3}{|c|}{\textbf{Theory $V^{E_8 \oplus E_8}$} }\\
\hline
$a_1a_2$ & Untwisted & $a_1a_2$-twisted \\ \hline
+1 & $(0,0) \oplus (s,s)$ & $(v,v) \oplus (c,c)$ \\ \hline
-1 & $(s,0) \oplus (0,s)$ & $(c,v) \oplus (v,c)$ \\ \hline
\end{tabular}
\end{minipage}

\vspace{0.5cm}

\begin{minipage}{0.45\textwidth}
\centering
\begin{tabular}{|c|c|c|}
\hline
\multicolumn{3}{|c|}{\textbf{Theory $F^{D^+_{16}}$} } \\
\hline
$(-1)^F$ & NS & R \\ \hline
+1 & $(0,0) \oplus (s,s)$ &   $(s,0) \oplus (0,s)$ \\ \hline
-1 & $(c,v) \oplus (v,c)$ &$(v,v) \oplus (c,c)$ \\ \hline
\end{tabular}
\end{minipage}
\hfill
\begin{minipage}{0.45\textwidth}
\centering
\begin{tabular}{|c|c|c|}
\hline
\multicolumn{3}{|c|}{\textbf{Theory $F^{E_8 \oplus E_8}$} }\\
\hline
$(-1)^F$ & NS & R \\ \hline
+1 & $(0,0) \oplus (s,s)$ & $(v,v) \oplus (c,c)$  \\ \hline
-1 & $(c,v) \oplus (v,c)$ &  $(s,0) \oplus (0,s)$  \\ \hline
\end{tabular}
\end{minipage}
\caption{Organization of the spectra in terms of representations of the preserved algebra $so(16)_1 \oplus so(16)_1$.}
\label{t:spectra_D16_E8E8}
\end{table}

\section{The lifts}
\label{s:section3}
This section constitutes the core of the present work. In the previous section, we reviewed the fermionization procedure and applied it to the bosonic theories $V^{D_{16}^+}$ and $V^{E_8 \oplus E_8}$ with respect to all the inequivalent non-anomalous $\mathbb{Z}_2$ symmetries classified in \cite{BoyleSmith:2023xkd}, then obtaining the entire web of fermionic theories summarized in Figure \ref{fig:Tachikawa_web}. 
In this section, we investigate how the remaining bosonic symmetries of the parent theories lift to symmetries of the corresponding fermionic theories. More precisely, given a bosonic theory $\mathcal{B}$ and a non-anomalous 
$\mathbb{Z}_2$ symmetry generated by an element $f \in \operatorname{Aut}(\mathcal{B})$, with respect to which we perform the fermionization, we consider the order-two symmetries generated by elements $h \in \operatorname{Aut}(\mathcal{B})$ commuting with $f$,
\begin{equation}
    h^2 = 1 \, , \qquad fh=hf \, .
\end{equation}
In general, the lifting procedure is not unique. A given bosonic symmetry can admit different lifts to the fermionic theory, distinguished by their action on the various sectors of its Hilbert space. Furthermore, the possible presence of mixed 't Hooft anomalies between the gauged and ungauged bosonic symmetries plays an important role in determining the properties of the resulting fermionic symmetries. 
In the following subsection, we discuss the general structure of these lifts, the conditions under which they exist, and the ambiguities involved in their construction. We then apply this analysis systematically to all the fermionic theories obtained from $V^{D_{16}^+}$ and $V^{E_8 \oplus E_8}$.

\subsection{Generalities}
Let $\mathcal{B}$ be a bosonic theory equipped with a non-anomalous $\mathbb{Z}_2$ symmetry generated by $f$, and let $F$ denote the fermionic theory obtained by fermionizing $\mathcal{B}$ with respect to this symmetry. Before discussing the lifts of the remaining bosonic symmetries, let us review the symmetry structure naturally associated with the decomposition of the Hilbert space of $F$ into its NS and R sectors.
The Hilbert space of the fermionic theory admits two commuting $\mathbb{Z}_2$ actions, which we denote by
\begin{equation}
    \mathbb{Z}_2^S \times \mathbb{Z}_2^F \, .
    \label{e:Z2Z2_fermion_th}
\end{equation}
The first, $\mathbb{Z}_2^S=\langle s \rangle$, distinguishes the two spin structures along the spatial circle, acting trivially on the NS sector and by multiplication by a minus sign on the R sector. In terms of the organization of the spectrum introduced in Table \ref{t:Hilbert_spaces}, we have
\begin{equation}
    s \quad : \quad \begin{cases}
        & + \quad S \, , \, \, \, V \quad (NS) \\
        & - \quad U \, , \, \, \, T \quad (R) \\
    \end{cases} \, .
\end{equation}
The second, $\mathbb{Z}_2^F=\langle (-1)^F\rangle$, is generated by the fermion parity operator of the resulting fermionic theory and acts as
\begin{equation}
    (-1)^F \quad : \quad \begin{cases}
        & + \quad S \, , \, \, \, U \quad \text{(bosons)} \\
        & - \quad V \, , \, \, \, T \quad \text{(fermions)} \\
    \end{cases} \, .
\end{equation}
The four sectors of the fermionic theory can thus be identified with the simultaneous eigenspaces of $s$ and $(-1)^F$. \\
Furthermore, the diagonal $\mathbb{Z}_2$ gauging involved in the fermionization procedure gives rise to a quantum $\mathbb{Z}_2$ symmetry, which we denote by $\mathbb{Z}_2^Q=\langle Q\rangle$. By construction, its generator acts trivially on states originating from the untwisted sector of $\mathcal{B}$ and by multiplication by a minus sign on those originating from its $f$-twisted sector:
\begin{equation}
    Q\quad : \quad \begin{cases}
        & + \quad S \, , \, \, \, T \quad (\text{Untwisted}) \\
        & - \quad U \, , \, \, \, V \quad (f-\text{twisted}) \\
    \end{cases} \, .
\end{equation}
Comparing these actions, we observe that the quantum symmetry is not independent of the two symmetries introduced above, but rather generates the diagonal $\mathbb{Z}_2$ subgroup of \eqref{e:Z2Z2_fermion_th}, 
\begin{equation}
    Q=s \, (-1)^F \, .
\end{equation}

Let us now consider a second $\mathbb{Z}_2$ symmetry of the bosonic theory $\mathcal{B}$, generated by an element $h$ commuting with the generator $f$ of the symmetry with respect to which we perform the fermionization,
\begin{equation}
    h^2=1 \, , \qquad [h,f]=0 \, ,
    \qquad h \neq \, f  \, .
\end{equation}
Since the two symmetries commute, $h$ preserves both the untwisted and the $f$-twisted Hilbert spaces of $\mathcal{B}$. While its action on the untwisted sector, corresponding to the sectors $S$ and $T$ in the notation of Table\ref{t:Hilbert_spaces}, is already specified by the bosonic symmetry, constructing a lift of $h$ to the fermionic theory $F$, which we denote by $\hat{h}$, requires extending the action of $h$ to the $f$-twisted sector, corresponding to the sectors $U$ and $V$. Such an extension is not unique: two possible choices differ by an overall minus sign in their action on the $f$-twisted sector, or, equivalently, by composition with the quantum symmetry $Q$.
Moreover, although $h$ is of order two in the bosonic theory, its lift $\hat{h}$ need not be of order two in the fermionic theory. The presence of a non-trivial mixed 't Hooft anomaly between the two bosonic symmetries $f$ and $h$ modifies the composition law of the symmetries after gauging, giving rise to a non-trivial central extension of the residual symmetry group \cite{Tachikawa:2017gyf}. More precisely, we have
\begin{equation}
    \hat{h}^2 =
    \begin{cases}
        1 & \text{in the absence of a mixed anomaly},\\
        Q & \text{in the presence of a mixed anomaly}.
    \end{cases}
    \label{e:square_lift}
\end{equation}
In the latter case, $\hat{h}$ squares to the identity on states descending from the untwisted sector of $\mathcal{B}$ and to minus the identity on those descending from the $f$-twisted sector, and therefore defines an order-four symmetry.\\
Notice that, upon gauging the symmetry generated by $f$, the bosonic symmetries $h$ and $fh$ define the same residual symmetry, corresponding to the equivalence class
\begin{equation}
    [h] \in 
    \frac{C_{\operatorname{Aut}(\mathcal{B})}(f)}
    {\langle f \rangle} \, 
    \label{e:[h]_in_C/f}
\end{equation}
where $C_{\operatorname{Aut}(\mathcal{B})}(f)$ is the centralizer of $f$ in $\operatorname{Aut}(\mathcal{B})$. Including the fermion parity operator $(-1)^F$, the group of symmetry actions on the NS and R sectors generated by the lifts of $\left[ h \right]$ can be described by the central extension
\begin{equation}
    1 \longrightarrow
    \mathbb{Z}_2^S \times \mathbb{Z}_2^F
    \longrightarrow G^f
    \overset{\pi}{\longrightarrow} \mathbb{Z}_2^h
    \longrightarrow 1 \, ,
    \label{e:central_extension_lifts}
\end{equation}
where the type of extension is characterized by the relation \eqref{e:square_lift}. 
The four elements of $G^f$ projecting to $\left[ h \right]$ under $\pi$ are
\begin{equation}
    \hat{h} \, , \qquad
    Q\hat{h} \, , \qquad
    (-1)^F\hat{h} \, , \qquad
    Q(-1)^F\hat{h} \, .
    \label{e:four_lifts}
\end{equation}
For later convenience, we organize these four lifts into two pairs and introduce the notation
\begin{equation}
    \begin{split}
        \pm\hat{h} 
        &\equiv \left\{ \hat{h},Q\hat{h}\right\} \, ,\\
        \pm\hat{h}' 
        &\equiv \left\{ (-1)^F\hat{h},
        Q(-1)^F\hat{h}\right\} \, .
    \end{split}
\end{equation}
The two elements within each pair agree on the states descending from the untwisted sector of $\mathcal{B}$ and differ by a relative minus sign on those descending from its $f$-twisted sector. The two pairs, instead, are related by composition with fermion parity. More precisely, under the inverse bosonization procedure recovering $\mathcal{B}$, the first pair reproduces the bosonic symmetry $h$, whereas the second pair reproduces the bosonic symmetry $fh$. Nevertheless, both pairs correspond to lifts of the same residual bosonic symmetry $[h]$ in \eqref{e:[h]_in_C/f}.\\
Since the lifted symmetry preserves both the spin structure and the fermion parity grading, it commutes with $s$ and $(-1)^F$. The resulting group $G^f$ is therefore Abelian and, depending on the presence or absence of a mixed anomaly between $f$ and $h$, takes the form
\begin{equation}
    G^f \cong
    \begin{cases}
        \mathbb{Z}_2^3 
        & \text{if } \hat{h}^2=1 \, ,\\
        \mathbb{Z}_2 \times \mathbb{Z}_4 
        & \text{if } \hat{h}^2=Q \, .
    \end{cases}
\end{equation}
In particular, all four lifts have the same order, since composition with any element of $\mathbb{Z}_2^S \times \mathbb{Z}_2^F$ leaves their square unchanged.

Now, the last important observation is that the classification of conjugacy classes of non-anomalous $\mathbb{Z}_2$ symmetries in the parent bosonic theories is not sufficient to determine their inequivalent lifts in to the corresponding fermionic theories. Indeed, once the symmetry generated by $f$ is fixed, the relevant conjugation group is no longer the full automorphism group $\operatorname{Aut}(\mathcal{B})$, but rather the centralizer $C_{\operatorname{Aut}(\mathcal{B})}(f)$. Only symmetries on this set can be lifted in the fermionic theory, this means we have less symmetries to conjugate elements.  
We denote by
\begin{equation}
    C^2_{\operatorname{Aut}(\mathcal{B})}(f)
    = \left\lbrace 
    h \in C_{\operatorname{Aut}(\mathcal{B})}(f)
    \, \vert \, 
    h^2=1 \, , \quad h\notin\langle f\rangle \, ,
    \quad \nu(h)=0
    \right\rbrace
\end{equation}
the subset of non-anomalous order-two elements in the centralizer of $f$, where $\nu(h)\in\mathbb{Z}_2$ denotes the anomaly of the symmetry generated by $h$. At this stage, we do not require the absence of a mixed anomaly between $f$ and $h$.\\
Two elements $h,h'\in C^2_{\operatorname{Aut}(\mathcal{B})}(f)$ related by conjugation within the centralizer give rise to equivalent families of lifts. The first step in our classification therefore consists in determining the set of conjugacy classes of order-two symmetries inside the centralizer
\begin{equation}
    \mathcal{C}^f =
    \frac{C^2_{\operatorname{Aut}(\mathcal{B})}(f)}
    {C_{\operatorname{Aut}(\mathcal{B})}(f)
    \text{-conjugation}} \, .
    \label{e:C^f}
\end{equation}
Since the centralizer of $f$ is in general a proper subgroup of $\operatorname{Aut}(\mathcal{B})$, a single conjugacy class of bosonic $\mathbb{Z}_2$ symmetries may split into several distinct classes in $\mathcal{C}^f$.
This construction is equivalent to classifying ordered commuting pairs $(f,h)$ of non-anomalous order-two elements in $\operatorname{Aut}(\mathcal{B})$ under simultaneous conjugation,
\begin{equation}
    (f,h)\sim(ufu^{-1},uhu^{-1}) \, , 
    \qquad u\in\operatorname{Aut}(\mathcal{B}) \, .
\end{equation}
Indeed, once a representative of the conjugacy class of $f$ is fixed, the remaining conjugation freedom is precisely encoded by its centralizer. \\
To implement this classification in the next subsection we will use the following strategy: we start choosing a representative $f_i$ for each conjugacy class of non-anomalous order-two elements in $\operatorname{Aut}(\mathcal{B})$ and compute the corresponding set $\mathcal{C}^{f_i}$. Then, we classify the conjugacy classes of order two elements in $\mathcal{C}^{f_i}$, and for each of these classes we choose a representative $h_j$. In this way, we obtain a complete list of inequivalent ordered commuting pairs $(f_i,h_j)$ satisfying our requirements.
The classification of these pairs does not, however, exhaust the possible identifications among their fermionic lifts. In particular, as discussed above, $h$ and $fh$ define the same residual bosonic symmetry. Consequently, two distinct classes in $\mathcal{C}^f$ give rise to equivalent families of lifts whenever their representatives satisfy
\begin{equation}
    h'=u(fh)u^{-1} \, , \qquad
    u\in C_{\operatorname{Aut}(\mathcal{B})}(f) \, .
    \label{e:equivalence_lifts}
\end{equation}
This further identification must therefore be taken into account in the classification of the resulting fermionic symmetries.

\subsection{$\mathbb{Z}_2$ symmetries in the fermionic theories}
In this subsection, we implement the procedure described above to classify the $\mathbb{Z}_2$ symmetries of the fermionic theories obtained from $V^{D_{16}^+}$ and $V^{E_8 \oplus E_8}$. For each non-anomalous $\mathbb{Z}_2$ symmetry, we construct the corresponding orbifold theory and determine whether it is isomorphic to the original fermionic theory or to another theory in the web. In this way, we reconstruct the full network of $\mathbb{Z}_2$ orbifold dualities connecting the internal CFTs of the ten-dimensional heterotic string theories. The main results are summarized in Tables \ref{t:MAIN_TABLE_1} and \ref{t:MAIN_TABLE_2}. 
\newpage
\begin{table}[ph!]
    \centering
    \footnotesize
    \setlength{\tabcolsep}{4pt}
    \renewcommand{\arraystretch}{1.05}

    \textbf{Fermionizations of $V^{D^+_{16}}$}
    \par\vspace{3pt}

    \begin{minipage}[t]{\linewidth}
    \centering
    \resizebox{0.85\linewidth}{!}{%
    \begin{tabular}{|c|c|c|c|c|}
    \hline
    $F$ & $h$ & $x$ type 
    & Preserved subalgebra & $F/\mathbb{Z}_2$ \\
    \hline
    $32 \psi$ & $\hat{h}_1$ & $(0,c)$ & $so(24)_1 \oplus so(8)_1$ & $32 \psi$ \\
    \hline
    $32 \psi$ & $-\hat{h}_1$ & $(s,v)$ & $so(24)_1 \oplus so(8)_1$ & $\overline{(D_{12})_1} \times 8 \psi$ \\
    \hline
    $32 \psi$ & $\hat{h}'_1$ & $(c,v)$ & $so(24)_1 \oplus so(8)_1$ & $\overline{(D_{12})_1} \times 8 \psi$ \\
    \hline
    $32 \psi$ & $-\hat{h}'_1$ & $(v,c)$ & $so(24)_1 \oplus so(8)_1$ & $32 \psi$ \\
    \hline
    $32 \psi$ & $\hat{h}_2$ & $(0,c)$ & $so(16)_1 \oplus so(16)'_1$ & $32 \psi$ \\
    \hline
    $32 \psi$ & $-\hat{h}_2$ & $(c,0)$ & $so(16)_1 \oplus so(16)'_1$ & $32 \psi$ \\
    \hline
    $32 \psi$ & $\hat{h}'_2$ & $(s,0)$ & $so(16)_1 \oplus so(16)'_1$ & $(E_8)_1 \times 16 \psi$ \\
    \hline
    $32 \psi$ & $-\hat{h}'_2$ & $(0,s)$ & $so(16)_1 \oplus so(16)'_1$ & $(E_8)_1 \times 16 \psi$ \\
    \hline
    ${}^{\ast} \, 32 \psi$ & $\hat{h}_3$ & $\left( \Lambda_0 \right)_4$ & $u(1)_{16} \oplus su(16)_1$ & $V^{D^+_{16}} \times Arf$ \\
    \hline
    ${}^{\ast} \, 32 \psi$ & $\hat{h}'_3$ & $\left( \Lambda_0 \right)_{12}$ & $u(1)_{16} \oplus su(16)_1$ & $\overline{(A_{15})}_1 \times 2 \psi$ \\
    \hline
    $\overline{(D_{12})_1} \times 8 \psi$ & $\hat{h}_1$ & $(0,v)$ & $ so(8)_1 \oplus so(24)_1$ & $\overline{(D_{12})_1} \times 8 \psi$ \\
    \hline
    $\overline{(D_{12})_1} \times 8 \psi$ & $-\hat{h}_1$ & $(v,0)$ & $so(8)_1 \oplus so(24)_1$ & $\overline{(D_{12})_1} \times 8 \psi$ \\
    \hline
    $\overline{(D_{12})_1} \times 8 \psi$ & $\hat{h}'_1$ & $(v,s)$ & $so(8)_1 \oplus so(24)_1$ & $32 \psi$ \\
    \hline
    $\overline{(D_{12})_1} \times 8 \psi$ & $-\hat{h}'_1$ & $(0,c)$ & $so(8)_1 \oplus so(24)_1$ & $\overline{(D_{12})_1} \times 8 \psi$ \\
    \hline
    $\overline{(D_{12})_1} \times 8 \psi$ & $\hat{h}_2$ & $(0,0,c)$ & $so(8)_1 \oplus so(16)_1 \oplus so(8)'_1$ & $\overline{(D_{12})_1} \times 8 \psi$ \\
    \hline
    $\overline{(D_{12})_1} \times 8 \psi$ & $-\hat{h}_2$ & $(v,v,c)$ & $so(8)_1 \oplus so(16)_1 \oplus so(8)'_1$ & $F^{D^+_{16}}$ \\
    \hline
    $\overline{(D_{12})_1} \times 8 \psi$ & $\hat{h}'_2$ & $(c,v,c)$ & $so(8)_1 \oplus so(16)_1 \oplus so(8)'_1$ & $F^{E_8 \oplus E_8}$ \\
    \hline
    $\overline{(D_{12})_1} \times 8 \psi$ & $\hat{h}_2$ & $(s,0,c)$ & $so(8)_1 \oplus so(16)_1 \oplus so(8)'_1$ & $\overline{(E_8)_1} \times 16 \psi$ \\
    \hline
    $\overline{(D_{12})_1} \times 8 \psi$ & $\hat{h}_5$ & $(0,c,0,s)$ & $so(4)_1 \oplus so(4)'_1 \oplus so(20)_1 \oplus so(4)''_1$ & $\overline{(D_{12})_1} \times 8 \psi$ \\
    \hline
    $\overline{(D_{12})_1} \times 8 \psi$ & $-\hat{h}_5$ & $(v,c,v,s)$ & $so(4)_1 \oplus so(4)'_1 \oplus so(20)_1 \oplus so(4)''_1$ & $\overline{(D_{12})_1} \times 8 \psi$ \\
    \hline
    $\overline{(D_{12})_1} \times 8 \psi$ & $\hat{h}'_5$ & $(s,0,v,s)$ & $so(4)_1 \oplus so(4)'_1 \oplus so(20)_1 \oplus so(4)''_1$ & $\overline{(D_{12})_1} \times 8 \psi$ \\
    \hline
    $\overline{(D_{12})_1} \times 8 \psi$ & $-\hat{h}'_5$ & $(c,0,0,s)$ & $so(4)_1 \oplus so(4)'_1 \oplus so(20)_1 \oplus so(4)''_1$ & $\overline{(D_{12})_1} \times 8 \psi$ \\
    \hline
        $\overline{(D_{12})_1} \times 8 \psi$ & $\hat{h}_6$ & $(0,c,0,s)$ & $so(4)_1 \oplus so(4)'_1 \oplus so(12)_1 \oplus so(12)'_1$ & $\overline{(E_7)_1^2} \times 4 \psi$ \\
    \hline
    $\overline{(D_{12})_1} \times 8 \psi$ & $-\hat{h}_6$ & $(v,c,v,s)$ & $so(4)_1 \oplus so(4)'_1 \oplus so(12)_1 \oplus so(12)'_1$ & $\overline{(E_7)_1^2} \times 4 \psi$ \\
    \hline
    $\overline{(D_{12})_1} \times 8 \psi$ & $\hat{h}'_6$ & $(s,0,v,s)$ & $so(4)_1 \oplus so(4)'_1 \oplus so(12)_1 \oplus so(12)'_1$ & $\overline{(E_7)_1^2} \times 4 \psi$ \\
    \hline
    $\overline{(D_{12})_1} \times 8 \psi$ & $-\hat{h}'_6$ & $(c,0,0,s)$ & $so(4)_1 \oplus so(4)'_1 \oplus so(12)_1 \oplus so(12)'_1$ & $\overline{(E_7)_1^2} \times 4 \psi$ \\
    \hline
    $\overline{(D_{12})_1} \times 8 \psi$ & $\hat{h}_7$ & $\left( (\Lambda_0)_1 , (\Lambda_0)_3 \right)$ & $su(4)_1 \oplus u(1)_4 \oplus su(12)_1 \oplus u(1)_{12}$ & $\overline{(D_{12})_1} \times 8 \psi$ \\
    \hline
    $\overline{(D_{12})_1} \times 8 \psi$ & $-\hat{h}_7$ & $\left( (\Lambda_1)_2 , (\Lambda_1)_4 \right)$ & $su(4)_1 \oplus u(1)_4 \oplus su(12)_1 \oplus u(1)_{12}$ & $\overline{(A_{15})_1} \times 2 \psi$ \\
    \hline
    $\overline{(D_{12})_1} \times 8 \psi$ & $\hat{h}'_7$ & $\left( (\Lambda_3)_2 , (\Lambda_1)_4 \right)$ & $su(4)_1 \oplus u(1)_4 \oplus su(12)_1 \oplus u(1)_{12}$ & $\overline{(A_{15})_1} \times 2 \psi$ \\
    \hline
    $\overline{(D_{12})_1} \times 8 \psi$ & $-\hat{h}'_7$ & $\left( (\Lambda_0)_3 , (\Lambda_0)_3 \right)$ & $su(4)_1 \oplus u(1)_4 \oplus su(12)_1 \oplus u(1)_{12}$ & $\overline{(D_{12})_1} \times 8 \psi$ \\
    \hline
    ${}^{\ast} \overline{(D_{12})_1} \times 8 \psi$ & $\hat{h}_8$ & $(0,1,0,c)$ & $so(6)_1 \oplus u(1)_4 \oplus so(18)_1 \oplus so(6)'_1$ & $V^{D^+_{16}} \times Arf$ \\
    \hline
    ${}^{\ast} \overline{(D_{12})_1} \times 8 \psi$ & $\hat{h}'_8$ & $(s,0,0,s)$ & $so(6)_1 \oplus u(1)_4 \oplus so(18)_1 \oplus so(6)'_1$ & $\overline{(D_{12})_1} \times 8 \psi$ \\
    \hline
    ${}^{\ast} \overline{(D_{12})_1} \times 8 \psi$ & $\hat{h}_9$ & $(0,1,v,-1)$ & $so(6)_1 \oplus u(1)_4 \oplus so(22)_1 \oplus u(1)'_4$ & $\overline{(D_{12})_1} \times 8 \psi$ \\
    \hline
    ${}^{\ast} \overline{(D_{12})_1} \times 8 \psi$ & $\hat{h}'_9$ & $(s,0,v,1)$ & $so(6)_1 \oplus u(1)_4 \oplus so(22)_1 \oplus u(1)'_4$ & $V^{D^+_{16}} \times Arf$ \\
         \hline
    ${}^{\ast} \overline{(D_{12})_1} \times 8 \psi$ & $\hat{h}_{10}$ & $(0,1,c,0)$ & $so(6)_1 \oplus u(1)_4 \oplus so(22)_1 \oplus u(1)'_4$ & $V^{D^+_{16}} \times Arf$ \\
    \hline
    ${}^{\ast} \overline{(D_{12})_1} \times 8 \psi$ & $\hat{h}'_{10}$ & $(s,0,s,0)$ & $so(6)_1 \oplus u(1)_4 \oplus so(22)_1 \oplus u(1)'_4$ & $\overline{(D_{12})_1} \times 8 \psi$ \\
    \hline
    ${}^{\ast} \overline{(D_{12})_1} \times 8 \psi$ & $\hat{h}_{11}$ & $\left((\Lambda_3)_0, (\Lambda_{11})_2 \right)$ & $su(4)_1 \oplus u(1)_4 \oplus su(12)_1 \oplus u(1)_{12}$ & $V^{D^+_{16}} \times Arf$ \\
    \hline
    ${}^{\ast} \overline{(D_{12})_1} \times 8 \psi$ & $\hat{h}'_{11}$ & $\left((\Lambda_3)_2, (\Lambda_{10})_1 \right)$ & $su(4)_1 \oplus u(1)_4 \oplus su(12)_1 \oplus u(1)_{12}$ & $\overline{(A_{15})_1} \times 2 \psi$ \\
    \hline
    $\overline{(A_{15})_1} \times 2 \psi$ & $\hat{h}_1$ & $\left((\Lambda_0)_0, (\Lambda_{2})_0 \right)$ & $su(12)_1 \oplus u(1)_{12} \oplus su(4)_1 \oplus u(1)_{4}$ & $\overline{(A_{15})_1} \times 2 \psi$ \\
    \hline
    $\overline{(A_{15})_1} \times 2 \psi$ & $-\hat{h}_1$ & $\left((\Lambda_2)_2, (\Lambda_{2})_0 \right)$ & $su(12)_1 \oplus u(1)_{12} \oplus su(4)_1 \oplus u(1)_{4}$ & $\overline{(A_{15})_1} \times 2 \psi$ \\
    \hline
    $\overline{(A_{15})_1} \times 2 \psi$ & $\hat{h}'_1$ & $\left((\Lambda_2)_5, (\Lambda_{2})_1 \right)$ & $su(12)_1 \oplus u(1)_{12} \oplus su(4)_1 \oplus u(1)_{4}$ & $\overline{(A_{15})_1} \times 2 \psi$ \\
     \hline
    $\overline{(A_{15})_1} \times 2 \psi$ & $-\hat{h}'_1$ & $\left((\Lambda_0)_3, (\Lambda_{2})_1 \right)$ & $su(12)_1 \oplus u(1)_{12} \oplus su(4)_1 \oplus u(1)_{4}$ & $\overline{(D_{12})_1} \times 8 \psi$ \\
    \hline
    $\overline{(A_{15})_1} \times 2 \psi$ & $\hat{h}_2$ & $\left((\Lambda_0)_0, (\Lambda_{4})_4 \right)$ & $su(8)_1 \oplus u(1)_{8} \oplus su(8)'_1 \oplus u(1)'_{8}$ & $\overline{(E_7)^2_1} \times 4 \psi$ \\
    \hline
    $\overline{(A_{15})_1} \times 2 \psi$ & $-\hat{h}_2$ & $\left((\Lambda_2)_2, (\Lambda_{4})_0 \right)$ & $su(8)_1 \oplus u(1)_{8} \oplus su(8)'_1 \oplus u(1)'_{8}$ & $F^{E_8 \oplus E_8}$ \\
    \hline

    \end{tabular}%
    }
    \end{minipage}%
    \end{table}
    \begin{table}[p]
    \centering
    \footnotesize
    \setlength{\tabcolsep}{4pt}
    \renewcommand{\arraystretch}{1.05}
    \begin{minipage}[t]{0.85\linewidth}
    \centering
    \resizebox{\linewidth}{!}{%
    \begin{tabular}{|c|c|c|c|c|}
    \hline
    $F$ & $h$ & $x$ type 
    & Preserved subalgebra & $F/\mathbb{Z}_2$ \\
   
    \hline
    $\overline{(A_{15})_1} \times 2 \psi$ & $\hat{h}'_2$ & $\left((\Lambda_2)_4, (\Lambda_{4})_2 \right)$ & $su(8)_1 \oplus u(1)_{8} \oplus su(8)'_1 \oplus u(1)'_{8}$ & $F^{E_8 \oplus E_8}$ \\
    \hline
    $\overline{(A_{15})_1} \times 2 \psi$ & $-\hat{h}'_2$ & $\left((\Lambda_0)_2, (\Lambda_{4})_2 \right)$ & $su(8)_1 \oplus u(1)_{8} \oplus su(8)'_1 \oplus u(1)'_{8}$ & $\overline{(A_{15})_1} \times 2 \psi$ \\
    \hline  ${}^{\ast}\overline{(A_{15})_1} \times 2 \psi$ & $\hat{h}_5$ & $(\Lambda_1)_1$ & $su(16)_1 \oplus u(1)_{16} $ & $V^{D^+_{16}} \times Arf$ \\
    \hline
${}^{\ast}\overline{(A_{15})_1} \times 2 \psi$ & $\hat{h}'_5$ & $(\Lambda_3)_7$ & $su(16)_1 \oplus u(1)_{16} $ & $32 \psi$ \\
    \hline
${}^{\ast}\overline{(A_{15})_1} \times 2 \psi$ & $\hat{h}_6$ & $\left( (\Lambda_0)_0, (\Lambda_3)_1 \right)$ & $su(12)_1 \oplus u(1)_{12} \oplus su(4)_1 \oplus u(1)_4 $ & $V^{D^+_{16}} \times Arf$ \\
    \hline ${}^{\ast}\overline{(A_{15})_1} \times 2 \psi$ & $\hat{h}'_6$ & $\left( (\Lambda_2)_5, (\Lambda_3)_2 \right)$ & $su(12)_1 \oplus u(1)_{12} \oplus su(4)_1 \oplus u(1)_4 $ & $\overline{(D_{12})_1} \times 8 \psi$ \\
    \hline
${}^{\ast}\overline{(A_{15})_1} \times 2 \psi$ & $\hat{h}_7$ & $\left( (\Lambda_0)_0, (\Lambda_5)_1 \right)$ & $su(8)_1 \oplus u(1)_{8} \oplus su(8)'_1 \oplus u(1)'_8 $ & $V^{E_8 \oplus E_8} \times Arf$ \\
    \hline
${}^{\ast}\overline{(A_{15})_1} \times 2 \psi$ & $\hat{h}'_7$ & $\left( (\Lambda_2)_4, (\Lambda_5)_3 \right)$ & $su(8)_1 \oplus u(1)_{8} \oplus su(8)'_1 \oplus u(1)'_8 $ & $F^{D^+_{16}}$ \\
    \hline
${}^{\ast}\overline{(A_{15})_1} \times 2 \psi$ & $\hat{h}_8$ & $\left( (\Lambda_0)_{7/2}, (\Lambda_0)_{3/2} \right)$ & $su(14)_1 \oplus u(1)_{14} \oplus su(2)_1 \oplus u(1)_2 $ & $V^{D^+_{16}} \times Arf$ \\
    \hline
${}^{\ast}\overline{(A_{15})_1} \times 2 \psi$ & $\hat{h}'_8$ & $\left( (\Lambda_2)_{9}, (\Lambda_0)_{2} \right)$ & $su(14)_1 \oplus u(1)_{14} \oplus su(2)_1 \oplus u(1)_2 $ & $\overline{(A_{15})_1} \times 2 \psi$ \\
    \hline
${}^{\ast}\overline{(A_{15})_1} \times 2 \psi$ & $\hat{h}_9$ & $\left( (\Lambda_0)_{5/2}, (\Lambda_4)_{5/2} \right)$ & $su(10)_1 \oplus u(1)_{10} \oplus su(6)_1 \oplus u(1)_6 $ & $V^{D^+_{16}} \times Arf$ \\
    \hline
${}^{\ast}\overline{(A_{15})_1} \times 2 \psi$ & $\hat{h}'_9$ & $\left( (\Lambda_2)_{7}, (\Lambda_4)_{4} \right)$ & $su(10)_1 \oplus u(1)_{10} \oplus su(6)_1 \oplus u(1)_6 $ & $\overline{(A_{15})_1} \times 2 \psi$ \\
    \hline
   $F^{D_{16}^{+}}$ & $\hat h_1$ & $(v,0)$ & $so(16)_1\oplus so(16)'_1$ & $F^{D_{16}^{+}}$ \\
\hline
$F^{D_{16}^{+}}$ & $-\hat h_1$ & $(0,v)$ & $so(16)_1\oplus so(16)'_1$ & $F^{D_{16}^{+}}$ \\
\hline
$F^{D_{16}^{+}}$ & $\hat h_1'$ & $(c,0)$ & $so(16)_1\oplus so(16)'_1$ & $(E_8)_1\times16\psi$ \\
\hline
$F^{D_{16}^{+}}$ & $-\hat h_1'$ & $(0,c)$ & $so(16)_1\oplus so(16)'_1$ & $(E_8)_1\times16\psi$ \\
\hline
$F^{D_{16}^{+}}$ & $\hat h_2$ & $(0,0,c)$ & $so(16)_1\oplus so(8)_1\oplus so(8)'_1$ & $F^{D_{16}^{+}}$ \\
\hline
$F^{D_{16}^{+}}$ & $-\hat h_2$ & $(v,0,s)$ & $so(16)_1\oplus so(8)_1\oplus so(8)'_1$ & $\overline{(D_{12})_1}\times8\psi$ \\
\hline
$F^{D_{16}^{+}}$ & $\hat h_2'$ & $(0,s,v)$ & $so(16)_1\oplus so(8)_1\oplus so(8)'_1$ & $F^{D_{16}^{+}}$ \\
\hline
$F^{D_{16}^{+}}$ & $-\hat h_2'$ & $(v,s,0)$ & $so(16)_1\oplus so(8)_1\oplus so(8)'_1$ & $\overline{(D_{12})_1}\times8\psi$ \\
\hline
$F^{D_{16}^{+}}$ & $\hat h_7$ & $\bigl((\Lambda_0)_2,(\Lambda_0)_2\bigr)$ & $su(8)_1\oplus u(1)_8\oplus su(8)'_1\oplus u(1)'_8$ & $F^{D_{16}^{+}}$ \\
\hline
$F^{D_{16}^{+}}$ & $-\hat h_7$ & $\bigl((\Lambda_1)_3,(\Lambda_1)_3\bigr)$ & $su(8)_1\oplus u(1)_8\oplus su(8)'_1\oplus u(1)'_8$ & $\overline{(A_{15})_1}\times2\psi$ \\
\hline
$F^{D_{16}^{+}}$ & $\hat h_7'$ & $\bigl((\Lambda_0)_6,(\Lambda_0)_2\bigr)$ & $su(8)_1\oplus u(1)_8\oplus su(8)'_1\oplus u(1)'_8$ & $F^{D_{16}^{+}}$ \\
\hline
$F^{D_{16}^{+}}$ & $-\hat h_7'$ & $\bigl((\Lambda_1)_7,(\Lambda_1)_3\bigr)$ & $su(8)_1\oplus u(1)_8\oplus su(8)'_1\oplus u(1)'_8$ & $\overline{(A_{15})_1}\times2\psi$ \\
\hline
$F^{D_{16}^{+}}$ & $\hat h_4$ & $(0,c;0,s)$ & $so(12)_1\oplus so(4)_1\oplus so(12)'_1\oplus so(4)'_1$ & $F^{D_{16}^{+}}$ \\
\hline
$F^{D_{16}^{+}}$ & $-\hat h_4$ & $(v,c;v,s)$ & $so(12)_1\oplus so(4)_1\oplus so(12)'_1\oplus so(4)'_1$ & $F^{D_{16}^{+}}$ \\
\hline
$F^{D_{16}^{+}}$ & $\hat h_4'$ & $(0,c;s,0)$ & $so(12)_1\oplus so(4)_1\oplus so(12)'_1\oplus so(4)'_1$ & $\overline{(E_7)^2_1}\times4\psi$ \\
\hline
$F^{D_{16}^{+}}$ & $-\hat h_4'$ & $(v,c;c,0)$ & $so(12)_1\oplus so(4)_1\oplus so(12)'_1\oplus so(4)'_1$ & $\overline{(E_7)^2_1}\times4\psi$ \\
\hline
$F^{D_{16}^{+}}$ & $\hat h_6$ & $(0,s;0,c)$ & $so(8)_1\oplus so(8)'_1\oplus so(8)''_1\oplus so(8)'''_1$ & $F^{E8 \oplus E_8}$ \\
\hline
$F^{D_{16}^{+}}$ & $-\hat h_6$ & $(v,s;v,c)$ & $so(8)_1\oplus so(8)'_1\oplus so(8)''_1\oplus so(8)'''_1$ & $F^{E_8 \oplus E_8}$ \\
\hline
$F^{D_{16}^{+}}$ & $\hat h_6'$ & $(0,s;s,v)$ & $so(8)_1\oplus so(8)'_1\oplus so(8)''_1\oplus so(8)'''_1$ & $F^{E_8 \oplus E_8}$ \\
\hline
$F^{D_{16}^{+}}$ & $-\hat h_6'$ & $(v,s;c,v)$ & $so(8)_1\oplus so(8)'_1\oplus so(8)''_1\oplus so(8)'''_1$ & $F^{E_8 \oplus E_8}$ \\
\hline
${}^{*}F^{D_{16}^{+}}$ & $\hat h_8$ & $(0,\frac12;0,c)$ & $so(14)_1\oplus u(1)\oplus so(10)_1\oplus so(6)_1$ & $V^{D_{16}^{+}}\times Arf$ \\
\hline
${}^{*}F^{D_{16}^{+}}$ & $\hat h_8'$ & $(0,\frac12;s,0)$ & $so(14)_1\oplus u(1)\oplus so(10)_1\oplus so(6)_1$ & $\overline{(D_{12})_1}\times8\psi$ \\
\hline
${}^{*}F^{D_{16}^{+}}$ & $\hat h_9$ & $(0,\frac12;c,0)$ & $so(14)_1\oplus u(1)\oplus so(14)'_1\oplus u(1)'$ & $V^{E_8\oplus E_8}\times\text{Arf}$ \\
\hline
${}^{*}F^{D_{16}^{+}}$ & $\hat h_9'$ & $(0,\frac12;0,\frac12)$ & $so(14)_1\oplus u(1)\oplus so(14)'_1\oplus u(1)'$ & $F^{D_{16}^{+}}$ \\
\hline
${}^{*}F^{D_{16}^{+}}$ & $\hat h_{10}$ & $(0,c;0,s)$ & $so(10)_1\oplus so(6)_1\oplus so(6)'_1\oplus so(10)'_1$ & $V_{E_8\oplus E_8}\times\text{Arf}$ \\
\hline
${}^{*}F^{D_{16}^{+}}$ & $\hat h_{10}'$ & $(0,c;s,v)$ & $so(10)_1\oplus so(6)_1\oplus so(6)'_1\oplus so(10)'_1$ & $F^{D_{16}^{+}}$ \\
\hline
${}^{*}F^{D_{16}^{+}}$ & $\hat h_{11}$ & $\bigl((\Lambda_7)_1,(\Lambda_7)_1\bigr)$ & $su(8)_1\oplus u(1)_8\oplus su(8)'_1\oplus u(1)'_8$ & $V^{D_{16}^{+}}\times\text{Arf}$ \\
\hline
${}^{*}F^{D_{16}^{+}}$ & $\hat h_{11}'$ & $\bigl((\Lambda_7)_1,(\Lambda_0)_{-2}\bigr)$ & $su(8)_1\oplus u(1)_8\oplus su(8)'_1\oplus u(1)'_8$ & $\overline{(A_{15})_1}\times2\psi$ \\
\hline
       
    \end{tabular}%
    }
    \end{minipage}

    \par\vspace{0.5cm}

    \caption{Lifts of the $\mathbb{Z}_2$ symmetries of $V^{D_{16}^+}$ to its fermionizations $F$. For each lift, we report the preserved subalgebra in the fermionic theory, the irreducible module to which the corresponding shift vector $x_h$ belongs (except for symmetries in the $[\sigma]$ class and a few other cases that do not admit a description in terms of a shift vector), and the theory obtained by gauging the lifted symmetry. Rows marked with an asterisk correspond to bosonic symmetries that have a mixed 't Hooft anomaly with the fermionizing symmetry and therefore lift to order-four symmetries in the fermionic theory. The corresponding orbifolds are of the form $F/\mathbb{Z}_4$.}
    \label{t:MAIN_TABLE_1}
\end{table}

\newpage

\begin{table}[ph!]
    \centering
    \footnotesize
    \setlength{\tabcolsep}{4pt}
    \renewcommand{\arraystretch}{1.05}
    \textbf{Fermionizations of $V^{E_8\oplus E_8}$}
    \par\vspace{3pt}
    \resizebox{\linewidth}{!}{%
    \begin{tabular}[t]{|c|c|c|c|c|}
    \hline
    $F$ & $h$ & $x$ type & Preserved subalgebra & Orbifold theory \\
    \hline
    $F^{E_8\oplus E_8}$ & $\hat h_1$ & $(0;s,0)$ & $so(16)_1\oplus so(8)'_1\oplus so(8)''_1$ & $F^{E_8\oplus E_8}$ \\
    \hline
    $F^{E_8\oplus E_8}$ & $-\hat h_1$ & $(0;0,s)$ & $so(16)_1\oplus so(8)'_1\oplus so(8)''_1$ & $F^{E_8\oplus E_8}$ \\
    \hline
    $F^{E_8\oplus E_8}$ & $\hat h_1'$ & $(c;0,c)$ & $so(16)_1\oplus so(8)'_1\oplus so(8)''_1$ & $\overline{(D_{12})_1}\times8\psi$ \\
    \hline
    $F^{E_8\oplus E_8}$ & $-\hat h_1'$ & $(c;c,0)$ & $so(16)_1\oplus so(8)'_1\oplus so(8)''_1$ & $\overline{(D_{12})_1}\times8\psi$ \\
    \hline
    $F^{E_8\oplus E_8}$ & $\hat h_2$ & $(0;v)$ & $so(16)_1\oplus so(16)'_1$ & $F^{E_8\oplus E_8}$ \\
    \hline
    $F^{E_8\oplus E_8}$ & $-\hat h_2$ & $(0;c)$ & $so(16)_1\oplus so(16)'_1$ & $(E_8)_1\times16\psi$ \\
    \hline
   $F^{E_8\oplus E_8}$ & $\hat h_2'$ & $(v;0)$ & $so(16)_1\oplus so(16)'_1$ & $F^{E_8\oplus E_8}$ \\
    \hline
    $F^{E_8\oplus E_8}$ & $-\hat h_2'$ & $(c;0)$ & $so(16)_1\oplus so(16)'_1$ & $(E_8)_1\times16\psi$ \\
    \hline
    $F^{E_8\oplus E_8}$ & $\hat h_3$ & $\bigl((\Lambda_0)_2,(\Lambda_0)_2\bigr)$ & $su(8)_1\oplus u(1)_8\oplus su(8)'_1\oplus u(1)'_8$ & $F^{E_8\oplus E_8}$ \\
    \hline
    $F^{E_8\oplus E_8}$ & $-\hat h_3$ & $\bigl((\Lambda_0)_2,(\Lambda_0)_6\bigr)$ & $su(8)_1\oplus u(1)_8\oplus su(8)'_1\oplus u(1)'_8$ & $F^{E_8\oplus E_8}$ \\
    \hline
    $F^{E_8\oplus E_8}$ & $\hat h_3'$ & $\bigl((\Lambda_1)_3,(\Lambda_1)_3\bigr)$ & $su(8)_1\oplus u(1)_8\oplus su(8)'_1\oplus u(1)'_8$ & $\overline{(A_{15})_1}\times2\psi$ \\
    \hline
    $F^{E_8\oplus E_8}$ & $-\hat h_3'$ & $\bigl((\Lambda_1)_3,(\Lambda_1)_7\bigr)$ & $su(8)_1\oplus u(1)_8\oplus su(8)'_1\oplus u(1)'_8$ & $\overline{(A_{15})_1}\times2\psi$ \\
    \hline
    $F^{E_8\oplus E_8}$ & $\hat h_4$ & $(0,0,2;0,0,2)$ & $so(12)_1\oplus su(2)_1\oplus su(2)'_1 \oplus so(12)'_1\oplus su(2)''_1\oplus su(2)'''_1$ & $F^{E_8\oplus E_8}$ \\
    \hline
    $F^{E_8\oplus E_8}$ & $-\hat h_4$ & $(c,0,0;0,0,2)$ & $so(12)_1\oplus su(2)_1\oplus su(2)'_1 \oplus so(12)'_1\oplus su(2)''_1\oplus su(2)'''_1$ & $\overline{(E_7)^2_1}\times4\psi$ \\
    \hline
    $F^{E_8\oplus E_8}$ & $\hat h_4'$ & $(v,0,2;v,0,2)$ & $so(12)_1\oplus su(2)_1\oplus su(2)'_1 \oplus so(12)'_1\oplus su(2)''_1\oplus su(2)'''_1$ & $F^{E_8\oplus E_8}$ \\
    \hline
    $F^{E_8\oplus E_8}$ & $-\hat h_4'$ & $(s,0,0;v,0,2)$ & $so(12)_1\oplus su(2)_1\oplus su(2)'_1 \oplus so(12)'_1\oplus su(2)''_1\oplus su(2)'''_1$ & $\overline{(E_7)^2_1}\times4\psi$ \\
    \hline
   $F^{E_8\oplus E_8}$ & $\hat h_6$ & $(s,0;s,0)$ & $so(8)_1\oplus so(8)'_1\oplus so(8)''_1\oplus so(8)'''_1$ & $F^{D^+_{16}}$ \\
    \hline
    $F^{E_8\oplus E_8}$ & $-\hat h_6$ & $(s,0;0,s)$ & $so(8)_1\oplus so(8)'_1\oplus so(8)''_1\oplus so(8)'''_1$ & $F^{D^+_{16}}$ \\
    \hline
    $F^{E_8\oplus E_8}$ & $\hat h_6'$ & $(c,0;c,0)$ & $so(8)_1\oplus so(8)'_1\oplus so(8)''_1\oplus so(8)'''_1$ & $F^{D^+_{16}}$ \\
    \hline
    $F^{E_8\oplus E_8}$ & $-\hat h_6'$ & $(c,0;0,c)$ & $so(8)_1\oplus so(8)'_1\oplus so(8)''_1\oplus so(8)'''_1$ & $F^{D^+_{16}}$ \\
    \hline
    $F^{E_8\oplus E_8}$ & $\hat h_{8}^{(')}$ & $ / $ & $so(16)_1\oplus  so(16)'_1$ & $F^{E_8\oplus E_8}$ \\
    \hline
    $F^{E_8\oplus E_8}$ & $-\hat h_{8}^{(')}$ & $ / $ & $so(16)_1\oplus  so(16)'_1$ & $\overline{(E_8)_2}\times \psi$ \\
    \hline
    ${}^{\ast}F^{E_8\oplus E_8}$ & $\pm\hat h_9$ & $\bigl(0;(\Lambda_1)_7\bigr)$ & $so(16)_1\oplus su(8)'_1\oplus u(1)'_8$ & $(E_8)^2_1$ \\
    \hline
    ${}^{\ast}F^{E_8\oplus E_8}$ & $\pm\hat h_9'$ & $\bigl(v;(\Lambda_0)_6\bigr)$ & $so(16)_1\oplus su(8)'_1\oplus u(1)'_8$ & $(E_8)_1\times16\psi$ \\
    \hline
    ${}^{\ast}F^{E_8\oplus E_8}$ & $\pm\hat h_{10}$ & $\bigl((\Lambda_0)_2;0,0,2\bigr)$ & $su(8)_1\oplus u(1)_8\oplus so(12)'_1 \oplus su(2)'_1\oplus su(2)''_1$ & $(E_8)^2_1$ \\
    \hline
    ${}^{\ast}F^{E_8\oplus E_8}$ & $\pm\hat h_{10}'$ & $\bigl((\Lambda_1)_3;v,0,2\bigr)$ & $su(8)_1\oplus u(1)_8\oplus so(12)'_1 \oplus su(2)'_1\oplus su(2)''_1$ & $\overline{(E_7)^2_1}\times4\psi$ \\
    \hline
    ${}^{\ast}F^{E_8\oplus E_8}$ & $\pm\hat h_{11}$ & $\bigl((\Lambda_1)_7;s,0\bigr)$ & $su(8)_1\oplus u(1)_8\oplus so(8)'_1\oplus so(8)''_1$ & $(D_{16})_1^{+}$ \\
    \hline
    ${}^{\ast}F^{E_8\oplus E_8}$ & $\pm\hat h_{11}'$ & $\bigl((\Lambda_0)_6;c,0\bigr)$ & $su(8)_1\oplus u(1)_8\oplus so(8)'_1\oplus so(8)''_1$ & $F^{E_8\oplus E_8}$ \\
    \hline
    ${}^{\ast}F^{E_8\oplus E_8}$ & $\pm\hat h_{12}$ & $\bigl((\Lambda_1)_7;v\bigr)$ & $su(8)_1\oplus u(1)_8\oplus so(16)'_1$ & $(D_{16})_1^{+}$ \\
    \hline
    $F^{E_8\oplus E_8}$ & $\pm\hat h_{12}'$ & $\bigl((\Lambda_0)_6;0\bigr)$ & $su(8)_1\oplus u(1)_8\oplus so(16)'_1$ & $F^{E_8\oplus E_8}$ \\
    \hline
$\overline{(E_7)^2_1}\times4\psi$ & $\hat h_1$ & $(2,2,0;0,0)$ & $su(2)_1\oplus su(2)'_1\oplus so(12)_1 \oplus su(2)''_1\oplus e'_{7,1}$ & $\overline{(E_7)^2_1}\times4\psi$ \\
    \hline
   $\overline{(E_7)^2_1}\times4\psi$ & $-\hat h_1$ & $(0,0,v;0,0)$ & $su(2)_1\oplus su(2)'_1\oplus so(12)_1 \oplus su(2)''_1\oplus e'_{7,1}$ & $\overline{(E_7)^2_1}\times4\psi$ \\
    \hline
    $\overline{(E_7)^2_1}\times4\psi$ & $\hat h_1'$ & $(2,0,v;2,0)$ & $su(2)_1\oplus su(2)'_1\oplus so(12)_1 \oplus su(2)''_1\oplus e'_{7,1}$ & $(E_8)_1\times16\psi$ \\
    \hline
   $\overline{(E_7)^2_1}\times4\psi$ & $-\hat h_1'$ & $(0,0,s;2,0)$ & $su(2)_1\oplus su(2)'_1\oplus so(12)_1 \oplus su(2)''_1\oplus e'_{7,1}$ & $\overline{(E_7)^2_1}\times4\psi$ \\
    \hline
$\overline{(E_7)^2_1}\times4\psi$ & $\hat h_6$ & $(2,2,0;2,2,0)$ & $su(2)_1\oplus su(2)'_1\oplus so(12)_1 \oplus su(2)''_1\oplus su(2)'''_1\oplus so(12)'_1$ & $\overline{(D_{12})_1}\times8\psi$ \\
    \hline
    $\overline{(E_7)^2_1}\times4\psi$ & $-\hat h_6$ & $(0,0,v;2,2,0)$ & $su(2)_1\oplus su(2)'_1\oplus so(12)_1 \oplus su(2)''_1\oplus su(2)'''_1\oplus so(12)'_1$ & $F^{D^+_{16}}$ \\
    \hline
    $\overline{(E_7)^2_1}\times4\psi$ & $\hat h_6'$ & $(2,0,v;0,2,0)$ & $su(2)_1\oplus su(2)'_1\oplus so(12)_1 \oplus su(2)''_1\oplus su(2)'''_1\oplus so(12)'_1$ & $F^{E_8\oplus E_8}$ \\
    \hline
    $\overline{(E_7)^2_1}\times4\psi$ & $-\hat h_6'$ & $(0,2,0;0,2,0)$ & $su(2)_1\oplus su(2)'_1\oplus so(12)_1 \oplus su(2)''_1\oplus su(2)'''_1\oplus so(12)'_1$ & $\overline{(E_7)^2_1}\times4\psi$ \\
    \hline
    
   $\overline{(E_7)^2_1}\times4\psi$ & $\hat h_4$ & $(0,\frac32,-\frac12;0,\frac32,-\frac12)$ & $e_{6,1}\oplus u(1)_6\oplus u(1)_2 \oplus e'_{6,1}\oplus u(1)'_6\oplus u(1)'_2$ & $\overline{(E_7)^2_1}\times4\psi$ \\
    \hline
    $\overline{(E_7)^2_1}\times4\psi$ & $-\hat h_4$ & $(0,-\frac32,\frac12;0,\frac32,-\frac12)$ & $e_{6,1}\oplus u(1)_6\oplus u(1)_2 \oplus e'_{6,1}\oplus u(1)'_6\oplus u(1)'_2$ & $\overline{(E_7)^2_1}\times4\psi$ \\
    \hline
    $\overline{(E_7)^2_1}\times4\psi$ & $\hat h_4'$ & $(0,-\frac32,-\frac12;0,\frac32,\frac12)$ & $e_{6,1}\oplus u(1)_6\oplus u(1)_2 \oplus e'_{6,1}\oplus u(1)'_6\oplus u(1)'_2$ & $\overline{(E_7)^2_1}\times4\psi$ \\
    \hline
    $\overline{(E_7)^2_1}\times4\psi$ & $-\hat h_4'$ & $(0,\frac32,\frac12;0,\frac32,\frac12)$ & $e_{6,1}\oplus u(1)_6\oplus u(1)_2 \oplus e'_{6,1}\oplus u(1)'_6\oplus u(1)'_2$ & $\overline{(E_7)^2_1}\times4\psi$ \\
    \hline
    $\overline{(E_7)^2_1}\times4\psi$ & $\hat h_5$ & $\bigl((\Lambda_1)_1,(\Lambda_1)_1\bigr)$ & $su(8)_1\oplus u(1)_8\oplus su(8)'_1\oplus u(1)'_8$ & $\overline{(A_{15})_1}\times2\psi$ \\
    \hline
    $\overline{(E_7)^2_1}\times4\psi$ & $-\hat h_5$ & $\bigl((\Lambda_1)_1,(\Lambda_7)_7\bigr)$ & $su(8)_1\oplus u(1)_8\oplus su(8)'_1\oplus u(1)'_8$ & $\overline{(A_{15})_1}\times2\psi$ \\
    \hline
    \end{tabular}%
    
    }
\end{table}

\begin{table}[ph!]
    \centering
    \footnotesize
    \setlength{\tabcolsep}{4pt}
    \renewcommand{\arraystretch}{1.05}

    \resizebox{\linewidth}{!}{%
    \begin{tabular}[t]{|c|c|c|c|c|}
    \hline
    $F$ & $h$ & $x$ type & Preserved subalgebra & Orbifold theory \\
    \hline
   $\overline{(E_7)^2_1}\times4\psi$ & $\hat h_5'$ & $\bigl((\Lambda_1)_7,(\Lambda_7)_1\bigr)$ & $su(8)_1\oplus u(1)_8\oplus su(8)'_1\oplus u(1)'_8$ & $\overline{(A_{15})_1}\times2\psi$ \\
    \hline
   $\overline{(E_7)^2_1}\times4\psi$ & $-\hat h_5'$ & $\bigl((\Lambda_1)_7,(\Lambda_1)_7\bigr)$ & $su(8)_1\oplus u(1)_8\oplus su(8)'_1\oplus u(1)'_8$ & $\overline{(A_{15})_1}\times2\psi$ \\
    \hline
     $\overline{(E_7)^2_1}\times4\psi$ & $\hat h_7$ & $/$ & $(e_7)_1 \oplus su(2) \oplus (e_7)_1' \oplus su(2)'$ & $\overline{(E_7)^2_1}\times4\psi$ \\
    \hline
   $\overline{(E_7)^2_1}\times4\psi$ & $-\hat h_7$ & $/$ & $(e_7)_1 \oplus su(2) \oplus (e_7)_1' \oplus su(2)'$ & $\overline{(E_8)_2}\times \psi$ \\
    \hline
    $\overline{(E_7)^2_1}\times4\psi$ & $\hat h'_7$ & $/$ & $(e_7)_1 \oplus su(2) \oplus (e_7)_1' \oplus su(2)'$ & $\overline{(E_8)_2}\times \psi$ \\
    \hline
    $\overline{(E_7)^2_1}\times4\psi$ & $-\hat h'_7$ & $/$ & $(e_7)_1 \oplus su(2) \oplus (e_7)_1' \oplus su(2)'$ & $\overline{(E_7)^2_1}\times4\psi$ \\
    \hline
     
    ${}^{\ast}\overline{(E_7)^2_1}\times4\psi$ & $\pm\hat h_8$ & $\bigl(0,0;(\Lambda_1)_1\bigr)$ & $su(2)_1\oplus e_{7,1}\oplus su(8)'_1\oplus u(1)'_8$ & $(E_8)^2_1$ \\
    \hline
   ${}^{\ast}\overline{(E_7)^2_1}\times4\psi$ & $\pm\hat h_8'$ & $\bigl(2,0;(\Lambda_7)_1\bigr)$ & $su(2)_1\oplus e_{7,1}\oplus su(8)'_1\oplus u(1)'_8$ & $(E_8)_1\times16\psi$ \\
    \hline
    ${}^{\ast}\overline{(E_7)^2_1}\times4\psi$ & $\pm\hat h_9$ & $(0,2,0;0,\frac32,-\frac12)$ & $so(12)_1\oplus su(2)_1\oplus su(2)'_1 \oplus e'_{6,1}\oplus u(1)'_6\oplus u(1)'_2$ & $(E_8)^2_1$ \\
    \hline
    ${}^{\ast}\overline{(E_7)^2_1}\times4\psi$ & $\pm\hat h_9'$ & $(0,2,2;0,-\frac32,-\frac12)$ & $so(12)_1\oplus su(2)_1\oplus su(2)'_1 \oplus e'_{6,1}\oplus u(1)'_6\oplus u(1)'_2$ & $\overline{(E_7)^2_1}\times4\psi$ \\
    \hline
    ${}^{\ast}\overline{(E_7)^2_1}\times4\psi$ & $\pm\hat h_{10}$ & $(0,\frac32,-\frac12;2,0)$ & $e_{6,1}\oplus u(1)_6\oplus u(1)_2 \oplus su(2)'_1\oplus e'_{7,1}$ & $(E_8)^2_1$ \\
    \hline
    ${}^{\ast}\overline{(E_7)^2_1}\times4\psi$ & $\pm\hat h_{10}'$ & $(0,-\frac32,-\frac12;0,0)$ & $e_{6,1}\oplus u(1)_6\oplus u(1)_2 \oplus su(2)'_1\oplus e'_{7,1}$ & $\overline{(E_7)^2_1}\times4\psi$ \\
    \hline
    ${}^{\ast}\overline{(E_7)^2_1}\times4\psi$ & $\pm\hat h_{11}$ & $\bigl((\Lambda_1)_1;v,0,0\bigr)$ & $su(8)_1\oplus u(1)_8\oplus so(12)'_1 \oplus su(2)'_1\oplus su(2)''_1$ & $(D_{16})_1^{+}$ \\
    \hline
    ${}^{\ast}\overline{(E_7)^2_1}\times4\psi$ & $\pm\hat h_{11}'$ & $\bigl((\Lambda_7)_1;v,0,2\bigr)$ & $su(8)_1\oplus u(1)_8\oplus so(12)'_1 \oplus su(2)'_1\oplus su(2)''_1$ & $F^{E_8\oplus E_8}$ \\
    \hline
    $16\psi\times(E_8)_1$ & $\hat h_1$ & $(0,v)$ & $so(16)_1\oplus so(16)'_1$ & $16\psi\times(E_8)_1$ \\
    \hline
    $16\psi\times(E_8)_1$ & $-\hat h_1$ & $(s,v)$ & $so(16)_1\oplus so(16)'_1$ & $F^{E_8 \oplus E_8}$ \\
    \hline
    $16\psi\times(E_8)_1$ & $\hat h_1'$ & $(c,v)$ & $so(16)_1\oplus so(16)'_1$ & $F^{D^+_{16}}$ \\
    \hline
  $16\psi\times(E_8)_1$ & $-\hat h_1'$ & $(v,v)$ & $so(16)_1\oplus so(16)'_1$ & $32\psi$ \\
    \hline
    $16\psi\times(E_8)_1$ & $\hat h_2$ & $(0,0,2;0,2)$ & $so(12)_1\oplus su(2)_1\oplus su(2)'_1 \oplus e_{7,1}\oplus su(2)''_1$ & $16\psi\times(E_8)_1$ \\
    \hline
    $16\psi\times(E_8)_1$ & $-\hat h_2$ & $(s,2,2;0,2)$ & $so(12)_1\oplus su(2)_1\oplus su(2)'_1 \oplus e_{7,1}\oplus su(2)''_1$ & $\overline{(E_7)^2_1}\times4\psi$ \\
    \hline
    $16\psi\times(E_8)_1$ & $\hat h_2'$ & $(c,2,2;0,2)$ & $so(12)_1\oplus su(2)_1\oplus su(2)'_1 \oplus e_{7,1}\oplus su(2)''_1$ & $\overline{(E_7)^2_1}\times4\psi$ \\
    \hline
    $16\psi\times(E_8)_1$ & $-\hat h_2'$ & $(v,0,2;0,2)$ & $so(12)_1\oplus su(2)_1\oplus su(2)'_1 \oplus e_{7,1}\oplus su(2)''_1$ & $16\psi\times(E_8)_1$ \\
    \hline
    $16\psi\times(E_8)_1$ & $\hat h_3$ & $(0,s;0)$ & $so(8)_1\oplus so(8)'_1\oplus e_{8,1}$ & $16\psi\times(E_8)_1$ \\
    \hline
    $16\psi\times(E_8)_1$ & $-\hat h_3$ & $(s,0;0)$ & $so(8)_1\oplus so(8)'_1\oplus e_{8,1}$ & $16\psi\times(E_8)_1$ \\
    \hline
    $16\psi\times(E_8)_1$ & $\hat h_3'$ & $(c,0;0)$ & $so(8)_1\oplus so(8)'_1\oplus e_{8,1}$ & $16\psi\times(E_8)_1$ \\
    \hline
    $16\psi\times(E_8)_1$ & $-\hat h_3'$ & $(v,s;0)$ & $so(8)_1\oplus so(8)'_1\oplus e_{8,1}$ & $16\psi\times(E_8)_1$ \\
    \hline
    $16\psi\times(E_8)_1$ & $\hat h_4$ & $(0,s;v)$ & $so(8)_1\oplus so(8)'_1\oplus so(16)_1$ & $\overline{(D_{12})_1}\times8\psi$ \\
    \hline
    $16\psi\times(E_8)_1$ & $-\hat h_4$ & $(s,0;v)$ & $so(8)_1\oplus so(8)'_1\oplus so(16)_1$ & $\overline{(D_{12})_1}\times8\psi$ \\
    \hline
    $16\psi\times(E_8)_1$ & $\hat h_4'$ & $(c,0;v)$ & $so(8)_1\oplus so(8)'_1\oplus so(16)_1$ & $\overline{(D_{12})_1}\times8\psi$ \\
    \hline
    $16\psi\times(E_8)_1$ & $-\hat h_4'$ & $(v,s;v)$ & $so(8)_1\oplus so(8)'_1\oplus so(16)_1$ & $\overline{(D_{12})_1}\times8\psi$ \\
    \hline
    ${}^{\ast}16\psi\times(E_8)_1$ & $\hat h_6$ & $\bigl((\Lambda_0)_2;0,2\bigr)$ & $su(8)_1\oplus u(1)_8\oplus e_{7,1}\oplus su(2)_1$ & $(E_8)^2_1$ \\
    \hline
    ${}^{\ast}16\psi\times(E_8)_1$ & $\hat h_6'$ & $\bigl((\Lambda_7)_5;0,2\bigr)$ & $su(8)_1\oplus u(1)_8\oplus e_{7,1}\oplus su(2)_1$ & $\overline{(E_7)^2_1}\times4\psi$ \\
    \hline
    ${}^{\ast}16\psi\times(E_8)_1$ & $\hat h_7$ & $\bigl((\Lambda_1)_{-1};0\bigr)$ & $su(8)_1\oplus u(1)_8\oplus e_{8,1}$ & $V^{E_8 \oplus E_8} \times Arf$ \\
    \hline
    ${}^{\ast}16\psi\times(E_8)_1$ & $\hat h_7'$ & $\bigl((\Lambda_2)_4;0\bigr)$ & $su(8)_1\oplus u(1)_8\oplus e_{8,1}$ & $16\psi\times(E_8)_1$ \\
    \hline
    ${}^{\ast}16\psi\times(E_8)_1$ & $\hat h_8$ & $\bigl((\Lambda_1)_{-1};v\bigr)$ & $su(8)_1\oplus u(1)_8\oplus so(16)_1$ & $V^{D^+_{16}} \times Arf$ \\
    \hline
   ${}^{\ast}16\psi\times(E_8)_1$ & $\hat h_8'$ & $\bigl((\Lambda_2)_4;v\bigr)$ & $su(8)_1\oplus u(1)_8\oplus so(16)_1$ & $F^{E_8 \oplus E_8}$ \\
    \hline
        $\overline{(E_8)_2}\times\psi$ & $\hat h_1$ & $(2\Lambda_1,0,0)$ & $so(16)_2 \oplus \text{Vir}'_{c=1/2}\oplus \text{Vir}_{c=1/2}$ & $\overline{(A_{15})_1}\times2\psi$ \\
    \hline
     $\overline{(E_8)_2}\times\psi$ & $-\hat h_1$ & $/$ & $so(16)_2 \oplus \text{Vir}'_{c=1/2}\oplus \text{Vir}_{c=1/2}$ & $F^{D_{16}^+}$ \\
    \hline
     $\overline{(E_8)_2}\times\psi$ & $\hat h_1'$ & $/$ & $so(16)_2 \oplus \text{Vir}'_{c=1/2}\oplus \text{Vir}_{c=1/2}$ & $F^{E_8 \oplus E_8}$ \\
    \hline
     $\overline{(E_8)_2}\times\psi$ & $-\hat h_1'$ & $/$  & $so(16)_2 \oplus \text{Vir}'_{c=1/2}\oplus \text{Vir}_{c=1/2}$ & $\overline{(E_8)_2}\times\psi$ \\
    \hline
     $\overline{(E_8)_2}\times\psi$ & $\hat h_2$ & $(3,0,0,0)$ & $su(2)_2 \oplus  (e_7)_2\oplus\text{Vir}'_{c=7/10}\oplus \text{Vir}_{c=1/2}$ & $\overline{(E_8)_2}\times\psi$ \\
    \hline
    $\overline{(E_8)_2}\times\psi$ & $-\hat h_2$ & $/$ & $su(2)_2 \oplus  (e_7)_2  \oplus\text{Vir}'_{c=7/10}\oplus \text{Vir}_{c=1/2}$ & $\overline{(E_8)_2}\times\psi$ \\
    \hline
    $\overline{(E_8)_2}\times\psi$ & $\hat h_2'$ & $/$ & $su(2)_2 \oplus  (e_7)_2\oplus\text{Vir}'_{c=7/10}\oplus \text{Vir}_{c=1/2}$ & $\overline{(E_8)_2}\times\psi$ \\
    \hline
    $\overline{(E_8)_2}\times\psi$ & $-\hat h_2'$ & $/$ & $su(2)_2 \oplus  (e_7)_2\oplus \text{Vir}'_{c=7/10}\oplus \text{Vir}_{c=1/2}$ & $\overline{(E_7)^2_1}\times4\psi$ \\
    \hline
    \end{tabular}%
    }
    \caption{Lifts of the $\mathbb{Z}_2$ symmetries of $V^{E_8\oplus E_8}$ to its fermionizations and the resulting orbifold theories. We adopt the same notation as in Table \ref{t:MAIN_TABLE_1}.}
    \label{t:MAIN_TABLE_2}
\end{table}

\newpage
\clearpage

\subsubsection{Lifts to the fermionizations of $V^{D^+_{16}}$}
As discussed in Section \ref{s:fermionization}, the bosonic theory $V^{D_{16}^+}$ admits four inequivalent conjugacy classes of non-anomalous $\mathbb{Z}_2$ symmetries with respect to which the fermionization procedure can be implemented, giving rise to the four fermionic theories summarized in Figure \ref{fig:Tachikawa_web}. Our aim is now to classify the remaining bosonic $\mathbb{Z}_2$ symmetries that can be lifted to these fermionic theories.\\
Following the strategy described above, we fix a representative $f$ for each of the four conjugacy classes $\left[ 0_1 \right]$, $\left[ 4 \right]$, $\left[ (0,16)_0 \right]$ and $\left[ 8 \right]$ of $\operatorname{Aut}(V^{D_{16}^+})$. Using GAP, we  enumerate the conjugacy classes of order-two elements within each centralizer $C_{\operatorname{Aut}(V^{D_{16}^+})}(f)$\footnote{ Notice that in GAP we look for conjugate elements that belong to the same maximal torus not to the full centralizer. This exhausts the analysis when the centralizer is connected, as in the case of the classes $\left[ 0_1 \right]$ and $\left[ 4 \right]$.}. The results of this analysis, together with the number of such conjugacy classes is reported in Table \ref{t:conj_classes_Z2_VD16+} (notice that this number includes in each case the class of $f$ itself).\\
For each of these conjugacy classes, we then choose a representative $h$ and, for $h\neq f$, we analyze the 't Hooft anomalies of the $\mathbb{Z}_2 \times \mathbb{Z}_2$ symmetry group generated by $f$ and $h$. If $h$ is individually anomalous, we discard the corresponding pair $(f,h)$. If $h$ is non-anomalous but the product $fh$ is anomalous, the two symmetries exhibit a non-trivial mixed anomaly, and the corresponding lifts to the fermionic theory are of order four. Finally, if both $h$ and $fh$ are non-anomalous, the mixed anomaly vanishes and the resulting lifts are of order two.
\begin{table}[h!]
    \centering
    \begin{tabular}{|c|c|c|}
\hline
\textbf{$\left[ f \right]$} &  \textbf{Preserved subalgebra} &  $ \# \left[ h \right] $\\ \hline
$\left[ 0_1 \right]$ & $so(32)_1 $ &  $7$ \\ \hline
 $\left[ 4 \right]$&  $so(24)_1 \oplus so(8)_1$ &  $22$ \\ \hline
$\left[ (0,16)_0\right]$ & $su(16)_1 \oplus u(1)$ &  $19$ \\ \hline
$\left[ 8 \right]$&  $so(16)_1 \oplus so(16)_1$ &  $20$ \\ \hline
\end{tabular}
    \caption{Conjugacy classes of non-anomalous $\mathbb{Z}_2$ symmetries of $V^{D_{16}^+}$. For each class $[f]$, we report the preserved affine subalgebra and the number of conjugacy classes of order-two elements in the corresponding centralizer, including the class of $f$ itself. }
    \label{t:conj_classes_Z2_VD16+}
\end{table}

Let us analyze the pairs $(f,h)$ leading to consistent lifts for all the classes listed in Table \ref{t:conj_classes_Z2_VD16+}. Let us start with the class $\left[ f\right] = \left[ 0_1 \right]$.  Fixed the representative
\begin{equation}
    f_{0_1} = \left( 0, 0, 0, 0, 0, 0, 0, 0, 0, 0, 0, 0, 0, 0, 1, 1 \right)
\end{equation}
 in the basis \eqref{e:basis_D16plus}, and excluding the class of $f_{0_1}$ itself, there are only two conjugacy classes of involutions in the centralizer that are completely anomaly-free and therefore give rise to order-two lifts. The representative vectors for these two classes are
\begin{eqaed}
    \begin{split}
        & h_1 = \left( 0, 0, 0, 0, 0, 0, 0, 0, 0, 0, 0, 0, 1, 0, 0, 1 \right) \\
        & h_2 = \left(  0, 0, 0, 0, 0, 0, 0, 0, 1, 0, 1, 0, 1, 0, 0, 1  \right)
    \end{split}
\end{eqaed}
respectively corresponding to elements in the conjugacy classes $\left[ 4 \right]$ and $\left[ 8 \right]$ of $\operatorname{Aut}(V^{D^+_{16}})$. Another conjugacy class is free of pure anomalies but exhibits a mixed anomaly with $f_{0_1}$, and therefore lifts to an order-four symmetry in the fermionic theory. A representative of this class in the basis \eqref{e:basis_D16plus} is
\begin{equation}
    h_3 = \left(  1, 0, 0, 0, 0, 0, 0, 0, 0, 0, 0, 0, 0, 0, 0, 0\right) \,,
\end{equation}
corresponding to an element of the conjugacy class $\left[ (0,16)_0 \right]$ of $\operatorname{Aut}(V^{D^+_{16}})$. The remaining three conjugacy classes of involutions in the centralizer are anomalous.\\
For the class $\left[ f \right]=\left[ 4 \right]$, let us fix the representative
\begin{equation}
    f_4 = \left(  0, 0, 0, 0, 1, 0, 1, 0, 1, 0, 1, 0, 1, 0, 1, 0 \right) \, . 
\end{equation}
Among the $22$ conjugacy classes of order-two elements in the corresponding centralizer, and excluding the class of $f_4$ itself, only seven are completely anomaly-free and therefore lift to potentially independent order-two symmetries in the corresponding fermionic theory. The representative vectors for these seven classes are
\begin{equation}
    \begin{split}
        & h_1 = \left( 0, 0, 0, 0, 0, 0, 0, 0, 0, 0, 0, 0, 0, 0, 1, 1  \right) \\
        & h_2 = \left(  0, 0, 0, 0, 0, 0, 0, 0, 0, 0, 0, 0, 1, 0, 0, 1 \right) \\
        & h_3 = \left( 0, 0, 0, 0, 0, 0, 0, 0, 1, 0, 1, 0, 1, 0, 0, 1\right) \\
        & h_4 = \left( 0, 0, 0, 0, 1, 0, 1, 0, 1, 0, 1, 0, 1, 0, 0, 1  \right) \\
        & h_5 = \left( 0, 0, 1, 0, 0, 0, 0, 0, 0, 0, 0, 0, 0, 0, 0, 1 \right) \\
        & h_6 = \left(   0, 0, 1, 0, 0, 0, 0, 0, 0, 0, 1, 0, 1, 0, 0, 1\right) \\
        & h_7 = \left( 1, 0, 0, 0, 0, 0, 0, 0, 0, 0, 0, 0, 0, 0, 0, 0 \right)
    \end{split}
\end{equation}
corresponding to elements in the conjugacy classes $\left[ 0_1 \right]$, $\left[ 4 \right]$, $\left[ 8 \right]$, $\left[ 4 \right]$,  $\left[ 4 \right]$, $\left[ 8 \right]$ and $\left[ (0,16)_0 \right]$ of $\operatorname{Aut}(V^{D^+_{16}})$, respectively. The two pairs of representatives $\left( h_1 , h_4\right)$ and $\left( h_2, h_3\right)$ give rise to the same lifts because they satisfy the condition \eqref{e:equivalence_lifts}. There are four additional conjugacy classes that exhibit a mixed anomaly with $f_4$, and lift to order-four symmetries in the corresponding fermionic theory. Their representative vectors are
\begin{equation}
    \begin{split}
        & h_8 = \left(0, 0, 0, 1, 0, 0, 0, 0, 0, 0, 0, 0, 0, 0, 0, 1 \right) \\
        & h_9= \left(  0, 0, 0, 1, 0, 0, 0, 0, 0, 0, 1, 0, 1, 0, 0, 1 \right) \\
        & h_{10} = \left(  0, 0, 0, 1, 0, 0, 1, 0, 1, 0, 1, 0, 1, 0, 0, 1  \right) \\
        & h_{11} = \left( 1, 0, 0, 1, 0, 0, 0, 0, 0, 0, 0, 0, 0, 0, 1, 0  \right)
    \end{split}
\end{equation}
corresponding to elements in the classes $\left[ 4 \right]$, $\left[ 8 \right]$, $\left[ 4\right]$ and $\left[ (0,16)_0\right]$ of $\operatorname{Aut}(V^{D^+_{16}})$. The remaining ten classes are anomalous. \\
Let us fix now the representative 
\begin{equation}
    f_{(0,16)}= \left( 1, 0, 0, 0, 0, 0, 0, 0, 0, 0, 0, 0, 0, 0, 0, 0 \right)
\end{equation}
for the conjugacy class $\left[ f\right]= \left[ (0,16)_0 \right]$. There are four conjugacy classes of the corresponding centralizer that are free of anomalies and lift to order-two symmetries. The associated representatives are the vectors
\begin{equation}
    \begin{split}
        & h_1= \left( 0, 0, 0, 0, 0, 0, 0, 0, 0, 0, 0, 0, 1, 0, 1, 0 \right) \\
        & h_2 = \left( 0, 0, 0, 0, 0, 0, 0, 0, 1, 0, 1, 0, 1, 0, 1, 0 \right) \\
        & h_3 = \left(  1, 0, 0, 0, 0, 0, 0, 0, 0, 0, 0, 0, 1, 0, 1, 0 \right) \\
        & h_4= \left( 1, 0, 0, 0, 0, 0, 0, 0, 1, 0, 1, 0, 1, 0, 1, 0 \right)
    \end{split}
\end{equation}
corresponding to elements in the conjugacy classes $\left[ 4 \right]$, $\left[ 8 \right]$, $\left[ (0,16)_0\right]$ and $\left[ (0,16)_0\right]$ in $\operatorname{Aut}(V^{D^+_{16}})$. The two pairs of representatives $\left( h_1 , h_3\right)$ and $\left( h_2, h_4\right)$ give rise to the same lifts because they satisfy the condition \eqref{e:equivalence_lifts}. Beyond those, there are five conjugacy classes that have mixed anomaly and lift to order four symmetries:
\begin{equation}
    \begin{split}
        & h_5 = \left( 0, 0, 0, 0, 0, 0, 0, 0, 0, 0, 0, 0, 0, 0, 1, 1 \right) \\
        & h_6 = \left( 0, 0, 0, 0, 0, 0, 0, 0, 0, 0, 0, 0, 1, 0, 0, 1 \right) \\
        & h_7 = \left( 0, 0, 0, 0, 0, 0, 0, 0, 1, 0, 1, 0, 1, 0, 0, 1 \right) \\
        & h_8 = \left( 1, 0, 0, 0, 0, 0, 0, 0, 0, 0, 0, 0, 0, 0, 0, 1  \right) \\
        & h_9= \left( 1, 0, 0, 0, 0, 0, 0, 0, 0, 0, 1, 0, 1, 0, 0, 1 \right) \\
    \end{split}
\end{equation}
corresponding to elements in the conjugacy classes $\left[0_1 \right]$, $\left[ 4 \right]$, $\left[ 8 \right]$, $\left[(0,16)_0 \right]$ and $\left[(0,16)_0 \right]$, respectively, of $\operatorname{Aut}(V^{D^+_{16}})$. The remaining classes are anomalous. \\
Finally, let us fix the representative
\begin{equation}
    f_8 = \left( 0, 0, 0, 0, 0, 0, 0, 0, 1, 0, 1, 0, 1, 0, 1, 0 \right)
\end{equation}
for the class $\left[ f\right] = \left[ 8\right]$. There are seven free anomaly classes that lift to order-two symmetries in the corresponding fermionic theory. They are associated to the following representatives:
\begin{equation}
    \begin{split}
        & h_1 = \left(  0, 0, 0, 0, 0, 0, 0, 0, 0, 0, 0, 0, 0, 0, 1, 1 \right) \\
        & h_2 = \left(0, 0, 0, 0, 0, 0, 0, 0, 0, 0, 0, 0, 1, 0, 0, 1 \right) \\
        & h_3 = \left(  0, 0, 0, 0, 0, 0, 0, 0, 1, 0, 1, 0, 1, 0, 0, 1 \right) \\
        & h_4= \left( 0, 0, 0, 0, 0, 0, 1, 0, 0, 0, 0, 0, 0, 0, 0, 1 \right) \\
        & h_5 = \left(  0, 0, 0, 0, 0, 0, 1, 0, 0, 0, 1, 0, 1, 0, 0, 1  \right) \\
        & h_6 = \left( 0, 0, 0, 0, 1, 0, 1, 0, 0, 0, 0, 0, 1, 0, 0, 1 \right) \\
        & h_7 = \left(  1, 0, 0, 0, 0, 0, 0, 0, 0, 0, 0, 0, 0, 0, 0, 0 \right) \\
    \end{split}
\end{equation}
corresponding to elements in the classes $\left[ 0_1 \right]$, $\left[ 4\right]$, $\left[ 8 \right]$, $\left[ 4\right]$, $\left[ 8 \right]$, $\left[ 8 \right]$ and $\left[ (0,16)_0 \right]$ in $\operatorname{Aut}(V^{D^+_{16}})$. The two pairs of representatives $\left( h_1 , h_3\right)$ and $\left( h_4, h_5\right)$ give rise to the same lifts because they satisfy the condition \eqref{e:equivalence_lifts}. Apart from these, there are four more conjugacy classes with a mixed anomaly that lift to order-four symmetries in the corresponding fermionic theory, with representatives
\begin{equation}
    \begin{split}
        & h_8 = \left(  0, 0, 0, 0, 0, 0, 0, 1, 0, 0, 0, 0, 0, 0, 0, 1  \right) \\
        & h_9 = \left( 0, 0, 0, 0, 0, 0, 0, 1, 0, 0, 1, 0, 1, 0, 0, 1 \right) \\
        & h_{10} = \left(  0, 0, 0, 0, 0, 1, 0, 1, 0, 0, 0, 0, 1, 0, 0, 1 \right) \\
        & h_{11} = \left( 1, 0, 0, 0, 0, 0, 0, 1, 0, 0, 0, 0, 0, 0, 1, 0\right)
    \end{split}
\end{equation}
corresponding to elements in the classes $\left[ 4\right]$, $\left[ 8\right]$, $\left[ 8\right]$ and $\left[ (0,16)_0\right]$ of $\operatorname{Aut}(V^{D^+_{16}})$. All the remaining classes are anomalous.\\

We lift all the non-anomalous symmetries listed in this subsection to the corresponding fermionic theories $F$. Each representative gives rise to four lifts of the form \eqref{e:four_lifts}. For each of these lifts, we compute the associated orbifold model obtained by gauging the corresponding symmetry in $F$ and identify the resulting theory within the web of two-dimensional chiral CFTs with central charge $c_L=16$. The results are summarized in Table \ref{t:MAIN_TABLE_1}.

\subsubsection{Lifts to the fermionizations of $V^{E_8 \oplus E_8}$}
In this subsection, we repeat for $V^{E_8 \oplus E_8}$ the same analysis performed for $V^{D^+_{16}}$ in the previous subsection. We start from the four non-anomalous conjugacy classes $\left[ a_1 \right]$, $\left[ a_1 a_2 \right]$, $\left[ b_1 b_2 \right]$ and $\left[ \sigma \right]$ of order-two symmetries of $V^{E_8 \oplus E_8}$, classified in \cite{BoyleSmith:2023xkd}, to construct the four fermionic theories (shown in Figure \ref{fig:Tachikawa_web}) $\left( E_8 \right)_1 \times 16 \psi$, $F^{E_8 \oplus E_8}$, $\overline{(E_7)_1^2} \times 4 \psi$ and $\overline{(E_8)_2} \times \psi$, respectively. We then fix a representative $f$ for each of these classes and classify the conjugacy classes $\left[ h \right]$ of order-two symmetries inside the corresponding centralizer $C_{\operatorname{Aut}(V^{E_8 \oplus E_8})}(f)$ that give rise to well-defined and potentially independent lifts in the corresponding fermionic theory. In Table \ref{t:conj_classes_Z2_VE8+E8}, we summarize the non-anomalous conjugacy classes $\left[ f \right]$ and, for each of them, the number of conjugacy classes of order-two elements in the corresponding centralizer.
\begin{table}[h!]
    \centering
    \begin{tabular}{|c|c|c|}
\hline
\textbf{$\left[ f \right]$} &  \textbf{Preserved subalgebra} &  $ \# \left[ h \right] $\\ \hline
$\left[ a_1 \right]$ & $so(16)_1 \oplus e'_{8,1} $ &  $17$ \\ \hline
 $\left[ a_1a_2 \right]$&  $so(16)_1 \oplus so(16)'_1$ &  $21$ \\ \hline
$\left[ b_1 b_2 \right]$ & $e_{7,1} \oplus su(2)_1 \oplus e'_{7,1} \oplus su(2)'_1$ &  $21$ \\ \hline
$\left[ \sigma \right]$&  $e_{8,2}$ &  $5$ \\ \hline
\end{tabular}
    \caption{Conjugacy classes of non-anomalous $\mathbb{Z}_2$ symmetries of $V^{E_8 \oplus E_8}$. For each class $[f]$, we report the preserved affine subalgebra of $e_{8,1} \oplus e_{8,1}$ and the number of conjugacy classes of order-two elements in the corresponding centralizer, including the class of $f$ itself. }
    \label{t:conj_classes_Z2_VE8+E8}
\end{table}

Let us start with the class $\left[ a_1 \right]$ and let us fix the following representative:
\begin{equation}
    f_{a_1} = \left( 1, 0, 0, 0, 0, 0, 1, 1, 0, 0, 0, 0, 0, 0, 0, 0\right)
\end{equation}
written with respect to the basis \eqref{e:basis_E8E8}. Excluding the class of $f_{a_1}$ itself, there are five completely anomaly-free conjugacy classes of involutions in $C_{\operatorname{Aut}(V^{E_8 \oplus E_8})}(f_{a_1})$ that lift to order-two symmetries in $(E_8)_1 \times 16 \psi$. The representative vectors for these classes are
\begin{equation}
    \begin{split}
        & h_1 = \left( 0, 0, 0, 0, 0, 0, 0, 0, 0, 0, 0, 0, 0, 0, 1, 1 \right) \\
        & h_2= \left( 0, 0, 0, 0, 0, 0, 1, 0, 0, 0, 0, 0, 0, 0, 0, 1 \right) \\
        & h_3 = \left(  0, 0, 0, 0, 1, 0, 1, 0, 0, 0, 0, 0, 0, 0, 0, 0 \right) \\
        & h_4 = \left( 0, 0, 0, 0, 1, 0, 1, 0, 0, 0, 0, 0, 0, 0, 1, 1\right) \\
        & h_5 = \left(  1, 0, 0, 0, 0, 0, 1, 1, 0, 0, 0, 0, 0, 0, 1, 1 \right)
    \end{split}
\end{equation}
corresponding to elements in the classes $\left[a_1 \right]$, $\left[ b_1 b_2 \right]$, $\left[ a_1 \right]$, $\left[ a_1 a_2 \right]$ and $\left[ a_1 a_2\right]$ of $\operatorname{Aut}(V^{E_8 \oplus E_8})$, respectively. The pair $\left( h_1, h_5 \right)$ gives rise to the same set of lifts in the fermionic theory by the condition \eqref{e:equivalence_lifts}. There are three additional classes that exhibit a mixed anomaly with $f_{a_1}$ and lift to order four symmetries in the fermionic theory. Their representative vectors are
\begin{equation}
    \begin{split}
        & h_6 = \left(0, 0, 0, 0, 0, 0, 0, 1, 0, 0, 0, 0, 0, 0, 0, 1 \right) \\
        & h_7 = \left( 0, 0, 0, 0, 0, 0, 1, 1, 0, 0, 0, 0, 0, 0, 0, 0 \right) \\
        &h_8 = \left( 0, 0, 0, 0, 0, 0, 1, 1, 0, 0, 0, 0, 0, 0, 1, 1\right) \\
    \end{split}
\end{equation}
corresponding to elements in the classes $\left[ b_1 b_2\right]$, $\left[ a_1\right]$ and $\left[ a_1 a_2 \right]$ of $\operatorname{Aut}(V^{E_8 \oplus E_8})$, respectively. The remaining classes are anomalous. \\
For the class $\left[ a_1a_2 \right]$, let us fix the representative
\begin{equation}
    f_{a_1 a_2} = \left( 1, 0, 0, 0, 0, 0, 1, 1, 1, 0, 0, 0, 0, 0, 1, 1\right) \, .
\end{equation}
Among the $21$ conjugacy classes of order two elements of the centralizer of this representative in $\operatorname{Aut}(V^{E_8 \oplus E_8})$, we have eight classes completely anomaly-free that lift to order two symmetries in the fermionic theory $F^{E_8 \oplus E_8}$. The representative vectors for each of these classes are:
\begin{equation}
\label{e:a1a2representatives}
    \begin{split}
        & h_1 = \left(  0, 0, 0, 0, 0, 0, 0, 0, 0, 0, 0, 0, 1, 0, 1, 0 \right) \\
        & h_2 = \left( 0, 0, 0, 0, 0, 0, 0, 0, 1, 0, 0, 0, 0, 0, 1, 1\right)\\
        & h_3= \left(  0, 0, 0, 0, 0, 0, 0, 1, 0, 0, 0, 0, 0, 0, 0, 1\right) \\
        & h_4 = \left(  0, 0, 0, 0, 0, 0, 1, 0, 0, 0, 0, 0, 0, 0, 1, 0 \right) \\
        & h_5 = \left( 0, 0, 0, 0, 0, 0, 1, 1, 0, 0, 0, 0, 0, 0, 1, 1 \right) \\
        & h_6 = \left(  0, 0, 0, 0, 1, 0, 1, 0, 0, 0, 0, 0, 1, 0, 1, 0\right) \\
        & h_7 = \left( 0, 0, 0, 0, 1, 0, 1, 0, 1, 0, 0, 0, 0, 0, 1, 1 \right) \\
        &h_8 = \left[ \left( 0, 0, 0, 0, 0, 0, 0, 0, 0, 0, 0, 0, 0, 0, 0, 0 \right), 1 \right]
    \end{split}
\end{equation}
corresponding to elements in the classes $\left[ a_1\right]$, $\left[ a_1\right]$, $ \left[ b_1 b_2\right]$, $ \left[ b_1 b_2\right]$, $ \left[ a_1 a_2\right]$, $ \left[ a_1 a_2\right]$, $ \left[ a_1 a_2\right]$ and $\left[ \sigma \right]$ in $\operatorname{Aut}(V^{E_8 \oplus E_8})$. The pairs $\left( h_1, h_7 \right)$ and $\left( h_3, h_5\right)$ gives rise to the same set of lifts in the fermionic theory by the condition \eqref{e:equivalence_lifts}. Apart from these, there are four more conjugacy classes with mixed anomaly that lift to order four symmetries in the corresponding fermionic theory, with representatives:
\begin{equation}
    \begin{split}
        & h_9 = \left( 0, 0, 0, 0, 0, 0, 0, 0, 0, 0, 0, 0, 0, 0, 1, 1 \right) \\
        & h_{10} = \left( 0, 0, 0, 0, 0, 0, 0, 1, 0, 0, 0, 0, 0, 0, 1, 0 \right) \\
        & h_{11} = \left( 0, 0, 0, 0, 0, 0, 1, 1, 0, 0, 0, 0, 1, 0, 1, 0 \right) \\
        & h_{12}= \left( 0, 0, 0, 0, 0, 0, 1, 1, 1, 0, 0, 0, 0, 0, 1, 1\right) \\
    \end{split}
\end{equation}
corresponding to elements in the classes $\left[ a_1\right]$, $\left[ b_1 b_2 \right]$, $\left[ a_1 a_2 \right]$ and $\left[ a_1 a_2 \right]$ of $\operatorname{Aut}(V^{E_8 \oplus E_8})$. All the other classes are anomalous. \\
Let us consider now the classes $\left[ b_1 b_2 \right]$ with representative:
\begin{equation}
    f_{b_1b_2} = \left( 1, 1, 0, 1, 0, 1, 1, 1, 1, 1, 0, 1, 0, 1, 1, 1  \right)
\end{equation}
in the basis \eqref{e:basis_E8E8}. Among the $21$ classes or order two in $C_{\operatorname{Aut}(V^{E_8 \oplus E_8})}(f_{b_1b_2})$, seven are completely free of anomalies and lift to order two symmetries in $\overline{(E_7)_1^2} \times 4 \psi$. The representatives of these seven classes are
\begin{equation}
    \begin{split}
        & h_1= \left( 0, 0, 0, 0, 0, 0, 0, 0, 0, 0, 0, 0, 1, 0, 0, 1 \right) \\
        & h_2 = \left( 0, 0, 0, 0, 0, 0, 0, 1, 0, 0, 0, 0, 0, 0, 0, 1\right) \\
        & h_3 = \left( 0, 0, 0, 0, 0, 0, 0, 1, 1, 1, 0, 1, 0, 1, 1, 1\right) \\
        & h_4 = \left( 0, 0, 0, 0, 0, 0, 1, 0, 0, 0, 0, 0, 0, 0, 1, 0\right) \\
        & h_5 = \left( 0, 0, 0, 0, 0, 0, 1, 1, 0, 0, 0, 0, 0, 0, 1, 1 \right) \\
        & h_6 = \left( 0, 0, 0, 0, 1, 0, 0, 1, 0, 0, 0, 0, 1, 0, 0, 1  \right)\\
        & h_7 = \left[ \left( 0, 0, 0, 0, 0, 0, 0, 0, 0, 0, 0, 0, 0, 0, 0, 0 \right), 1 \right] \, , 
    \end{split}
\end{equation}
corresponding to elements in the classes $\left[ a_1\right]$, $\left[ b_1 b_2 \right]$, $\left[ b_1 b_2 \right]$, $\left[ b_1 b_2 \right]$, $\left[ a_1 a_2 \right]$, $\left[ a_1 a_2 \right]$ and $\left[ \sigma \right]$  of $\operatorname{Aut}(V^{E_8 \oplus E_8})$. Among these classes, the pairs $\left( h_1 , h_3 \right)$ and $\left( h_2, h_6 \right)$ give rise to the same set of lifts in the fermionic theory. Moreover, there are four additional classes that lift to order four symmetries. The representative vectors are:
\begin{equation}
    \begin{split}
        & h_8 = \left(0, 0, 0, 0, 0, 0, 0, 0, 0, 0, 0, 0, 0, 0, 1, 1 \right) \\
        & h_9= \left( 0, 0, 0, 0, 0, 0, 0, 1, 0, 0, 0, 0, 0, 0, 1, 0 \right) \\
        & h_{10} = \left( 0, 0, 0, 0, 0, 0, 1, 0, 1, 1, 0, 1, 0, 1, 1, 1 \right) \\
        & h_{11} = \left( 0, 0, 0, 0, 0, 0, 1, 1, 0, 0, 0, 0, 1, 0, 0, 1 \right) \\
    \end{split}
\end{equation}
corresponding to elements in the classes $\left[ a_1\right]$, $\left[ b_1 b_2 \right]$, $\left[ b_1 b_2 \right]$ and $\left[ a_1 a_2 \right]$ of $\operatorname{Aut}(V^{E_8 \oplus E_8})$, respectively. \\
Finally, for the class $\left[ \sigma \right]$, there are only two independent conjugacy classes that lift to order-two symmetries in the fermionic theory $\overline{(E_8)_2} \times \psi$. The representative vectors for these two classes are
\begin{equation}
    \begin{split}
        & h_1 = \left( -1,0,0,0,0,0,-1,1, -1,0,0,0,0,0,-1,1 \right) \\
        & h_2 = \left( 1,-1,-2,-3,-4,-5,-3,-3, 1,-1,-2,-3,-4,-5,-3,-3 \right) \\
    \end{split}
    \label{e:h1_E8_2}
\end{equation}
corresponding to elements in the classes $\left[ a_1a_2\right]$ and $\left[ b_1b_2\right]$  of $\operatorname{Aut}(V^{E_8 \oplus E_8})$, respectively.

\subsection{Examples}
In this section, we present three illustrative examples of the lifting procedure and the subsequent orbifold construction. In particular, the first example illustrates how the orbifold procedure leads to an enhancement of the rank of the current algebra through states originating from the twisted sector, while the third example shows how a mixed anomaly in the parent bosonic theory gives rise to an order-four symmetry in the corresponding fermionic theory.

\subsubsection{Lift of $h_1$ to $\overline{(E_8)_2} \times \psi$}
The fermionic theory $\overline{(E_8)_2} \times \psi$ is obtained by fermionization of $V^{E_8 \oplus E_8}$ by the $\mathbb{Z}_2$ symmetry $\mathbb{Z}_2^{\sigma}= \langle \sigma \rangle$, where $\sigma$ is the permutation automorphism exchanging the two $E_8$ factors of the parent bosonic theory:
\begin{equation}
    \sigma \, \, : \, \, \, e_8 \, \, \, \leftrightarrow \, \, \, e_8' \, .
\end{equation}
 This symmetry cannot be realized as a lattice shift. Instead, it acts by exchanging the $248$ currents generating each of the two $e_{8,1}$ factors:
\begin{equation}
    \sigma ( J^a ) = J'^a \quad \, \, \, , \, \, \, \quad \sigma ( J'^a ) = J^a \quad \quad  \, \, a=1,...,248 \, .
\end{equation}
Therefore, the $\sigma$-invariant currents are the $248$ currents generating the diagonal $e_8$ subalgebra, obtained as symmetric combinations of the currents of the two factors:
\begin{equation}
    J^a_+ = J^a +J'^a \quad \vert \quad \quad \sigma (J^a_+)= J^a_+ \, .
\end{equation}
The anti-symmetric combinations are odd under the action of $\sigma$:
\begin{equation}
    J^a_- = J^a -J'^a \quad \vert \quad \quad \sigma (J^a_-)= -J^a_- \, .
\end{equation}
Using the standard OPEs of the $e_{8,1} \oplus e'_{8,1}$ 
currents, we obtain $J^a_+(z) J^b_+(w) \sim \frac{2 \delta^{ab}}{(z-w)^2}$, from which we read off the level $k=2$ of the diagonal 
affine $e_8$ algebra. The corresponding contribution to the central charge is $c_{e_{8,2}} =\frac{31}{2}$. The remaining contribution to the total central charge $c_L=16$ is accounted for by the coset
\begin{equation}
    \frac{(E_8)_1 \times (E_8)_1}{(E_8)_2} \, ,
\end{equation}
whose chiral algebra is that of the Ising model, $\mathrm{Vir}_{c=1/2}$.
The affine algebra $e_{8,2}$ admits three irreducible modules, labelled by the corresponding finite-dimensional $e_8$ representations,
\begin{equation}
    \mathbf{1} \, , \quad \mathbf{248} \, , \quad \mathbf{3875} \, ,
\end{equation}
with conformal weights $0$, $\frac{15}{16}$ and $\frac{3}{2}$, respectively. The three irreducible modules of the Ising chiral algebra are instead labelled by their conformal weights,
\begin{equation}
    0 \, , \quad \frac{1}{2} \, , \quad \frac{1}{16} \, .
\end{equation}
In terms of these modules, the spectrum of the fermionic theory obtained by fermionizing $V^{E_8 \oplus E_8}$ with respect to $\mathbb{Z}_2^{\sigma}$ is summarized in Table \ref{t:spectrum_F_sigma}.

\begin{table}[h!]
    \centering
    \renewcommand{\arraystretch}{1.6}
    \setlength{\tabcolsep}{12pt}
    \begin{tabular}{|c|c|c|}
        \hline
        \multicolumn{3}{|c|}{
            \textbf{Theory $\overline{\left(E_8\right)_2} \times \psi$}
        } \\
        \hline
        $(-1)^F$ & NS & R \\
        \hline
        $+1$ 
        & $(0,0) \oplus \left(3875,\frac{1}{2}\right)$ 
        & $\left(248,\frac{1}{16}\right)$ \\
        \hline
        $-1$ 
        & $\left(0,\frac{1}{2}\right) \oplus (3875,0)$ 
        & $\left(248,\frac{1}{16}\right)$ \\
        \hline
    \end{tabular}
    \caption{Spectrum of the fermionic theory 
    $\overline{\left(E_8\right)_2} \times \psi$, 
    decomposed into irreducible modules of the preserved 
    chiral subalgebra $(e_8)_2 \oplus \mathrm{Vir}_{c=1/2}$.}
    \label{t:spectrum_F_sigma}
\end{table}

Let us now consider the lift to this fermionic theory of the bosonic $\mathbb{Z}_2$ symmetry generated by the element $h_1$ in \eqref{e:h1_E8_2}, denoted by $\mathbb{Z}_2^{h_1}$. The subalgebra of $e_{8,2} \oplus \mathrm{Vir}_{c=1/2}$ preserved by this symmetry is isomorphic to
\begin{equation}
    so(16)_2 \oplus \mathrm{Vir}_{c=1/2} \, .
\end{equation}
Let us consider the embedding $so(16)_2 \subset e_{8,2}$. A comparison of the corresponding central charges,
\begin{equation}
    c_{e_{8,2}} = \frac{31}{2} 
    \quad \, , \quad \,
    c_{so(16)_2} = 15 \, ,
\end{equation}
shows that this embedding is not conformal, in particular the two corresponding Sugawara stress-energy tensors do not coincide. The extra degrees of freedom are encoded in the extra algebra coming from the GKO coset construction
\begin{equation}
    \frac{e_{8,2}}{so(16)_2} \, = \, \mathrm{Vir}'_{c=1/2} \, . 
\end{equation}
Then, the relevant algebra for our calculation is
\begin{equation}
    so(16)_2 \oplus \mathrm{Vir}'_{c=1/2} \oplus  \mathrm{Vir}_{c=1/2} \, ,
    \label{e:a1a2_preserved_algebra_E8_2}
\end{equation}
whose stress-energy tensor coincides with the full stress-energy tensor of the fermionic theory. \\
The affine algebra $so(16)_2$ admits $15$ irreducible modules, listed in Appendix \ref{s:affine_subalgebras}. Using the notation introduced there, we decompose the spectrum of $\overline{(E_8)_2} \times \psi$ into irreducible modules of the preserved subalgebra \eqref{e:a1a2_preserved_algebra_E8_2} and determine the action of the lifted symmetry $\widehat{h}_1$ on each of them. To do this, we use the shift vector $x_{h_1}$ associated with $h_1$ in \eqref{e:h1_E8_2}, which, in terms of the preserved algebra, is of type $(\Lambda_1,0,0)$. The eigenvalues of $\widehat{h}_1$ are determined by the phase $e^{2\pi i x_{h_1} \cdot k}$, where $k$ labels the momenta of the corresponding vertex operator. The results are summarized in Table 
\ref{t:spectrum_F_sigma_a1a2}.

\begin{table}[h!]
    \centering
    \small
    \renewcommand{\arraystretch}{1.4}
    \setlength{\tabcolsep}{9pt}
    \setlength{\jot}{4pt}
    \setlength{\cellspacetoplimit}{5pt}
    \setlength{\cellspacebottomlimit}{5pt}
    \begin{tabular}{|Sc|Sc|Sc|}
    \hline
    \multicolumn{3}{|c|}{
        \textbf{Theory $\overline{\left(E_8\right)_2} \times \psi$}
    }\\
    \hline
    $(-1)^F$ & NS & R \\
    \hline
    $+1$ &
    $\begin{aligned}
        &(0,0,0)_+ 
        \oplus (2\Lambda_8,0,0)_+ \\
        \oplus\, &\left(\Lambda_4,\tfrac{1}{2},0\right)_+
        \oplus \left(\Lambda_8,\tfrac{1}{16},0\right)_- \\
        \oplus\, &\left(\Lambda_4,0,\tfrac{1}{2}\right)_+
        \oplus \left(2\Lambda_1,\tfrac{1}{2},\tfrac{1}{2}\right)_+ \\
        \oplus\, &\left(2\Lambda_7,\tfrac{1}{2},\tfrac{1}{2}\right)_+
        \oplus \left(\Lambda_1+\Lambda_7,\tfrac{1}{16},\tfrac{1}{2}\right)_-
    \end{aligned}$
    &
    $\begin{aligned}
        &\left(\Lambda_2,\tfrac{1}{16},\tfrac{1}{16}\right)_+ \\
        \oplus\, &\left(\Lambda_6,\tfrac{1}{16},\tfrac{1}{16}\right)_+ \\
        \oplus\, &\left(\Lambda_8,0,\tfrac{1}{16}\right)_- \\
        \oplus\, &\left(\Lambda_1+\Lambda_7,\tfrac{1}{2},\tfrac{1}{16}\right)_-
    \end{aligned}$
    \\
    \hline
    $-1$ &
    $\begin{aligned}
        &\left(0,0,\tfrac{1}{2}\right)_+
        \oplus \left(2\Lambda_8,0,\tfrac{1}{2}\right)_+ \\
        \oplus\, &\left(\Lambda_4,\tfrac{1}{2},\tfrac{1}{2}\right)_+
        \oplus \left(\Lambda_8,\tfrac{1}{16},\tfrac{1}{2}\right)_- \\
        \oplus\, &(\Lambda_4,0,0)_+
        \oplus \left(2\Lambda_1,\tfrac{1}{2},0\right)_+ \\
        \oplus\, &\left(2\Lambda_7,\tfrac{1}{2},0\right)_+
        \oplus \left(\Lambda_1+\Lambda_7,\tfrac{1}{16},0\right)_-
    \end{aligned}$
    &
    $\begin{aligned}
        &\left(\Lambda_2,\tfrac{1}{16},\tfrac{1}{16}\right)_+ \\
        \oplus\, &\left(\Lambda_6,\tfrac{1}{16},\tfrac{1}{16}\right)_+ \\
        \oplus\, &\left(\Lambda_8,0,\tfrac{1}{16}\right)_- \\
        \oplus\, &\left(\Lambda_1+\Lambda_7,\tfrac{1}{2},\tfrac{1}{16}\right)_-
    \end{aligned}$
    \\
    \hline
    \end{tabular}
    \caption{Spectrum of the fermionic theory
    $\overline{\left(E_8\right)_2} \times \psi$,
    decomposed into irreducible modules of the preserved 
    conformal subalgebra
    $so(16)_2 \oplus \mathrm{Vir}'_{c=1/2}
    \oplus \mathrm{Vir}_{c=1/2}$.
    The subscripts $\pm$ denote the eigenvalues of 
    $\widehat{h}_1$ on the corresponding modules.}
    \label{t:spectrum_F_sigma_a1a2}
\end{table}

\noindent
Notice that the invariant module $(0,0,0)$ contains $120$ of the $248$ currents generating $e_{8,2}$, namely the $112$ root currents and the $8$ Cartan currents of $so(16)_2$. The remaining $128$ currents belong to the module $\left(\Lambda_8,\frac{1}{16},0\right)$\footnote{The highest-weight states of this module have the correct conformal weight $h=\frac{15}{16}+\frac{1}{16}=1$.} and they are odd under $\widehat{h}_1$, then they will be projected out by the orbifold projection.\\
Let us now turn to the construction of the twisted sector. Since the affine algebra $so(16)_2$ is at level $k=2$, the shift entering the construction of the twisted sector is obtained by multiplying the shift vector used to determine the eigenvalues in the untwisted sector by the level. The resulting shift is therefore of type $(2\Lambda_1,0,0)$. The spectrum of the twisted sector is summarized in Table 
\ref{t:spectrum_F_sigma_a1a2_twisted}.
\begin{table}[h!]
    \centering
    \small
    \renewcommand{\arraystretch}{1.4}
    \setlength{\tabcolsep}{9pt}
    \setlength{\jot}{4pt}
    \setlength{\cellspacetoplimit}{5pt}
    \setlength{\cellspacebottomlimit}{5pt}
    \begin{tabular}{|Sc|Sc|Sc|}
    \hline
    \multicolumn{3}{|c|}{
        \textbf{$\widehat{h}_1$-twisted sector}
    }\\
    \hline
    $(-1)^F$ & NS & R \\
    \hline
    $+1$ &
    $\begin{aligned}
        &(2\Lambda_1,0,0)_{\rho(+)}
        \oplus (2\Lambda_7,0,0)_{\rho(+)} \\
        \oplus\, &\left(\Lambda_4,\tfrac{1}{2},0\right)_{\rho(+)}
        \oplus \left(\Lambda_1+\Lambda_7,\tfrac{1}{16},0\right)_{\rho(-)} \\
        \oplus\, &\left(\Lambda_4,0,\tfrac{1}{2}\right)_{\rho(+)}
        \oplus \left(0,\tfrac{1}{2},\tfrac{1}{2}\right)_{\rho(+)} \\
        \oplus\, &\left(2\Lambda_8,\tfrac{1}{2},\tfrac{1}{2}\right)_{\rho(+)}
        \oplus \left(\Lambda_8,\tfrac{1}{16},\tfrac{1}{2}\right)_{\rho(-)}
    \end{aligned}$
    &
    $\begin{aligned}
        &\left(\Lambda_2,\tfrac{1}{16},\tfrac{1}{16}\right)_{\rho(+)} \\
        \oplus\, &\left(\Lambda_6,\tfrac{1}{16},\tfrac{1}{16}\right)_{\rho(+)} \\
        \oplus\, &\left(\Lambda_1+\Lambda_7,0,\tfrac{1}{16}\right)_{\rho(-)} \\
        \oplus\, &\left(\Lambda_8,\tfrac{1}{2},\tfrac{1}{16}\right)_{\rho(-)}
    \end{aligned}$
    \\
    \hline
    $-1$ &
    $\begin{aligned}
        &\left(2\Lambda_1,0,\tfrac{1}{2}\right)_{\rho(+)}
        \oplus \left(2\Lambda_7,0,\tfrac{1}{2}\right)_{\rho(+)} \\
        \oplus\, &\left(\Lambda_4,\tfrac{1}{2},\tfrac{1}{2}\right)_{\rho(+)}
        \oplus \left(\Lambda_1+\Lambda_7,\tfrac{1}{16},\tfrac{1}{2}\right)_{\rho(-)} \\
        \oplus\, &(\Lambda_4,0,0)_{\rho(+)}
        \oplus \left(0,\tfrac{1}{2},0\right)_{\rho(+)} \\
        \oplus\, &\left(2\Lambda_8,\tfrac{1}{2},0\right)_{\rho(+)}
        \oplus \left(\Lambda_8,\tfrac{1}{16},0\right)_{\rho(-)}
    \end{aligned}$
    &
    $\begin{aligned}
        &\left(\Lambda_2,\tfrac{1}{16},\tfrac{1}{16}\right)_{\rho(+)} \\
        \oplus\, &\left(\Lambda_6,\tfrac{1}{16},\tfrac{1}{16}\right)_{\rho(+)} \\
        \oplus\, &\left(\Lambda_1+\Lambda_7,0,\tfrac{1}{16}\right)_{\rho(-)} \\
        \oplus\, &\left(\Lambda_8,\tfrac{1}{2},\tfrac{1}{16}\right)_{\rho(-)}
    \end{aligned}$
    \\
    \hline
    \end{tabular}
    \caption{Spectrum of the $\widehat{h}_1$-twisted sector,
    decomposed into irreducible modules of the preserved
    subalgebra
    $so(16)_2 \oplus \mathrm{Vir}'_{c=1/2}
    \oplus \mathrm{Vir}_{c=1/2}$.
    The subscripts $\rho(\pm)$ denote the eigenvalues of
    $\widehat{h}_1$ on the corresponding modules,
    where $\rho=\pm1$ is an overall sign.}
    \label{t:spectrum_F_sigma_a1a2_twisted}
\end{table}

Notice that the action of $\hat{h}_1$ on the twisted sectors is defined up to an overall sign $\rho=\pm 1$, which can be fixed by requiring modular covariance of the partition function of the twisted sector and locality of the OPEs of the corresponding operators. In the present case, the consistent phase is $\rho=+1$. In agreement with this choice, $136$ currents survive the orbifold projection in the twisted sector: the $135$ currents in $\left(2\Lambda_1,0,0\right)$ and the single current in $\left(0,\frac{1}{2},\frac{1}{2}\right)$. Computing their commutation relations with the $120$ currents coming from the untwisted sector, we find that $7$ of the $135$ currents in $\left(2\Lambda_1,0,0\right)$ commute with the $8$ Cartan currents of $so(16)$, enhancing the rank of the algebra from $8$ to $15$. The remaining commutation relations give rise to an enhanced $su(16)_1$ algebra. The single current coming from the preserved twisted module $\left(0,\frac{1}{2},\frac{1}{2}\right)$ generates an additional $u(1)_1$ algebra. \\
The resulting orbifold theory exactly reproduces the spectrum of the internal sector of the $SU(16)$ non-supersymmetric heterotic string theory:
\begin{equation}
    \left( \overline{\left(E_8\right)_2} \times \psi \right)/\mathbb{Z}_2^{\widehat{h}_1}\, \simeq \, \overline{(A_{15})}_1 \times 2 \psi \, .
\end{equation}
The remaining lifts $-\hat{h}_1=Q\hat{h}_1$, $\hat{h}'_1=(-1)^F\hat{h}_1$ and $-\hat{h}'_1=Q\hat{h}'_1$ can be analysed in a similar way. However, in contrast to the lift $\hat{h}_1$, their action cannot be entirely described in terms of a shift vector associated with the Cartan subalgebra. Indeed, the action of $Q$ and $(-1)^F$ distinguishes states belonging to identical affine modules but having different fermion parity assignments. The corresponding twisted sectors can instead be constructed by using the modular transformations of the twisted and twining partition functions, taking into account their dependence on the spin structure. The results of the corresponding orbifold constructions are summarized in Table \ref{t:MAIN_TABLE_2}.

\subsubsection{Lifts of $h_2$ to $(E_8)_1 \times 16\psi$}
Let us consider the fermionic theory $(E_8)_1 \times 16\psi$, obtained by fermionizing $V^{E_8 \oplus E_8}$ with respect to the symmetry generated by $a_1$, which acts only on the first $E_8$ factor. Its spectrum, decomposed with respect to $so(16)_1 \oplus e'_{8,1}$, is summarized in Table \ref{t:spectrum_E8x16psi}. We proceed by studying the lifts of the symmetry generated by $h_2$, denoted by $\mathbb{Z}_2^{h_2}$.
\begin{table}[h!]
    \centering
    \begin{tabular}{|c|c|c|}
\hline
\multicolumn{3}{|c|}{\textbf{Theory $(E_8)_1 \times 16\psi$}}\\
\hline
$(-1)^F$ & NS & R \\ \hline
+1 & $(0;0)$ & $(c;0)$ \\ \hline
-1 & $(v;0)$ & $(s;0)$ \\ \hline
\end{tabular}
    \caption{Spectrum of the fermionic theory $(E_8)_1 \times 16\psi$ in terms of representations of $so(16)_1 \oplus e'_{8,1}$. The second entry $0$ denotes the vacuum module of $e'_{8,1}$.}
    \label{t:spectrum_E8x16psi}
\end{table}

In order to lift $h_2$ to the fermionic theory, we first need to distinguish between the two possibilities $\hat{h}_2^2 = 1$ and $\hat{h}_2^2 = Q$, i.e.\ to check whether there is a mixed anomaly between the bosonic symmetries $a_1$ and $h_2$. This can be tested by examining the spins in the $a_1h_2$-twisted sector. Its partition function, written in terms of the characters of $su(2)_1$ and $e_{7,1}$ collected in Appendix \ref{a:E8E8_appendix}, reads:
\begin{equation}
    \begin{split}
       \left[Z^{E_8 \oplus E_8} \right]_{a_1h_2} & = \left( \chi^{su(2)}_2\, \chi^{e_7}_0 + \chi^{su(2)}_0\, \chi^{e_7}_{56}\right)^2 \\
       & = q^{-2/3}\left[ 4 q^{1/2}+224\, q+4208\, q^{3/2}+34560\, q^2+O\left(q^{5/2}\right)\right] .
    \end{split}
    \label{e:anomaly_a1h2}
\end{equation}
As can be seen, all spins lie in $\mathbb{Z}/2$; therefore, there is no mixed anomaly between $a_1$ and $h_2$, and the lifts satisfy $\hat{h}_2^2=1$. We thus obtain four lifts of $h_2$, all of order two:
\begin{equation}
    \pm \hat{h}_2 = \left\lbrace \hat{h}_2 \, , \, Q \hat{h}_2 \right\rbrace \, , \qquad \pm \hat{h}'_2 = \left\lbrace (-1)^F \hat{h}_2 \, , \, Q(-1)^F \hat{h}_2 \right\rbrace \, .
\end{equation}

The next step consists in identifying the subalgebra of $so(16)_1 \oplus e'_{8,1}$ preserved by $h_2$, which turns out to be isomorphic to
\begin{equation}
    so(12)_1 \oplus su(2)_1 \oplus su(2)_1 \oplus e'_{7,1} \oplus su(2)'_1 \, .
    \label{e:E8x16psi_h2_subalgebra}
\end{equation}
We label its modules by $(R,i,j;R',i')$, where $R \in \lbrace 0,v,s,c \rbrace$ is a module of $so(12)_1$, $R' \in \lbrace 0, 56 \rbrace$ is a module of $e'_{7,1}$, and $i,j,i' \in \lbrace 0,2 \rbrace$ denote the singlet and the doublet of the three $su(2)_1$ factors. The modules of $so(16)_1$ and the vacuum module of $e'_{8,1}$ decompose as
\begin{equation}
    \begin{split}
        &(0) \, \mapsto \, (0,0,0) \oplus (v,2,2) \, , \qquad (v) \, \mapsto \, (v,0,0) \oplus (0,2,2) \, , \\
        &(s) \, \mapsto \, (s,2,0) \oplus (c,0,2) \, , \qquad (c) \, \mapsto \, (c,2,0) \oplus (s,0,2) \, , \\
        &(0)_{e'_8} \, \mapsto \, (0,0) \oplus (56,2) \, .
    \end{split}
\end{equation}
We then have to construct an operator $\hat{h}_2$ that acts on the modules $(0)$ and $(s)$ of $so(16)_1$ and on $(0)_{e'_8}$ as in the bosonic theory, namely trivially on $(0,0,0)$, $(s,2,0)$ and $(0,0)$, and with a sign on $(v,2,2)$, $(c,0,2)$ and $(56,2)$, whereas on the modules $(v)$ and $(c)$, which belong to the $a_1$-twisted sector, there are two possible choices:
\begin{equation}
    \hat{h}_2 \quad : \quad \begin{cases}
        & (v,0,0) \, , \, (c,2,0) \, \, \mapsto \, \, + \epsilon \\
        & (0,2,2) \, , \, (s,0,2) \, \, \mapsto \, \, - \epsilon \\
    \end{cases} \qquad \, \, \epsilon = \pm 1 \, .
    \label{e:pm_hat_h2}
\end{equation}
Let us choose $\epsilon= +1$. The choice $\epsilon=-1$ corresponds to taking the representative $-\hat{h}_2=Q \hat{h}_2$.
The action of $\mathbb{Z}_2^{\hat{h}_2}$ on the different representations of the fermionic theory is summarized in Table \ref{t:E8x16psi_h2_action}.

\begin{table}[h!]
    \centering
    \begin{tabular}{|c|c|c|}
\hline
\multicolumn{3}{|c|}{\textbf{Theory $(E_8)_1 \times 16\psi$}}\\
\hline
$(-1)^F$ & NS & R \\ \hline
+1 & $(0,0,0;0,0)_{+} \oplus (v,2,2;0,0)_{-}$ & $(c,2,0;0,0)_{+} \oplus (s,0,2;0,0)_{-}$ \\
   & $\oplus\, (0,0,0;56,2)_{-} \oplus (v,2,2;56,2)_{+}$ & $\oplus\, (c,2,0;56,2)_{-} \oplus (s,0,2;56,2)_{+}$ \\ \hline
-1 & $(v,0,0;0,0)_{+} \oplus (0,2,2;0,0)_{-}$ & $(s,2,0;0,0)_{+} \oplus (c,0,2;0,0)_{-}$ \\
   & $\oplus\, (v,0,0;56,2)_{-} \oplus (0,2,2;56,2)_{+}$ & $\oplus\, (s,2,0;56,2)_{-} \oplus (c,0,2;56,2)_{+}$ \\ \hline
\end{tabular}
    \caption{Spectrum of the fermionic theory $(E_8)_1 \times 16\psi$ decomposed with respect to the preserved subalgebra \eqref{e:E8x16psi_h2_subalgebra}. The action of $\mathbb{Z}_2^{\hat{h}_2}$ is indicated with the subscript $\pm$ for each representation.}
    \label{t:E8x16psi_h2_action}
\end{table}

Let us now construct the $\hat{h}_2$-twisted sector and determine the action of $\mathbb{Z}_2^{\hat{h}_2}$ on it, up to an overall $\mathbb{Z}_2$ phase $\rho$. In the lattice construction, the corresponding shift vector is of type $(0,0,2;0,2)$. The resulting spectrum is summarized in Table \ref{t:E8x16psi_h2_twisted}.

\begin{table}[h!]
    \centering
    \setlength{\tabcolsep}{4pt}
    \begin{tabular}{|c|c|c|}
\hline
\multicolumn{3}{|c|}{\textbf{$\hat{h}_2$-twisted sector}}\\
\hline
$(-1)^F$ & NS & R \\ \hline
+1 & $(0,0,2;0,2)_{\rho(+)} \oplus (v,2,0;0,2)_{\rho(-)}$ & $(c,2,2;0,2)_{\rho(+)} \oplus (s,0,0;0,2)_{\rho(-)}$ \\
   & $\oplus\, (0,0,2;56,0)_{\rho(-)} \oplus (v,2,0;56,0)_{\rho(+)}$ & $\oplus\, (c,2,2;56,0)_{\rho(-)} \oplus (s,0,0;56,0)_{\rho(+)}$ \\ \hline
-1 & $(v,0,2;0,2)_{\rho(+)} \oplus (0,2,0;0,2)_{\rho(-)}$ & $(s,2,2;0,2)_{\rho(+)} \oplus (c,0,0;0,2)_{\rho(-)}$ \\
   & $\oplus\, (v,0,2;56,0)_{\rho(-)} \oplus (0,2,0;56,0)_{\rho(+)}$ & $\oplus\, (s,2,2;56,0)_{\rho(-)} \oplus (c,0,0;56,0)_{\rho(+)}$ \\ \hline
\end{tabular}
    \caption{Decomposition of the $\hat{h}_2$-twisted sector with respect to the preserved subalgebra \eqref{e:E8x16psi_h2_subalgebra}. The action of $\mathbb{Z}_2^{\hat{h}_2}$ is indicated with the subscript $\pm$, up to a phase $\rho$, for each representation. The consistent phase here is $\rho=-1$.}
    \label{t:E8x16psi_h2_twisted}
\end{table}

In this case the consistent phase is $\rho=-1$.
Notice that, up to the exchange of the second unprimed $su(2)_1$ factor with $su(2)'_1$, we obtain again the spectrum of $(E_8)_1 \times 16\psi$ given in Table \ref{t:E8x16psi_h2_action}. In particular, $so(12)_1$ recombines with the first $su(2)_1$ and with $su(2)'_1$ to reconstruct $so(16)_1$, while $e'_{7,1}$ recombines with the second $su(2)_1$ to reconstruct $e_{8,1}$. Therefore, the orbifold is self-dual:
\begin{equation}
     \left( (E_8)_1 \times 16\psi \right)  /  \mathbb{Z}_2^{\hat{h}_2} \, \cong \, (E_8)_1 \times 16\psi \, .
\end{equation}

The three remaining lifts $-\hat{h}_2$, $\hat{h}'_2$ and $-\hat{h}'_2$ can be analyzed following the same procedure. The results, together with the type of the corresponding shift vectors, are summarized in Table \ref{t:E8x16psi_h2_lifts}.

\begin{table}[h!]
    \centering
    \renewcommand{\arraystretch}{1.2}
    \begin{tabular}{|c|c|c|c|}
\hline
$F$ & Lift & $x$ type & $F/\mathbb{Z}^{\hat{h}}_2$ \\ \hline
\multirow{4}{*}{$(E_8)_1 \times 16\psi$} & $\hat{h}_2$ & $(0,0,2;0,2)$ & $(E_8)_1 \times 16\psi$ \\
 & $-\hat{h}_2$ & $(s,2,2;0,2)$ & $\overline{(E_7)_1^2} \times 4\psi$ \\
 & $\hat{h}'_2$ & $(c,2,2;0,2)$ & $\overline{(E_7)_1^2} \times 4\psi$ \\
 & $-\hat{h}'_2$ & $(v,0,2;0,2)$ & $(E_8)_1 \times 16\psi$ \\ \hline
\end{tabular}
    \caption{Orbifolds of the fermionic theory $(E_8)_1 \times 16\psi$ by the four lifts of $h_2$. The shift vectors are labelled by modules of the preserved subalgebra \eqref{e:E8x16psi_h2_subalgebra}.}
    \label{t:E8x16psi_h2_lifts}
\end{table}

\subsubsection{Lifts of $h_5$ in $\overline{(A_{15})_1}\times 2\psi$}

The theory $\overline{(A_{15})_1}\times 2\psi$ is obtained by fermionizing $V^{D^+_{16}}$ with respect to the $\mathbb{Z}_2$ symmetry generated by $\langle 0,16 \rangle_0$. Its current algebra is isomorphic to $su(16)_1\oplus u(1)_{16}$. \\
To describe the spectrum of the theory, summarized in Table \ref{t:spectrum_A15x2psi}, we first decompose it in terms of the irreducible modules of $su(16)_1$ and of the even subalgebra of $2\psi$. We denote the irreducible modules of $su(16)_1$ by
\begin{equation}
\Lambda_j\equiv\bigwedge\nolimits^j\mathbf{16},
\qquad
\Lambda_0\equiv\mathbf{1},
\end{equation}
where $j\in\mathbb Z/16\mathbb Z$. Their corresponding conformal weights are
\begin{equation}
h_{j} = \frac{j(16-j)}{32} \pmod{\mathbb Z} \, .
\end{equation}
\begin{table}[h]
    \centering
    \renewcommand{\arraystretch}{1.5}
    \begin{tabular}{|c|c|c|}
        \hline
        \multicolumn{3}{|c|}{
            $\overline{(A_{15})_1}\times2\psi$
        } \\ \hline
        $(-1)^F$ & NS & R \\ \hline
        $+1$
        &
        $\begin{aligned}
            &(\Lambda_0;0)\oplus(\Lambda_8;0)\\
            &\oplus(\Lambda_4;v)\oplus(\Lambda_{12};v)
        \end{aligned}$
        &
        $\begin{aligned}
            &(\Lambda_2;c)\oplus(\Lambda_{10};c)\\
            &\oplus(\Lambda_6;s)\oplus(\Lambda_{14};s)
        \end{aligned}$
        \\ \hline
        $-1$
        &
        $\begin{aligned}
            &(\Lambda_0;v)\oplus(\Lambda_8;v)\\
            &\oplus(\Lambda_4;0)\oplus(\Lambda_{12};0)
        \end{aligned}$
        &
        $\begin{aligned}
            &(\Lambda_2;s)\oplus(\Lambda_{10};s)\\
            &\oplus(\Lambda_6;c)\oplus(\Lambda_{14};c)
        \end{aligned}$
        \\ \hline
    \end{tabular}
    \caption{Spectrum of the fermionic theory $\overline{(A_{15})_1} \times 2 \psi$ decomposed in terms of irreducible modules of $su(16)_1$ and the even subalgebra $2 \psi$. }
    \label{t:spectrum_A15x2psi}
\end{table}
The labels $(0),(v),(s),(c)$ denotes the four irreducible modules of $2 \psi$ with conformal weights $0,\frac{1}{2},\frac{1}{8},\frac{1}{8}$, respectively.\\
In this example we want to study the lift of the bosonic $\mathbb{Z}_2$ symmetry generated by $h_5$ into the fermionic theory. The element $h_5$ is part of the conjugacy class $[\langle 0 \rangle_1]$ in $Aut(V^{D_{16}^+})$ which acts on the parent bosonic theory as 
\begin{equation}\label{eq: 0 action on bosonic}
    h_5 \quad : \quad \begin{cases}  & + 1 \quad (0) \\ & -1 \quad (s) \end{cases}
\end{equation}
on the two $so(32)$ modules contributing to the spectrum. \\
In order to extend the action of the symmetry to the $\langle 0,16 \rangle_0$-twisted sector, we must decompose the entire spectrum in terms of irreducible modules of the common preserved subalgebra $su(16)_1\oplus u(1)_{16}$. In particular, the irreducible modules of the even subalgebra of $2\psi$ decompose as follows:
\begin{equation}
    \begin{aligned}
        &(0)=0_{U(1)} \oplus 8_{U(1)} \quad \quad 
        &(v)=4_{U(1)} \oplus 12_{U(1)}\\
        &(s)=2_{U(1)} \oplus 10_{U(1)}
        &(c)= 6_{U(1)} \oplus 14_{U(1)}
    \end{aligned}
\end{equation}
Then, writing the modules of $su(16)_1 \oplus u(1)_{16}$ as $(\Lambda_j)_k$ we obtain the decomposition summarized in Table \ref{tab:A15-u1-untwisted}.
The bosonic symmetry \eqref{eq: 0 action on bosonic} acts on the spectrum of vertex operators $\mathcal{V}_k$ by multiplication by a phase $e^{2\pi i x\cdot k}$, with shift vector
\begin{equation}
    x_{\langle 0 \rangle_1}=\underbrace{(1,0,....,0)}_{16}
\end{equation}
written in the basis \eqref{e:basis_D16plus} of $D_{16}^+$. Let us define the lift $\hat{h}_1$ to be associated with the same shift vector. As shown in Appendix \ref{app: change of basis}, upon changing to the basis adapted to $(A_{15})_1\oplus U(1)_{16}$, this vector corresponds to a weight belonging to the representation $(\Lambda_1)_1$. The action of this symmetry on all the modules contributing to the spectrum of $\overline{(A_{15})_1}\times2\psi$ is summarized in Table \ref{tab:A15-u1-untwisted}.
 
\begin{table}[H]
    \centering
    \renewcommand{\arraystretch}{1.5}
    \setlength{\tabcolsep}{6pt}
    \small
    \begin{tabular}{|c|c|c|}
        \hline
        \multicolumn{3}{|c|}{
            $\overline{(A_{15})_1}\times2\psi$
        } \\ \hline
        $(-1)^F$ & NS & R \\ \hline
        $+1$
        & $\begin{aligned}
            &\bigl((\Lambda_0)_0\bigr)_+
             \oplus\bigl((\Lambda_0)_8\bigr)_-\\
            &\oplus\bigl((\Lambda_8)_0\bigr)_-
             \oplus\bigl((\Lambda_8)_8\bigr)_+\\
            &\oplus\bigl((\Lambda_4)_4\bigr)_+
             \oplus\bigl((\Lambda_4)_{12}\bigr)_-\\
            &\oplus\bigl((\Lambda_{12})_4\bigr)_-
             \oplus\bigl((\Lambda_{12})_{12}\bigr)_+
          \end{aligned}$
        & $\begin{aligned}
            &\bigl((\Lambda_2)_6\bigr)_i
             \oplus\bigl((\Lambda_2)_{14}\bigr)_{-i}\\
            &\oplus\bigl((\Lambda_{10})_6\bigr)_i
             \oplus\bigl((\Lambda_{10})_{14}\bigr)_i\\
            &\oplus\bigl((\Lambda_6)_2\bigr)_i
             \oplus\bigl((\Lambda_6)_{10}\bigr)_i\\
            &\oplus\bigl((\Lambda_{14})_2\bigr)_{-i}
             \oplus\bigl((\Lambda_{14})_{10}\bigr)_i
          \end{aligned}$
        \\ \hline
        $-1$
        & $\begin{aligned}
            &\bigl((\Lambda_0)_4\bigr)_i
             \oplus\bigl((\Lambda_0)_{12}\bigr)_{-i}\\
            &\oplus\bigl((\Lambda_8)_4\bigr)_i
             \oplus\bigl((\Lambda_8)_{12}\bigr)_i\\
            &\oplus\bigl((\Lambda_4)_0\bigr)_i
             \oplus\bigl((\Lambda_4)_8\bigr)_i\\
            &\oplus\bigl((\Lambda_{12})_0\bigr)_{-i}
             \oplus\bigl((\Lambda_{12})_8\bigr)_i
          \end{aligned}$
        & $\begin{aligned}
            &\bigl((\Lambda_2)_2\bigr)_+
             \oplus\bigl((\Lambda_2)_{10}\bigr)_-\\
            &\oplus\bigl((\Lambda_{10})_2\bigr)_-
             \oplus\bigl((\Lambda_{10})_{10}\bigr)_+\\
            &\oplus\bigl((\Lambda_6)_6\bigr)_+
             \oplus\bigl((\Lambda_6)_{14}\bigr)_-\\
            &\oplus\bigl((\Lambda_{14})_6\bigr)_-
             \oplus\bigl((\Lambda_{14})_{14}\bigr)_+
          \end{aligned}$
        \\ \hline
    \end{tabular}
    \caption{Spectrum of
    $\overline{(A_{15})_1}\times2\psi$
    decomposed into irreducible modules of $su(16)_1\oplus u(1)_{16}$.
    The outer subscripts indicate the $\mathbb{Z}_4$
    eigenvalues under the symmetry $\hat h_5$.}
    \label{tab:A15-u1-untwisted}
\end{table}

From Table \ref{tab:A15-u1-untwisted} we can read that the $\hat{h}_5$ eigenvalues are in $\mathbb{Z}_4$. Indeed, in the bosonic theory $V^{D^+_{16}}$ there exists a mixed anomaly between $h_5$ and the $\mathbb{Z}_2$ symmetry $f=\langle 0,16\rangle_0$ used for the fermionization. This mixed anomaly can be detected by studying the partition function of the parent bosonic theory on the $ fh_5$-twisted sector. Using the characters summarized in Appendix \ref{APP: characters from D_{16}^+}, the partition function takes the form
\begin{equation}
\begin{aligned}
\left[Z^{D_{16}^{+}}\right]_{\langle0,16\rangle_0 h_5}
&=
\sum_{m=0}^{7}\sum_{n=0}^{1}
\chi^{su(16)_1}_{\Lambda_{2m+1}}\,
\chi^{u(1)_{16}}_{2m+5+8n}
\\
&=
q^{-2/3}\left[
32q^{3/4}
+1152q^{5/4}
+O\!\left(q^{7/4}\right)
\right].
\end{aligned}
\end{equation}
In particular, the conformal weights of all states contributing to this spectrum take values in $\frac14+\frac12\mathbb Z$, rather than in $\frac12\mathbb Z$.
Since $\langle0,16\rangle_0$ and $h_5$ are individually non-anomalous, this signals the presence of a mixed 't Hooft anomaly between the two symmetries. Consequently, the fermionic lift satisfies $\hat h_5^{\,2}=Q$ and therefore defines an order-four symmetry.\\
Let us now construct the orbifold theory
$\left(\overline{(A_{15})_1}\times 2\psi\right)/\mathbb{Z}_4^{\hat{h}_5}$. To this end, we first construct the $\hat{h}_5$-, $\hat{h}_5^2$- and $\hat{h}_5^3$-twisted sectors by shifting the momenta of the modules contributing to the untwisted spectrum by the vectors
\begin{equation}
    \begin{aligned}
        x_{\hat{h}_5}
        &=\underbrace{(1,0,\ldots,0)}_{16}
        \in (\Lambda_1)_1 \, ,\\
        x_{\hat{h}_5^2}
        &=2x_{\hat{h}_5}\in(\Lambda_2)_2 \, ,\\
        x_{\hat{h}_5^3}
        &=3x_{\hat{h}_5}\in(\Lambda_3)_3 \, ,
    \end{aligned}
\end{equation}
where the corresponding representations are labelled with respect to the preserved subalgebra $su(16)_1\oplus u(1)_{16}$. The results are summarized in Table \ref{tab:h5-twisted-sectors}.

\begin{table}[H]
    \centering
    \renewcommand{\arraystretch}{1.8}
    \setlength{\tabcolsep}{6pt}
    \small

    \begin{tabular}{|c|c|c|}
        \hline
        \multicolumn{3}{|c|}{
            \textbf{$\widehat{h}_5$-twisted sector}
        } \\ \hline
        $(-1)^F$ & NS & R \\ \hline
        $+1$
        & $\displaystyle
            \bigoplus_{m=0}^{3}\bigoplus_{n=0}^{1}
            \bigl((\Lambda_{1+4m})_{1+4m+8n}\bigr)_{\rho_1(-1)^n}$
        & $\displaystyle
            \bigoplus_{m=0}^{3}\bigoplus_{n=0}^{1}
            \bigl((\Lambda_{3+4m})_{7+4m+8n}\bigr)_{\rho_1 i(-1)^n}$
        \\ \hline
        $-1$
        & $\displaystyle
            \bigoplus_{m=0}^{3}\bigoplus_{n=0}^{1}
            \bigl((\Lambda_{1+4m})_{5+4m+8n}\bigr)_{\rho_1 i(-1)^n}$
        & $\displaystyle
            \bigoplus_{m=0}^{3}\bigoplus_{n=0}^{1}
            \bigl((\Lambda_{3+4m})_{3+4m+8n}\bigr)_{\rho_1(-1)^n}$
        \\ \hline
    \end{tabular}

    \par\vspace{10pt}

    \begin{tabular}{|c|c|c|}
        \hline
        \multicolumn{3}{|c|}{
            \textbf{$\widehat{h}_5^{\,2}$-twisted sector}
        } \\ \hline
        $(-1)^F$ & NS & R \\ \hline
        $+1$
        & $\displaystyle
            \bigoplus_{m=0}^{3}\bigoplus_{n=0}^{1}
            \bigl((\Lambda_{2+4m})_{2+4m+8n}\bigr)_{\rho_2(-1)^n}$
        & $\displaystyle
            \bigoplus_{m=0}^{3}\bigoplus_{n=0}^{1}
            \bigl((\Lambda_{4+4m})_{8+4m+8n}\bigr)_{\rho_2 i(-1)^n}$
        \\ \hline
        $-1$
        & $\displaystyle
            \bigoplus_{m=0}^{3}\bigoplus_{n=0}^{1}
            \bigl((\Lambda_{2+4m})_{6+4m+8n}\bigr)_{\rho_2 i(-1)^n}$
        & $\displaystyle
            \bigoplus_{m=0}^{3}\bigoplus_{n=0}^{1}
            \bigl((\Lambda_{4+4m})_{4+4m+8n}\bigr)_{\rho_2(-1)^n}$
        \\ \hline
    \end{tabular}

    \par\vspace{10pt}

    \begin{tabular}{|c|c|c|}
        \hline
        \multicolumn{3}{|c|}{
            \textbf{$\widehat{h}_5^{\,3}$-twisted sector}
        } \\ \hline
        $(-1)^F$ & NS & R \\ \hline
        $+1$
        & $\displaystyle
            \bigoplus_{m=0}^{3}\bigoplus_{n=0}^{1}
            \bigl((\Lambda_{3+4m})_{3+4m+8n}\bigr)_{\rho_3(-1)^n}$
        & $\displaystyle
            \bigoplus_{m=0}^{3}\bigoplus_{n=0}^{1}
            \bigl((\Lambda_{5+4m})_{9+4m+8n}\bigr)_{\rho_3 i(-1)^n}$
        \\ \hline
        $-1$
        & $\displaystyle
            \bigoplus_{m=0}^{3}\bigoplus_{n=0}^{1}
            \bigl((\Lambda_{3+4m})_{7+4m+8n}\bigr)_{\rho_3 i(-1)^n}$
        & $\displaystyle
            \bigoplus_{m=0}^{3}\bigoplus_{n=0}^{1}
            \bigl((\Lambda_{5+4m})_{5+4m+8n}\bigr)_{\rho_3(-1)^n}$
        \\ \hline
    \end{tabular}

    \caption{The three twisted sectors associated with
    $\hat h_5$, $\hat h_5^{\,2}$ and $\hat h_5^{\,3}$.
    Labels and charges are understood modulo $16$.
    The outer subscripts indicate the symmetry eigenvalues
    up to the phases $\rho_1$, $\rho_2$ and $\rho_3$,
    whose consistent values are respectively $-1$, $+1$ and $-1$.}
    \label{tab:h5-twisted-sectors}
\end{table}
 
 Combining the contributions from all sectors after the orbifold projection, we obtain the spectrum summarized in Table \ref{t:A15/Z4}, in which  we recognize the spectrum of the parent bosonic theory stacked with the Arf theory and decomposed with respect to the subalgebra $su(16)_1\oplus u(1)_{16}$. We therefore conclude that
 \begin{equation}
    \big(\overline{(A_{15})_1}\times2\psi\big)/{\mathbb{Z}_4}^{\langle \hat h_5 \rangle} \simeq V^{D^+_{16}}\times Arf \, . 
\end{equation}

\begin{table}[H]
    \centering
    \renewcommand{\arraystretch}{2}
    \begin{tabular}{|c|c|c|}
        \hline
        \multicolumn{3}{|c|}{
            $(\overline{(A_{15})_1}\times2\psi)/
            \mathbb{Z}_4^{\langle \hat h_5\rangle}$
        } \\ \hline
        $(-1)^F$ & NS & R \\ \hline
        $+1$
        &
        $\displaystyle
        \bigoplus_{\substack{j=0\\j\ \mathrm{even}}}^{15}
        (\Lambda_j)_j
        \oplus
        \bigoplus_{\substack{j=0\\j\ \mathrm{odd}}}^{15}
        (\Lambda_j)_{j+8}$
        & $0$
        \\ \hline
        $-1$
        & $0$
        &
        $\displaystyle
        \bigoplus_{\substack{j=0\\j\ \mathrm{even}}}^{15}
        (\Lambda_j)_j
        \oplus
        \bigoplus_{\substack{j=0\\j\ \mathrm{odd}}}^{15}
        (\Lambda_j)_{j+8}$
        \\ \hline
    \end{tabular}
    \caption{Spectrum of the orbifold theory $\left( \overline{(A_{15})_1} \times 2 \psi \right) / \mathbb{Z}_4^{\hat{h}_5}$.}
    \label{t:A15/Z4}
\end{table}
The only other independent lift that we need to analyze is
\begin{equation}
    \hat h_5'\equiv(-1)^F\hat h_5\, .
\end{equation}
For this lift, the eigenvalues in the original fermionic theory differ from those reported in Table \ref{tab:A15-u1-untwisted} by an overall minus sign in the $NS_-$ and $R_-$ sectors. The action of $(-1)^F$ is implemented by a shift vector of type $(\Lambda_{14})_2$ (see Appendix \ref{app: change of basis}). We can therefore determine the shift vectors associated with $\hat h_5'$ and its powers:
\begin{equation}
    \begin{aligned}
        x_{\hat h_5'}&=x_{\hat h_5}+x_{(-1)^F}
        \, \in \, (\Lambda_{15})_3\, ,\\
        x_{(\hat h_5')^2}&=2x_{\hat h_5'}
        \, \in \, (\Lambda_{14})_6\, ,\\
        x_{(\hat h_5')^3}&=3x_{\hat h_5'}
        \, \in \, (\Lambda_{13})_9\, .
    \end{aligned}
\end{equation}
\begin{table}[h!]
    \centering
    \renewcommand{\arraystretch}{2}
    \begin{tabular}{|c|c|c|}
        \hline
        \multicolumn{3}{|c|}{
            $(\overline{(A_{15})_1}\times2\psi)/\mathbb{Z}_4^{\langle\hat h_5'\rangle}$
        } \\ \hline
        $(-1)^F$ & NS & R \\ \hline
        $+1$
        &
        $\displaystyle
        \bigoplus_{\substack{j=0\\j\ \mathrm{even}}}^{15}
        (\Lambda_j)_j$
        &
        $\displaystyle
        \bigoplus_{\substack{j=0\\j\ \mathrm{odd}}}^{15}
        (\Lambda_j)_{j+8}$
        \\ \hline
        $-1$
        &
        $\displaystyle
        \bigoplus_{\substack{j=0\\j\ \mathrm{odd}}}^{15}
        (\Lambda_j)_j$
        &
        $\displaystyle
        \bigoplus_{\substack{j=0\\j\ \mathrm{even}}}^{15}
        (\Lambda_j)_{j+8}$
        \\ \hline
    \end{tabular}
    \caption{Spectrum of the orbifold theory $\left( \overline{(A_{15})_1} \times 2 \psi \right) / \mathbb{Z}_4^{\hat{h}'_5}$.}
    \label{e:A15/Z4'}
\end{table}

Following the same procedure as above, we construct the twisted sectors associated with $\hat h_5'$, $(\hat h_5')^2$ and $(\hat h_5')^3$. Combining the surviving modules from the untwisted and the three twisted sectors after implementing the orbifold projection, we obtain the spectrum in Table \ref{e:A15/Z4'}.
Upon reorganizing the resulting spectrum into irreducible modules of $so(32)_1$, we recover the fermionic theory $32\psi$. We therefore conclude that
\begin{equation}
    \big(\overline{(A_{15})_1}\times2\psi\big)/
    \mathbb{Z}_4^{\langle\hat h_5'\rangle}
    \simeq32\psi\, .
\end{equation}

\section{Applications}
\label{s:section4}

Beyond providing a systematic understanding of the fate of bosonic $\mathbb{Z}_2$ symmetries under fermionization, the results obtained in this work have several applications in the context of heterotic string theory. In this section, we discuss how our classification can be exploited to identify new configurations of cobordism junctions, construct topological interfaces between different internal worldsheet CFTs, predict potentially new spacetime defects and explore new spacetime compactifications of ten-dimensional heterotic theories. 

\subsection{Cobordism junctions}
As mentioned in the Introduction, one of the main motivations for the classification carried out in this work is the construction of cobordism junctions involving ten-dimensional heterotic string theories. In particular, following the construction proposed in \cite{Tachikawa:2026top}, given an internal worldsheet CFT $\mathcal{T}$ equipped with a non-anomalous $\mathbb{Z}_2$ symmetry, one can consider a trivalent junction whose three branches support the heterotic theories associated with the internal CFTs
\begin{equation}
    \mathcal{T}
    \quad - \quad
    \frac{\mathcal{T}}{\mathbb{Z}_2}
    \quad - \quad
    \frac{\mathcal{T}\times q}{\mathbb{Z}_2^{\mathrm{diag}}}\, .
    \label{e:triple_junction}
\end{equation}
Here, $q$ denotes the $\mathbb{Z}_2$-symmetric invertible spin theory obtained by stacking two copies of the Arf theory, only one of which is coupled to the $\mathbb{Z}_2$ symmetry entering in the diagonal gauging.

The results of the previous sections allow us to directly identify the theories supported on the three branches without performing any additional orbifold computations. Indeed, given a fermionic theory $\mathcal{T}$ and a non-anomalous $\mathbb{Z}_2$ symmetry generated by one of the lifts $\hat{h}$, the last two theories in \eqref{e:triple_junction} can be obtained by gauging the symmetries generated by $\hat{h}$ and $Q(-1)^F\hat{h}$, respectively.\\
A particularly interesting example is provided by the fermionic theory $F^{D^+_{16}}$, describing the internal sector of the non-supersymmetric $SO(16)\times SO(16)$ heterotic string. Considering the lifts $\hat{h}_6$ and $-\hat{h}'_6$, we can directly read off from Table \ref{t:MAIN_TABLE_1} the following configuration:
\begin{equation}
    F^{D^+_{16}}
    \quad - \quad
    F^{E_8\oplus E_8}
    \quad - \quad
    F^{E_8\oplus E_8}\, .
\end{equation}
Since $F^{D^+_{16}}$ and $F^{E_8\oplus E_8}$ differ by stacking with the Arf theory, they describe the internal sectors of the same ten-dimensional heterotic theory, up to a reversal of spacetime chirality. We thus obtain a trivalent junction involving three copies of the non-supersymmetric $SO(16)\times SO(16)$ heterotic string theory.\\
Another example can be obtained starting from the fermionic theory $32\psi$ and considering the lifts $\hat{h}_2$ and $-\hat{h}'_2$. We obtain the triplet
\begin{equation}
    32\psi
    \quad - \quad
    32\psi
    \quad - \quad
    (E_8)_1\times16\psi\, ,
\end{equation}
which provides a junction connecting two copies of the non-supersymmetric $SO(32)$ heterotic theory with the non-supersymmetric $E_8\times SO(16)$ heterotic theory.\\
The same procedure can be applied to the other non-anomalous order-two lifts classified in this work, providing a systematic way of identifying junction configurations involving heterotic theories. A complete classification of this kind of junctions throught this procedure has been provided in \cite{Altavista:2026sub}. Moreover, these junctions can be used as building blocks for the construction of more general networks interpolating among different ten-dimensional heterotic theories.

\subsection{Gauging interfaces}
Another application of our classification concerns the construction of topological interfaces interpolating between the internal worldsheet CFTs of different heterotic string theories. In particular, whenever two theories are related by gauging a non-anomalous discrete symmetry, one can construct a topological interface between them by implementing the gauging procedure on one-half of the worldsheet spacetime.

Given a fermionic theory $F$ and a non-anomalous $\mathbb{Z}_2$ symmetry generated by one of the lifts $\hat{h}$ classified in this work, we can associate to $\hat{h}$ a Topological Defect Line (TDL) $\mathcal{L}_{\hat{h}}$, which implements the corresponding symmetry transformation when crossing the local operators of the theory. Denoted by $\mathcal{L}_e$ the TDL associated to the trivial element in $\mathbb{Z}_2$, one can construct the algebra object
\begin{equation}
    \mathcal{A}=\mathcal{L}_e \oplus \mathcal{L}_{\hat{h}}\, .
\end{equation}
The gauging interface $\mathcal{I}_{F \vert F/\mathbb{Z}_2}$, interpolating between the theories $F$ and $F/\mathbb{Z}_2$ is obtained by filling one-half of the worldsheet spacetime with a sufficiently fine network of topological lines supporting the algebra object $\mathcal{A}$. The interface provides the appropriate boundary on which this network can terminate and separates the original theory $F$ from its orbifold $F/\mathbb{Z}_2$. \\
Composing the gauging interface with its orientation reversal on the side of spacetime supporting the theory $F$, one recovers the algebra object implementing the gauging,
\begin{equation}
    \overline{\mathcal{I}_{F \vert F/\mathbb{Z}_2}} \, \mathcal{I}_{F \vert F/\mathbb{Z}_2}
    =
    \mathcal{L}_e \oplus \mathcal{L}_{\hat{h}}\, .
\end{equation}
An interesting example is the orbifold relation 
\begin{equation}
    32\psi / \mathbb{Z}_2^{\hat{h}'_2}
    \simeq
    (E_8)_1 \times 16 \psi
\end{equation}
that links the internal sector of the $D$-type non-supersymmetric $SO(32)$ theory to the internal sector of the $E$-type non-supersymmetric $E_8 \times SO(16)$ heterotic, using the symmetry $\mathbb{Z}_2^{\hat{h}'_2}$ listed in Table \ref{t:MAIN_TABLE_1}. This relation provides the relevant information to construct the topological gauging interface interpolating between the two worldsheet theories.

More in general, the orbifold relations identified in this work allow the construction of a large class of topological interfaces connecting the internal CFTs of ten-dimensional heterotic theories, as well as non-invertible topological defects in those cases in which the gauging realizes a self-duality. These constructions provide a natural starting point for investigating the worldsheet description of spacetime domain walls interpolating between different heterotic string theories, as initiated in \cite{Altavista:2026het}.

\subsection{CHL-like compactifications}
A further application consists in compactifying the ten-dimensional heterotic theories on a circle $S^1$ in the presence of a non-trivial Wilson line associated with one of their discrete gauge symmetries. The familiar application of this construction to the $\mathbb{Z}_2$ exchange symmetry of the supersymmetric $E_8\times E_8$ heterotic theory leads to the CHL string \cite{Chaudhuri:1995fk}. Our classification allows to extend this construction to the discrete symmetries of the ten-dimensional non-supersymmetric heterotic theories.

Let us describe this construction from the worldsheet perspective. Let us consider the internal CFT $\mathcal{C}$ of a $10d$ heterotic string theory, either supersymmetric or non-supersymmetric, admitting a non-anomalous $\mathbb{Z}_2$ symmetry generated by an element $h$. In particular, we can take $\mathcal{C}$ to be one of the fermionic theories classified in \cite{BoyleSmith:2023xkd} and $h$ one of the order-two lifts classified in this work. At this point, let us compactify one of the ten spacetime dimensions on a circle $S^1_R$ of radius $R$, described on the worldsheet by a compact free scalar $\phi(z,\bar{z})$. We then consider the orbifold of the product theory $\mathcal{C}\times S^1_R$ by the diagonal $\mathbb{Z}_2$ symmetry generated by the element $(h,\delta)$, where $h$ only acts on the internal CFT and $\delta$ implements a half-period shift along the circle.
The resulting nine-dimensional heterotic theory is thus constructed from
\begin{equation}
    \frac{\mathcal{C}\times S^1_R}{\mathbb{Z}_2^{diag}}\, ,
    \label{e:CHL_theory}
\end{equation}
together with the remaining worldsheet degrees of freedom with nine target dimensions. Since $\delta$ acts as a translation along the circle, the diagonal orbifold is freely acting.\\
The spectrum of \eqref{e:CHL_theory} is obtained by projecting onto the $(h,\delta)$-invariant states in both the untwisted and twisted sectors. The states in the $(h,\delta)^k$-twisted sector, with $k=0,1$, are constructed by tensoring states of the $h^k$-twisted sector of $\mathcal{C}$ with states of the $\delta^k$-twisted sector of the compact boson,
\begin{equation}
    |\varphi_k\rangle\otimes
    \left|n,w+\frac{k}{2}\right\rangle\,  \quad \in \quad (h,\delta)^k-\text{twisted sector} \, ,
\end{equation}
where $n,w\in\mathbb{Z}$ correspond to the momentum and winding numbers along the compact direction, respectively.\\
The symmetry $h$ acts on the states of the internal theory as
\begin{equation}
    g|\varphi_k\rangle
    =(-1)^r|\varphi_k\rangle\, ,\qquad r\in\{0,1\}\, ,
\end{equation}
while the half-period shift $\delta$ acts on the momentum eigenstates as
\begin{equation}
    \delta\left|n,w+\frac{k}{2}\right\rangle
    =(-1)^n\left|n,w+\frac{k}{2}\right\rangle\, .
\end{equation}
The combined action is therefore given by the phase $(-1)^{n-r}$, implying that the states surviving the orbifold projection satisfy
\begin{equation}
    n=r\mod 2\, .
    \label{eq:CHL_projection}
\end{equation}
The contribution of the compact direction to the mass squared of these states is
\begin{equation}
    M^2_{S^1}=
    \frac{n^2}{R^2}+
    \frac{R^2}{\alpha'^2}
    \left(w+\frac{k}{2}\right)^2\, .
    \label{eq:CHL_mass}
\end{equation}
Importantly, this contribution depends on $R$. An interesting aspect of this construction is that the radius $R$ parametrizes a continuous family of nine-dimensional heterotic theories connecting two ten-dimensional theories in opposite decompactification limits. Let us discuss these two limits:

\begin{itemize}
    \item \textbf{Limit $R\to\infty$.}

    In this limit, all states carrying non-zero winding become infinitely massive and decouple from the finite-energy spectrum. In particular, the entire $(h,\delta)$-twisted sector decouples, while in the untwisted sector only states with vanishing winding number survive. Although the orbifold projection requires the momentum quantum number $n$ to match the $\mathbb{Z}_2$ eigenvalue $r$ of the internal state, see \eqref{eq:CHL_projection}, for every state of $\mathcal{C}$ one can choose a momentum eigenstate $\vert n, 0 \rangle$ satisfying this condition. Since the corresponding mass contribution $n^2/R^2$ vanishes as $R \mapsto \infty$, the full spectrum of the original internal CFT $\mathcal{C}$ is recovered, together with a continuum of momentum states along the decompactifying direction. We thus recover the original ten-dimensional heterotic theory.

    \item \textbf{Limit $R\to0$.}

    In this limit, the situation is reversed. States carrying non-zero KK momentum become infinitely massive and decouple from the finite-energy spectrum. Therefore, only states with $n=0$ can survive. The diagonal orbifold projection then requires $r=0\mod 2$, implying that only $h$-invariant states are preserved in each sector of the internal theory $\mathcal C$. In this case, the $(h,\delta)$-twisted sector is no longer infinitely massive, since the winding contributions vanish as $R\to 0$. As a result, the surviving internal spectrum consists of the $h$-invariant states in both the untwisted and the $h$-twisted sectors, precisely reproducing the Hilbert space of the orbifold theory $\mathcal C/\langle h\rangle$. Simultaneously, the tower of winding states becomes a continuum of momentum states along the decompactifying dual circle. In this limit, we thus recover the ten-dimensional heterotic theory whose internal CFT is $\mathcal{C}/\langle h\rangle$.
\end{itemize}

Consequently, each of the non-anomalous $\mathbb{Z}_2$ orbifold relations identified in this work gives rise to a corresponding nine-dimensional CHL-like compactification, whose opposite decompactification limits reproduce the two ten-dimensional heterotic theories related by the orbifold. In this way, the network of orbifold relations constructed at the level of the internal worldsheet CFTs can also be interpreted as a network of connections among ten-dimensional heterotic theories through the moduli spaces of their nine-dimensional compactifications.

A particularly interesting example consists to consider the compactification of the non-supersymmetric $E_7\times SU(2)\times E_7\times SU(2)$ heterotic theory using a lift of the permutation symmetry $\sigma$. In analogy with the supersymmetric CHL construction, the resulting nine-dimensional theory retains the diagonal current algebra
\begin{equation}
    (e_7)_2\oplus su(2)_2\, ,
\end{equation}
leading to a reduction of the rank of the spacetime gauge algebra. Other choices of discrete symmetries, in particular those preserving the entire Cartan subalgebra, instead provide rank-preserving compactifications, leading to nine-dimensional theories with gauge rank 18 at generic values of the circle radius.\\
It would be particularly interesting to establish the relations between the compactifications obtained in this way and those constructed through Scherk-Schwarz compactifications of the ten-dimensional supersymmetric heterotic theories. Some aspects of these relations have recently been explored in \cite{Fraiman:2025yrx}. The classification presented in this work provides the necessary worldsheet ingredients for a systematic investigation of these configurations, their spectra and their possible duality relations. We leave a detailed analysis of these compactifications for future work.

\subsection{Spacetime defects}
A last application follows from the fact that global symmetries on the worldsheet give rise to gauge symmetry in spacetime. These symmetries can be used to construct codimension-two defects in spacetime characterized by a non-trivial monodromy associated with the discrete gauge symmetry. An example is provided by the supersymmetric $E_8\times E_8$ heterotic theory, whose $\mathbb{Z}_2$ symmetry generated by $\sigma$, exchanging the two $E_8$ factors, allows one to define a $7$-brane, \cite{Altavista:2026sub}, around which the two $E_8$ gauge sectors are exchanged.\\
An analogous construction can be potentially implemented in the non-supersymmetric $E_7\times SU(2)\times E_7\times SU(2)$ heterotic theory. Indeed, as discussed in Section \ref{s:section3}, the symmetry generated by $\sigma$ admits lifts to the fermionic theory $\overline{(E_7)_1^2}\times4\psi$, acting on the current algebra by exchanging its two identical factors. The corresponding spacetime $\mathbb{Z}_2$ gauge symmetry should allow to define a codimension-two monodromy defects around which the two $E_7\times SU(2)$ gauge sectors are exchanged upon encircling the defect.\\
Similarly, the lift of $\sigma$ to the fermionic theory underlying the non-supersymmetric $SO(16)\times SO(16)$ heterotic string allows one to construct a further $7$-brane around which the two $SO(16)$ gauge sectors are exchanged.\\
It would be interesting to investigate which of the other discrete symmetries classified in this work give rise to genuinely new spacetime defects and to explore their dynamical realizations.

\section{Conclusions}

In this work, we have extended the known web of connections among the internal worldsheet CFTs of ten-dimensional heterotic string theories by studying the fate of the $\mathbb{Z}_2$ symmetries of the two bosonic theories under fermionization. For each possible fermionization of $V^{D^+_{16}}$ and $V^{E_8 \oplus E_8}$, we have classified the inequivalent lifts of non-anomalous bosonic $\mathbb{Z}_2$ symmetries, which can give rise to symmetries of order two or four in the fermionic theory, depending on the anomaly structure of the parent bosonic theory. For each lift, we have explicitly computed its action on the spectrum of the fermionic theory, constructed the corresponding orbifold and identified the resulting model.

One of the main motivations for this classification was to provide the necessary ingredients to explore new connections between heterotic string theories in the context of the Cobordism Conjecture. The results obtained here are used in \cite{Altavista:2026sub} to classify the possible trivalent junctions involving ten-dimensional heterotic theories that can be constructed following the prescription
\begin{equation}
    \mathcal{T} \,  \qquad - \quad 
    \frac{\mathcal{T}}{\mathbb{Z}_2} \,  \qquad - \quad
    \frac{\mathcal{T}\times q}{\mathbb{Z}_2^{diag}} \, .
\end{equation}
Moreover, the orbifold relations identified in this work provide a natural starting point for the construction of topological interfaces interpolating between the internal worldsheet CFTs of different non-supersymmetric heterotic theories, which we explore in \cite{Altavista:2026het}. 

A natural question is whether the classification of lifts of non-anomalous bosonic $\mathbb{Z}_2$ symmetries exhausts the non-anomalous $\mathbb{Z}_2$ symmetries of the corresponding fermionic theories. Up to establishing further equivalences among the lifts under conjugation in the automorphism groups of the fermionic theories, one would expect this to be the case. Indeed, the fermionization/bosonization procedure is reversible, and a non-anomalous $\mathbb{Z}_2$ symmetry of the fermionic theory descends under bosonization to a non-anomalous $\mathbb{Z}_2$ symmetry of its bosonic parent. However, a limitation of our analysis lies in the fact that, in the classification of commuting pairs $(f,h)$ using GAP, we have restricted our attention to elements belonging to a common maximal torus. This exhausts the classification whenever the centralizer $C_{\mathrm{Aut}(\mathcal{B})}(f)$ is connected, but not necessarily when it is disconnected, as is the case for $f=\langle (0,16)_0 \rangle$ and $f=\langle 8 \rangle$. Consequently, the fermionic theories $F^{D^+_{16}}$ and $\overline{(A_{15})}_1 \times 2\psi$ may admit additional non-anomalous $\mathbb{Z}_2$ symmetries that are not captured by our analysis. For the remaining fermionizations, our construction provides an exhaustive set of representatives, modulo the aforementioned possible identifications.

From a more general CFT perspective, a natural extension of this work would be to go beyond the classification of lifts of $\mathbb{Z}_2$ symmetries exploring lifts of more general symmetries of the two bosonic CFTs, including non-invertible ones. It would be particularly interesting to understand how the fusion rules of these generalized symmetries are modified under fermionization, and to investigate the new connections between fermionic CFTs that could emerge from generalized gauging procedures. In the context of heterotic string theory, this could provide new tools for the construction of topological interfaces and potentially suggest generalizations of the known cobordism junction configurations.

\section*{Acknowledgments}

We are pleased to thank Angel Uranga, Roberto Volpato and Chuying Wang for useful discussions, comments on the manuscript and collaborations on related projects. We also thank Bernardo Fraiman, Giorgio Leone and Ingo Runkel for useful discussions. The work by C. A. is supported by the fellowship LCF/BQ/DFI25/13000111 from ``La Caixa'' Foundation (ID 100010434). E. A. is supported by the fellowship LCF/BQ/DI24/12070005 from ``La Caixa'' Foundation (ID 100010434). R.A. acknowledges support from the Deutsche Forschungsgemeinschaft through the Collaborative Research Center 1624 “Higher Structures, Moduli Spaces and Integrability” and the Deutsche Forschungsgemeinschaft under Germany’s Excellence Strategy EXC 2121 Quantum Universe 390833306. 

\section*{Note on AI use}
We have checked our findings regarding lifted $\mathbb{Z}_2$ symmetries that do not admit a description in terms of shift vectors against independent computations by ChatGPT, version Sol 6.2.

\newpage
\appendix
\section{The lattice $D_{16}^+$}\label{app: D_{16}}
\label{a:D16_appendix}
This appendix collects the conventions and some technical ingredients
used in the analysis of the bosonic theory 
and $V^{D_{16}^{+}}$ and its fermionizations.\\\\
The following matrix specifies the basis $\{b_n\}_{n=1}^{16}$
of the lattice $D_{16}^{+}$ used in the GAP computations,
expressed in the orthonormal basis $\{e_i\}_{i=1}^{16}$.
Its $n$-th row contains the coordinates of $b_n$:
\begin{equation}
    b_n=\sum_{i=1}^{16}(B_{D_{16}^{+}})_{ni}e_i.
\end{equation}

\begin{equation}
B_{D_{16}^{+}} =
\left( \begin{array}{*{16}{c}}
\frac{1}{2} & \frac{1}{2} & \frac{1}{2} & \frac{1}{2} & \frac{1}{2} & \frac{1}{2} & \frac{1}{2} & \frac{1}{2} & \frac{1}{2} & \frac{1}{2} & \frac{1}{2} & \frac{1}{2} & \frac{1}{2} & \frac{1}{2} & \frac{1}{2} & \frac{1}{2} \\
0 & 1 & -1 & 0 & 0 & 0 & 0 & 0 & 0 & 0 & 0 & 0 & 0 & 0 & 0 & 0 \\
0 & 0 & 1 & -1 & 0 & 0 & 0 & 0 & 0 & 0 & 0 & 0 & 0 & 0 & 0 & 0 \\
0 & 0 & 0 & 1 & -1 & 0 & 0 & 0 & 0 & 0 & 0 & 0 & 0 & 0 & 0 & 0 \\
0 & 0 & 0 & 0 & 1 & -1 & 0 & 0 & 0 & 0 & 0 & 0 & 0 & 0 & 0 & 0 \\
0 & 0 & 0 & 0 & 0 & 1 & -1 & 0 & 0 & 0 & 0 & 0 & 0 & 0 & 0 & 0 \\
0 & 0 & 0 & 0 & 0 & 0 & 1 & -1 & 0 & 0 & 0 & 0 & 0 & 0 & 0 & 0 \\
0 & 0 & 0 & 0 & 0 & 0 & 0 & 1 & -1 & 0 & 0 & 0 & 0 & 0 & 0 & 0 \\
0 & 0 & 0 & 0 & 0 & 0 & 0 & 0 & 1 & -1 & 0 & 0 & 0 & 0 & 0 & 0 \\
0 & 0 & 0 & 0 & 0 & 0 & 0 & 0 & 0 & 1 & -1 & 0 & 0 & 0 & 0 & 0 \\
0 & 0 & 0 & 0 & 0 & 0 & 0 & 0 & 0 & 0 & 1 & -1 & 0 & 0 & 0 & 0 \\
0 & 0 & 0 & 0 & 0 & 0 & 0 & 0 & 0 & 0 & 0 & 1 & -1 & 0 & 0 & 0 \\
0 & 0 & 0 & 0 & 0 & 0 & 0 & 0 & 0 & 0 & 0 & 0 & 1 & -1 & 0 & 0 \\
0 & 0 & 0 & 0 & 0 & 0 & 0 & 0 & 0 & 0 & 0 & 0 & 0 & 1 & -1 & 0 \\
0 & 0 & 0 & 0 & 0 & 0 & 0 & 0 & 0 & 0 & 0 & 0 & 0 & 0 & 1 & -1 \\
0 & 0 & 0 & 0 & 0 & 0 & 0 & 0 & 0 & 0 & 0 & 0 & 0 & 0 & 1 & 1 \\
\end{array}  \right)\, .
\label{e:basis_D16plus}
\end{equation}
Thus, if $h=(h_1,\ldots,h_{16})$ gives the coefficients
of a vector in this lattice basis, its orthonormal
coordinates are $hB_{D_{16}^{+}}$.\\
The matrix $B_{D_{16}^{+}}$ specifies a lattice basis
in orthonormal coordinates in $\mathbb R^{16}$, where
\begin{equation}
    D_{16}^{+}=D_{16}\cup(D_{16}+s),
    \qquad
    D_{16}=
    \left\{
        p\in\mathbb Z^{16}
        \,\middle|\,
        \sum_{i=1}^{16}p_i\in2\mathbb Z
    \right\},
    \qquad
    s=\frac12(1,\ldots,1).
\end{equation}
The first row is the spinor weight $s$, the rows from the
second to the fifteenth are the roots $e_i-e_{i+1}$,
with $i=2,\ldots,15$, and the last row is the root
$e_{15}+e_{16}$.
The first vector has squared norm four, while all the
remaining vectors have squared norm two.

The last fifteen rows generate the $D_{15}$ root lattice
in the coordinates $e_2,\ldots,e_{16}$. Adjoining $s$
gives an integral basis of the full lattice $D_{16}^{+}$.
Indeed,
\begin{equation}
    \left|\det B_{D_{16}^{+}}\right|
    =\frac12\cdot2=1,
    \qquad
    \det\left(B_{D_{16}^{+}}B_{D_{16}^{+}}^{\mathsf T}\right)=1.
\end{equation}
Thus the basis generates the even unimodular lattice
$D_{16}^{+}$.

\subsection{Characters of the relevant subalgebras}\label{APP: characters from D_{16}^+}

We collect here the characters of the affine subalgebras
used to decompose $V^{D_{16}^{+}}$ and its fermionizations.\\
Using 
\begin{equation}\label{eq: q, eta, theta}
\begin{aligned}
    &q=e^{2\pi i \tau}  \quad \quad  \eta(\tau)=q^{1/24}
\prod_{n=1}^{\infty}(1-q^n)\\
&\vartheta_3(\tau)
        =\sum_{n\in\mathbb Z}q^{n^2/2}\quad \quad
        \vartheta_4(\tau)
        =\sum_{n\in\mathbb Z}(-1)^n q^{n^2/2}\quad \quad
        \vartheta_2(\tau)
        =\sum_{n\in\mathbb Z}q^{(n+\frac12)^2/2}
        \end{aligned}
\end{equation}
we have 
\begin{equation}
    \chi_{V^{D_{16}^{+}}}(\tau)
    =
    \frac{\vartheta_3(\tau)^{16}
         +\vartheta_4(\tau)^{16}
         +\vartheta_2(\tau)^{16}}
         {2\eta(\tau)^{16}}
    =
    q^{-2/3}\bigl(1+496q+69752q^2+O(q^3)\bigr).
\end{equation}
\\\\
The affine algebra $so(32)_1=D_{16}$ has four-level one affine characters. Evaluated at vanishing potential they are

\begin{equation}
    \begin{aligned}
        \chi^{so(32)_1}_0(\tau)
        &=\frac{\vartheta_3(\tau)^{16}
               +\vartheta_4(\tau)^{16}}
              {2\eta(\tau)^{16}}=q^{-2/3}
          \left(1+496q+36984q^2+O(q^3)\right),\\
        \chi^{so(32)_1}_v(\tau)
        &=\frac{\vartheta_3(\tau)^{16}
               -\vartheta_4(\tau)^{16}}
              {2\eta(\tau)^{16}}=q^{-1/6}
          \left(32+4992q+217280q^2+O(q^3)\right),\\
        \chi^{so(32)_1}_s(\tau)
        &=\chi^{so(32)_1}_c(\tau)=\frac{\vartheta_2(\tau)^{16}}
              {2\eta(\tau)^{16}}=q^{4/3}
          \left(32768+1048576q+17301504q^2+O(q^3)\right).
    \end{aligned}
\end{equation}
with conformal weights conformal weights $h_0=0,h_v=\frac12,h_s=h_c=2$, and 
\begin{equation}
    \chi_{V^{D_{16}^{+}}}(\tau)=
    \chi^{so(32)_1}_0(\tau)
    +\chi^{so(32)_1}_s(\tau)
\end{equation}\\\\
The affine algebra $so(16)_1=(D_8)_1$ has four irreducible
modules, labelled by $0,v,s,c$, with conformal weights $h_0=0,h_v=\frac12,h_s=h_c=1.$\\
Their characters at vanishing chemical potentials are
\begin{equation}\label{eq: so(16) characters}
    \begin{aligned}
        \chi^{so(16)_1}_0(\tau)
        &=\frac{\vartheta_3(\tau)^8+\vartheta_4(\tau)^8}
               {2\eta(\tau)^8}=q^{-1/3}
          \left(1+120q+2076q^2+O(q^3)\right)\\
        \chi^{so(16)_1}_v(\tau)
        &=\frac{\vartheta_3(\tau)^8-\vartheta_4(\tau)^8}
               {2\eta(\tau)^8}=q^{1/6}
          \left(16+576q+6304q^2+O(q^3)\right),\\
        \chi^{so(16)_1}_s(\tau)
        &=\chi^{so(16)_1}_c(\tau)
        =\frac{\vartheta_2(\tau)^8}{2\eta(\tau)^8}=q^{2/3}
          \left(128+2048q+17408q^2+O(q^3)\right).
    \end{aligned}
\end{equation}
And 
\begin{equation}
    \begin{aligned}
        \chi_{V^{D_{16}^{+}}}(\tau)
        &=
        \chi^{so(16)_1}_0(\tau)
        \chi^{so(16)'_1}_0(\tau)
        +
        \chi^{so(16)_1}_v(\tau)
        \chi^{so(16)'_1}_v(\tau)\\
        &\quad+
        \chi^{so(16)_1}_s(\tau)
        \chi^{so(16)'_1}_s(\tau)
        +
        \chi^{so(16)_1}_c(\tau)
        \chi^{so(16)'_1}_c(\tau).
    \end{aligned}
\end{equation}\\\\

The affine algebra $so(24)_1=(D_{12})_1$ has four irreducible
modules, labelled by $0,v,s,c$, with conformal weights $h_0=0,
      h_v=\frac12,
    h_s=h_c=\frac32$.

Their characters at vanishing chemical potentials are
\begin{equation}
    \begin{aligned}
        \chi^{so(24)_1}_0(\tau)
        &=\frac{\vartheta_3(\tau)^{12}
               +\vartheta_4(\tau)^{12}}{2\eta(\tau)^{12}}=q^{-1/2}\left(1+276q+11202q^2+O(q^3)\right),\\
        \chi^{so(24)_1}_v(\tau)
        &=\frac{\vartheta_3(\tau)^{12}
               -\vartheta_4(\tau)^{12}}{2\eta(\tau)^{12}}=24+2048q+49152q^2+O(q^3),\\
        \chi^{so(24)_1}_s(\tau)
        &=\chi^{so(24)_1}_c(\tau)
        =\frac{\vartheta_2(\tau)^{12}}{2\eta(\tau)^{12}}=q\left(2048+49152q+614400q^2+O(q^3)\right).
    \end{aligned}
\end{equation}

The theory of eight free Majorana--Weyl fermions has
affine current algebra $so(8)_1=(D_4)_1$.
Its four irreducible modules have conformal weights $ h_0=0,h_v=h_s=h_c=\frac12$.\\
Their characters at vanishing chemical potentials are
\begin{equation}
    \begin{aligned}
        \chi^{so(8)_1}_0(\tau)
        &=\frac{\vartheta_3(\tau)^4+\vartheta_4(\tau)^4}
               {2\eta(\tau)^4}=q^{-1/6}\left(1+28q+134q^2+O(q^3)\right),\\
        \chi^{so(8)_1}_v(\tau)
        &=\frac{\vartheta_3(\tau)^4-\vartheta_4(\tau)^4}
               {2\eta(\tau)^4}=q^{1/3}\left(8+64q+288q^2+O(q^3)\right),\\
        \chi^{so(8)_1}_s(\tau)
        &=\chi^{so(8)_1}_c(\tau)
        =\frac{\vartheta_2(\tau)^4}{2\eta(\tau)^4}=q^{1/3}\left(8+64q+288q^2+O(q^3)\right).
    \end{aligned}
\end{equation}
By the Jacobi identity, the three non-vacuum characters
coincide at vanishing chemical potentials, although the
corresponding modules are distinct. We have 
\begin{equation}
    \begin{aligned}
        \chi_{V^{D_{16}^{+}}}(\tau)
        &=
        \chi^{so(24)_1}_0(\tau)\chi^{so(8)_1}_0(\tau)
        +
        \chi^{so(24)_1}_v(\tau)\chi^{so(8)_1}_v(\tau)\\
        &\quad+
        \chi^{so(24)_1}_s(\tau)\chi^{so(8)_1}_s(\tau)
        +
        \chi^{so(24)_1}_c(\tau)\chi^{so(8)_1}_c(\tau).
    \end{aligned}
\end{equation}
\\\\

The irreducible modules of $u(1)_{16}$ are labelled by
$k\in\mathbb Z/16\mathbb Z$. Their characters are

\begin{equation}\label{eq: characters of u(1)}
\chi^{\mathfrak{u}(1)_{16}}_k(\tau)
=
\frac{1}{\eta(\tau)}
\sum_{\ell\in\mathbb Z}
q^{\frac{(k+16\ell)^2}{32}},
\qquad k\in\mathbb Z/16\mathbb Z.
\end{equation}
with conformal weights $ h_k=\frac{k^2}{32}\pmod{\mathbb Z}$.\\

The irreducible modules of $su(16)_1=(A_{15})_1$ are
labelled by $\Lambda_j$, with $j=0,\ldots,15$.
Their characters are

\begin{equation}
\chi^{su(16)_1}_{\Lambda_j}(\tau)
=
\frac{1}{\eta(\tau)^{15}}
\sum_{n_1,\ldots,n_{15}\in\mathbb Z}
q^{\frac12\left|\sum_{i=1}^{15}n_i\alpha_i+\Gamma_j\right|^2},
\qquad j=0,\ldots,15.
\end{equation}
with
\begin{equation}
\Gamma_j
=
\left(
\underbrace{\frac{j}{16},\ldots,\frac{j}{16}}_{16-j},
\underbrace{-\frac{16-j}{16},\ldots,-\frac{16-j}{16}}_{j}
\right),
\qquad j=0,\ldots,15.
\end{equation}
and 
\begin{equation}
\alpha_i=e_i-e_{i+1},
\qquad i=1,\ldots,15,
\qquad e_a\cdot e_b=\delta_{ab}.
\end{equation}
Their leading terms are
\begin{equation}
\chi^{\mathfrak{su}(16)_1}_{\Lambda_j}(\tau)
=
q^{\frac{j(16-j)}{32}-\frac{15}{24}}
\left[
    \binom{16}{j}+O(q)
\right].
\end{equation}

Under the conformal embedding
$su(16)_1\oplus u(1)_{16}\subset so(32)_1$,
the character of $V^{D_{16}^{+}}$ decomposes as
\begin{equation}
    \chi_{V^{D_{16}^{+}}}(\tau)
    =
    \sum_{m=0}^{7}\sum_{n=0}^{1}
    \chi^{su(16)_1}_{\Lambda_{2m}}(\tau)\,
    \chi^{u(1)_{16}}_{2m+8n}(\tau),
\end{equation}
where the $u(1)$ charges are understood modulo $16$.
More explicitly, the vacuum and spinor modules of
$so(32)_1$ contribute
\begin{equation}
    \begin{aligned}
        \chi^{so(32)_1}_0(\tau)
        &=
        \sum_{m=0}^{7}
        \chi^{su(16)_1}_{\Lambda_{2m}}(\tau)\,
        \chi^{u(1)_{16}}_{2m}(\tau),\\
        \chi^{so(32)_1}_s(\tau)
        &=
        \sum_{m=0}^{7}
        \chi^{su(16)_1}_{\Lambda_{2m}}(\tau)\,
        \chi^{u(1)_{16}}_{2m+8}(\tau).
    \end{aligned}
\end{equation}

\subsection{Change of basis from $D_{16}$ to $A_{15} \oplus U(1)$}\label{app: change of basis}

To express the modules $(\Lambda_j)_k$ in orthonormal coordinates,
we decompose a momentum vector $p$ into its components along
the $A_{15}$ and $u(1)$ directions:
\begin{equation}
    p=p_A+q_U\beta,
    \qquad
    p_A\cdot\beta=0,
    \qquad
    \beta=\frac14(1,\ldots,1),
    \qquad
    \beta^2=1.
\end{equation}
The $A_{15}$ component lies in the hyperplane orthogonal to
$\beta$. As follows from the character formula
in~\eqref{eq: characters of u(1)}, the allowed momenta
in the $u(1)_{16}$ module labelled by $k$ are
\begin{equation}
    q_U=\frac{k+16m}{4},
    \qquad m\in\mathbb Z.
\end{equation}
We choose $q_U=k/4$, corresponding to $m=0$, as a representative
of this module.\\
For the $A_{15}$ module $\Lambda_j$, we choose the representative
\begin{equation}
    w_j=
    \bigl(\underbrace{1,\ldots,1}_{j},
          \underbrace{0,\ldots,0}_{16-j}\bigr)
    -\frac{j}{16}(1,\ldots,1).
\end{equation}
Combining the two components gives a representative of
$(\Lambda_j)_k$:
\begin{equation}
    \begin{aligned}
        p_{j,k}
        &=w_j+\frac{k}{4}\beta\\
        &=
        \Bigl(
        \underbrace{1+\frac{k-j}{16},\ldots,
                    1+\frac{k-j}{16}}_{j},
        \underbrace{\frac{k-j}{16},\ldots,
                    \frac{k-j}{16}}_{16-j}
        \Bigr).
    \end{aligned}
\end{equation}
In particular,
\begin{equation}
    x_{\hat h_5}
    =x_{\langle0\rangle_1}
    =(1,0,\ldots,0)
    =p_{1,1},
\end{equation}
so the shift vector is a representative of $(\Lambda_1)_1$.\\
The symmetry generated by this shift acts on a state of
momentum $p$ through the phase
\begin{equation}
    \exp\bigl(2\pi i\,x_{\hat h_5}\cdot p\bigr).
\end{equation}
This phase is constant throughout each
$su(16)_1\oplus u(1)_{16}$ module: adding an $A_{15}$ root
or replacing $q_U$ by $q_U+4m$ changes
$x_{\hat h_5}\cdot p$ by an integer.
It can therefore be evaluated on the representative $p_{j,k}$.
Since
\begin{equation}
    x_{\hat h_5}\cdot p_{j,k}
    \equiv\frac{k-j}{16}\pmod{\mathbb Z},
\end{equation}
the eigenvalue on $(\Lambda_j)_k$ is
\begin{equation}
    \exp\left(2\pi i\,\frac{k-j}{16}\right)
    =
    \exp\left(\frac{\pi i}{8}(k-j)\right).
\end{equation}
This determines the symmetry eigenvalues displayed
in Table~\ref{tab:A15-u1-untwisted}.\\
 We can extract the action of $(-1)^F$ from \ref{tab:A15-u1-untwisted}, where $NS_-$ and $R_-$ are with phases of opposite signs with respect the ones shown in the table. It results corresponding to
 \begin{equation}\label{eq: action (-1)^F}
exp\Big(2 \pi i (j+k)/8\Big)
\end{equation}
Knowing that a general vector $x=(\Lambda_a)_b$ applied to $p=(\Lambda_j)_k$ gives:
\begin{equation}
    exp\Big(2 \pi i x \cdot p \Big)=exp\Big(2 \pi i (-aj+bk)/16\Big) \quad \text{since } \omega_a \cdot \omega_j = -\frac{aj}{16} mod\mathbb{Z}
\end{equation}
Comparing with \ref{eq: action (-1)^F}, we obtain $-a/2 = 1$ and $b/2=1$ (in mod 16). Consequently, we see that the action of $(-1)^F$ is implemented by $(\Lambda_{14})_2$.

\section{The $E_8 \oplus E_8$ lattice}
\label{a:E8E8_appendix}
Here we collect the conventions and some technical ingredients
used in the analysis of the bosonic theory $V^{E_8 \oplus E_8}$ and its fermionizations.

The basis $\{b_n\}_{n=1}^{16}$
of the lattice $E_8 \oplus E_8$ used in the GAP computations,
expressed in the orthonormal basis $\{e_i\}_{i=1}^{16}$, is
given by the rows of the following matrix
\begin{equation}
B_{E_8 \oplus E_8} =
\left(
\begin{array}{*{16}{c}}
\frac{1}{2} & \frac{1}{2} & \frac{1}{2} & \frac{1}{2} & \frac{1}{2} & \frac{1}{2} & \frac{1}{2} & \frac{1}{2} & 0 & 0 & 0 & 0 & 0 & 0 & 0 & 0 \\
0 & 1 & -1 & 0 & 0 & 0 & 0 & 0 & 0 & 0 & 0 & 0 & 0 & 0 & 0 & 0 \\
0 & 0 & 1 & -1 & 0 & 0 & 0 & 0 & 0 & 0 & 0 & 0 & 0 & 0 & 0 & 0 \\
0 & 0 & 0 & 1 & -1 & 0 & 0 & 0 & 0 & 0 & 0 & 0 & 0 & 0 & 0 & 0 \\
0 & 0 & 0 & 0 & 1 & -1 & 0 & 0 & 0 & 0 & 0 & 0 & 0 & 0 & 0 & 0 \\
0 & 0 & 0 & 0 & 0 & 1 & -1 & 0 & 0 & 0 & 0 & 0 & 0 & 0 & 0 & 0 \\
0 & 0 & 0 & 0 & 0 & 0 & 1 & -1 & 0 & 0 & 0 & 0 & 0 & 0 & 0 & 0 \\
0 & 0 & 0 & 0 & 0 & 0 & 1 & 1 & 0 & 0 & 0 & 0 & 0 & 0 & 0 & 0 \\
0 & 0 & 0 & 0 & 0 & 0 & 0 & 0 & \frac{1}{2} & \frac{1}{2} & \frac{1}{2} & \frac{1}{2} & \frac{1}{2} & \frac{1}{2} & \frac{1}{2} & \frac{1}{2} \\
0 & 0 & 0 & 0 & 0 & 0 & 0 & 0 & 0 & 1 & -1 & 0 & 0 & 0 & 0 & 0 \\
0 & 0 & 0 & 0 & 0 & 0 & 0 & 0 & 0 & 0 & 1 & -1 & 0 & 0 & 0 & 0 \\
0 & 0 & 0 & 0 & 0 & 0 & 0 & 0 & 0 & 0 & 0 & 1 & -1 & 0 & 0 & 0 \\
0 & 0 & 0 & 0 & 0 & 0 & 0 & 0 & 0 & 0 & 0 & 0 & 1 & -1 & 0 & 0 \\
0 & 0 & 0 & 0 & 0 & 0 & 0 & 0 & 0 & 0 & 0 & 0 & 0 & 1 & -1 & 0 \\
0 & 0 & 0 & 0 & 0 & 0 & 0 & 0 & 0 & 0 & 0 & 0 & 0 & 0 & 1 & -1 \\
0 & 0 & 0 & 0 & 0 & 0 & 0 & 0 & 0 & 0 & 0 & 0 & 0 & 0 & 1 & 1
\end{array}
\right) \, .
\label{e:basis_E8E8}
\end{equation}

Each of the two $8\times 8$ diagonal blocks generates one $E_8$ factor. For each factor we use orthonormal coordinates in $\mathbb{R}^8$, in which
\begin{equation}
    E_8 = D_8 \cup \left( D_8 + s \right) \, , \qquad D_8 = \Big\lbrace p \in \mathbb{Z}^8 \; \Big| \; \sum_{i=1}^8 p_i \in 2\mathbb{Z} \Big\rbrace \, , \qquad s = \tfrac{1}{2}(1,\dots,1) \, .
    \label{e:E8_lattice}
\end{equation}
In each block, the first row is the spinor weight $s$, the rows from the second to the seventh are the roots $e_i - e_{i+1}$, with $i=2,\dots,7$, and the last row is the root $e_7 + e_8$. All the rows are roots of $E_8$, i.e.\ vectors of norm two, and they form an integral basis of the lattice, with Gram determinant equal to one. Moreover, up to the sign of the first one, the rows of each block are a set of simple roots of $E_8$, since their Gram matrix reproduces the Cartan matrix of $E_8$. In the main text, the elements of $\mathrm{Aut}(V^{E_8 \oplus E_8})$ acting as lattice shifts are specified by vectors $(c_1,\dots,c_{16})$, with $c_n \in \lbrace 0,1 \rbrace$, written in the basis \eqref{e:basis_E8E8}. Such a vector corresponds to the shift
\begin{equation}
    x = \frac{1}{2} \sum_{n=1}^{16} c_n \, b_n \, ,
    \label{e:shift_from_basis}
\end{equation}
and the associated symmetry acts trivially on the Cartan currents and multiplies a vertex operator of momentum $p \in E_8 \oplus E_8$ by the phase $e^{2\pi i \, x \cdot p}$. Since $2x$ belongs to the lattice, the symmetry has order two. Moreover, the shift is only defined modulo $E_8 \oplus E_8$, because adding a lattice vector to $x$ does not change any of the phases; correspondingly, only the entries $c_n$ modulo two are relevant. For instance, the representative $h_1 = (0,0,0,0,0,0,0,0,0,0,0,0,1,0,1,0)$ in \eqref{e:a1a2representatives}, with $c_{13} = c_{15} = 1$, corresponds to
\begin{equation}
    x_{h_1} = \frac{1}{2} \left( b_{13} + b_{15} \right) = \Big( 0,\dots,0 \, ; \, 0,0,0,0,\tfrac{1}{2},-\tfrac{1}{2},\tfrac{1}{2},-\tfrac{1}{2} \Big) \, .
\end{equation}
The permutation $\sigma$ exchanging the two $E_8$ factors is not a lattice shift.

\subsection{Relevant affine subalgebras and characters}

In terms of the $so(16)_1$ characters \ref{eq: so(16) characters}, using \ref{eq: q, eta, theta}, we have

\begin{equation}
    \begin{aligned}
        Z^{E_8\oplus E_8}(\tau)
        &=
        \chi^{(e_8)_1}_0(\tau)^2\\
        &=
        \left(
            \chi^{so(16)_1}_0(\tau)
            +\chi^{so(16)_1}_s(\tau)
        \right)^2\\
        &=
        \frac{
            \left(
                \vartheta_3(\tau)^8
                +\vartheta_4(\tau)^8
                +\vartheta_2(\tau)^8
            \right)^2
        }{4\eta(\tau)^{16}}\\
        &=
        q^{-2/3}\left(1+496q+69752q^2+O(q^3)\right).
    \end{aligned}
\end{equation}
\\\\

The affine algebra $(e_7)_1$ has two irreducible modules,
labelled by $0$ and $56$, with conformal weights
\begin{equation}
    h_0=0,
    \qquad h_{56}=\frac34.
\end{equation}
Their characters at vanishing chemical potentials are
\begin{equation}
    \begin{aligned}
        \chi^{(e_7)_1}_0(\tau)
        &=
        \frac{
            \vartheta_3(2\tau)
            \bigl(\vartheta_3(\tau)^6+\vartheta_4(\tau)^6\bigr)
            +\vartheta_2(2\tau)\vartheta_2(\tau)^6
        }{2\eta(\tau)^7}=q^{-7/24}
          \left(1+133q+1673q^2+O(q^3)\right),\\
        \chi^{(e_7)_1}_{56}(\tau)
        &=
        \frac{
            \vartheta_2(2\tau)
            \bigl(\vartheta_3(\tau)^6-\vartheta_4(\tau)^6\bigr)
            +\vartheta_3(2\tau)\vartheta_2(\tau)^6
        }{2\eta(\tau)^7}=q^{11/24}
          \left(56+968q+7504q^2+O(q^3)\right).
    \end{aligned}
\end{equation}

The affine algebra $su(2)_1$ has two irreducible modules,
labelled by $0$ and $2$, with conformal weights
\begin{equation}
    h_0=0,
    \qquad h_2=\frac14.
\end{equation}
Their characters are
\begin{equation}
    \begin{aligned}
        \chi^{su(2)_1}_0(\tau)
        &=\frac{\vartheta_3(2\tau)}{\eta(\tau)}
        =q^{-1/24}
          \left(1+3q+4q^2+O(q^3)\right),\\
        \chi^{su(2)_1}_2(\tau)
        &=\frac{\vartheta_2(2\tau)}{\eta(\tau)}
        =q^{5/24}
          \left(2+2q+6q^2+O(q^3)\right).
    \end{aligned}
\end{equation}

The vacuum character of $(E_8)_1$ decomposes as
\begin{equation}
    \chi^{(e_8)_1}_0(\tau) = \chi^{su(2)_1}_0(\tau)\, \chi^{(e_7)_1}_0(\tau) + \chi^{su(2)_1}_2(\tau)\, \chi^{(e_7)_1}_{56}(\tau).
    \label{e:e8_to_e7su2}
\end{equation}
Notice that the characters of $(e_7)_1$ can be decomposed with respect to $so(12)_1\oplus su(2)_1$ as 

\begin{equation}
    \begin{aligned}
        \chi^{(e_7)_1}_0
        &=
        \chi^{so(12)_1}_0\,\chi^{su(2)_1}_0
        +\chi^{so(12)_1}_s\,\chi^{su(2)_1}_2,\\
        \chi^{(e_7)_1}_{56}
        &=
        \chi^{so(12)_1}_v\,\chi^{su(2)_1}_2
        +\chi^{so(12)_1}_c\,\chi^{su(2)_1}_0.
    \end{aligned}
\end{equation}
where the affine algebra $so(12)_1=(D_6)_1$ has central charge
$c=6$ and four irreducible modules (labelled by $0,v,s,c$), whose conformal weights are $h_0=0, h_v=\frac12, h_s=h_c=\frac34$.
Their characters at vanishing chemical potentials are
\begin{equation}
    \begin{aligned}
        \chi^{so(12)_1}_0(\tau)
        &=\frac{\vartheta_3(\tau)^6+\vartheta_4(\tau)^6}
               {2\eta(\tau)^6}=q^{-1/4}
          \left(1+66q+639q^2+O(q^3)\right),\\
        \chi^{so(12)_1}_v(\tau)
        &=\frac{\vartheta_3(\tau)^6-\vartheta_4(\tau)^6}
               {2\eta(\tau)^6}=q^{1/4}
          \left(12+232q+1596q^2+O(q^3)\right),\\
        \chi^{so(12)_1}_s(\tau)
        &=\chi^{so(12)_1}_c(\tau)
        =\frac{\vartheta_2(\tau)^6}{2\eta(\tau)^6}=q^{1/2}
          \left(32+384q+2496q^2+O(q^3)\right).
    \end{aligned}
\end{equation}
\\

The affine algebra $(e_8)_2$ has central charge $c=31/2$
and three irreducible modules, labelled by $0$, $248$
and $3875$. Their conformal weights are
\begin{equation}
    h_0=0,
    \qquad h_{248}=\frac{15}{16},
    \qquad h_{3875}=\frac32.
\end{equation}
Their characters expand as
\begin{equation}
    \begin{aligned}
        \chi^{(e_8)_2}_0(\tau)
        &=q^{-31/48}
          \left(1+248q+31124q^2+O(q^3)\right),\\
        \chi^{(e_8)_2}_{248}(\tau)
        &=q^{7/24}
          \left(248+34504q+1022752q^2+O(q^3)\right),\\
        \chi^{(e_8)_2}_{3875}(\tau)
        &=q^{41/48}
          \left(3875+181753q+3623869q^2+O(q^3)\right).
    \end{aligned}
\end{equation}

The even chiral algebra of a single free Majorana--Weyl
fermion is the Ising Virasoro algebra, with central charge
$c=1/2$. Its three irreducible modules are labelled by
their conformal weights $0$, $1/2$ and $1/16$.
Their characters are
\begin{equation}
    \begin{aligned}
        \chi^{\mathrm{Is}}_0(\tau)
        &=\frac12\left[
            \sqrt{\frac{\vartheta_3(\tau)}{\eta(\tau)}}
            +\sqrt{\frac{\vartheta_4(\tau)}{\eta(\tau)}}
          \right]=q^{-1/48}
          \left(1+q^2+q^3+2q^4+O(q^5)\right),\\
        \chi^{\mathrm{Is}}_{1/2}(\tau)
        &=\frac12\left[
            \sqrt{\frac{\vartheta_3(\tau)}{\eta(\tau)}}
            -\sqrt{\frac{\vartheta_4(\tau)}{\eta(\tau)}}
          \right]=q^{23/48}
          \left(1+q+q^2+q^3+2q^4+O(q^5)\right),\\
        \chi^{\mathrm{Is}}_{1/16}(\tau)
        &=\frac{1}{\sqrt2}
          \sqrt{\frac{\vartheta_2(\tau)}{\eta(\tau)}}=q^{1/24}
          \left(1+q+q^2+2q^3+2q^4+O(q^5)\right).
    \end{aligned}
\end{equation}

The free-fermion NS characters, without and with a
fermion-parity insertion, are respectively
\begin{equation}
    \chi^\psi_{\mathrm{NS}}
    =\chi^{\mathrm{Is}}_0+\chi^{\mathrm{Is}}_{1/2},
    \qquad
    \widetilde{\chi}^\psi_{\mathrm{NS}}
    =\chi^{\mathrm{Is}}_0-\chi^{\mathrm{Is}}_{1/2}.
\end{equation}

The affine subalgebra $so(16)_2=(D_8)_2$ has 15 irreducible modules, which we denote as follows:
\begin{equation*}
\begin{aligned}
    (0) \quad
    &\dim(0)=1,
    &&h=0
    \\
    \Lambda_1 \quad
    &\dim\Lambda_1=16,
    &&h=\frac{15}{32}
    \\
    \Lambda_2 \quad
    &\dim\Lambda_2=120,
    &&h=\frac{7}{8}
    \\
    \Lambda_3 \quad
    &\dim\Lambda_3=560,
    &&h=\frac{39}{32}
    \\
    \Lambda_4 \quad
    &\dim\Lambda_4=1820,
    &&h=\frac{3}{2}
    \\
    \Lambda_5 \quad
    &\dim\Lambda_5=4368,
    &&h=\frac{55}{32}
    \\
    \Lambda_6 \quad
    &\dim\Lambda_6=8008,
    &&h=\frac{15}{8}
    \\
    \Lambda_7 \quad
    &\dim\Lambda_7=128,
    &&h=\frac{15}{16}
\end{aligned}
\qquad
\begin{aligned}
    \Lambda_8 \quad
    &\dim\Lambda_8=128,
    &&h=\frac{15}{16}
    \\
    2\Lambda_1 \quad
    &\dim(2\Lambda_1)=135,
    &&h=1
    \\
    2\Lambda_7 \quad
    &\dim(2\Lambda_7)=6435,
    &&h=2
    \\
    2\Lambda_8 \quad
    &\dim(2\Lambda_8)=6435,
    &&h=2
    \\
    \Lambda_1+\Lambda_7 \quad
    &\dim(\Lambda_1+\Lambda_7)=1920,
    &&h=\frac{23}{16}
    \\
    \Lambda_1+\Lambda_8 \quad
    &\dim(\Lambda_1+\Lambda_8)=1920,
    &&h=\frac{23}{16}
    \\
    \Lambda_7+\Lambda_8 \quad
    &\dim(\Lambda_7+\Lambda_8)=11440,
    &&h=\frac{63}{32}
    \\
    &\vphantom{\frac{15}{16}}
\end{aligned}
\end{equation*}
The three characters of $(e_8)_2$ can be decomposed in terms of the subalgebra $(D_8)_2 \oplus \text{Vir}_{1/2}$ as
\begin{equation}
\begin{aligned}
    \chi^{(e_8)_2}_0
    &=
    \left(
        \chi^{(D_8)_2}_0
        +\chi^{(D_8)_2}_{2\Lambda_8}
    \right)\chi^{\mathrm{Is}}_0
    +\chi^{(D_8)_2}_{\Lambda_4}\chi^{\mathrm{Is}}_{1/2}
    +\chi^{(D_8)_2}_{\Lambda_8}\chi^{\mathrm{Is}}_{1/16},
    \\[2mm]
    \chi^{(e_8)_2}_{3875}
    &=
    \chi^{(D_8)_2}_{\Lambda_4}\chi^{\mathrm{Is}}_0
    +\left(
        \chi^{(D_8)_2}_{2\Lambda_1}
        +\chi^{(D_8)_2}_{2\Lambda_7}
    \right)\chi^{\mathrm{Is}}_{1/2}
    +\chi^{(D_8)_2}_{\Lambda_1+\Lambda_7}
     \chi^{\mathrm{Is}}_{1/16},
    \\[2mm]
    \chi^{(e_8)_2}_{248}
    &=
    \chi^{(D_8)_2}_{\Lambda_8}\chi^{\mathrm{Is}}_0
    +\chi^{(D_8)_2}_{\Lambda_1+\Lambda_7}
     \chi^{\mathrm{Is}}_{1/2}
    +\left(
        \chi^{(D_8)_2}_{\Lambda_2}
        +\chi^{(D_8)_2}_{\Lambda_6}
    \right)\chi^{\mathrm{Is}}_{1/16}.
\end{aligned}
\end{equation}

\newpage

\bibliographystyle{utphys}
\bibliography{refs.bib}

\end{document}